\documentclass[twocolumn,twocolappendix]{aastex631}

\usepackage{booktabs}

\newcommand{\Huanian}[1]{{\bf\color{red} HZ: #1}}

\usepackage{textcomp}
\usepackage[utf8]{inputenc}
\usepackage[nolist]{acronym}
\usepackage{stmaryrd} % for mathbb brackets

\usepackage{booktabs}
\usepackage{etoolbox}
\usepackage[normalem]{ulem}
\usepackage{graphicx}
\usepackage{amssymb}
\usepackage{amsmath}
\usepackage{graphicx}
\usepackage{dcolumn}
\usepackage{bm}
\usepackage{comment}
\usepackage{graphicx}
\usepackage{xcolor}
\usepackage{xspace}
\usepackage{multirow}
\usepackage{CJKutf8}            % Chinese name

\usepackage{threeparttable}  % tablenotes

\usepackage{textcomp}

\usepackage{hyperref}
\usepackage{multirow}

\usepackage{slashbox}

\usepackage{diagbox}

\begin{document}

%\title{The Luminosity Function of High-redshift Quasars}
% \title{The LRD UV luminosity function at \(z\sim3.5-8.5\)
% }
\title{The Ultraviolet Luminosity Function and Cosmic Evolution of Little Red Dots at \(z\sim3.0-8.5\)}

\author{Guangping Ye \begin{CJK*}{UTF8}{gkai} (叶广平)\end{CJK*}}
\affiliation{Department of Astronomy, School of Physics, Huazhong University of Science and Technology, Luoyu Road 1037, Wuhan, China}
\affiliation{Hubei Fundamental Research Center for Physics, Wuhan, Hubei 430074, China}
\affiliation{Hubei Key Laboratory of Gravitation and Quantum Physics, Huazhong University of Science and Technology, Wuhan, Hubei 430074, China}
%\email{yeguangping@hust.edu.cn}

\author[0000-0002-0123-9246]{Huanian Zhang* \begin{CJK*}{UTF8}{gkai} (张华年)\end{CJK*}}
\affiliation{Department of Astronomy, School of Physics, Huazhong University of Science and Technology, Luoyu Road 1037, Wuhan, China}
\affiliation{Hubei Fundamental Research Center for Physics, Wuhan, Hubei 430074, China}
\affiliation{Hubei Key Laboratory of Gravitation and Quantum Physics, Huazhong University of Science and Technology, Wuhan, Hubei 430074, China}
\correspondingauthor{Huanian Zhang}
\email{huanian@hust.edu.cn}

\author[0009-0006-2619-0107]{Chenxuan Zhang \begin{CJK*}{UTF8}{gkai} (张辰轩)\end{CJK*}}
\affiliation{Department of Astronomy, School of Physics, Huazhong University of Science and Technology, Luoyu Road 1037, Wuhan, China}
\affiliation{Hubei Fundamental Research Center for Physics, Wuhan, Hubei 430074, China}
\affiliation{Hubei Key Laboratory of Gravitation and Quantum Physics, Huazhong University of Science and Technology, Wuhan, Hubei 430074, China}

\author[0000-0003-4773-4987]{Qingwen Wu \begin{CJK*}{UTF8}{gkai} (吴庆文)\end{CJK*}}
\affiliation{Department of Astronomy, School of Physics, Huazhong University of Science and Technology, Luoyu Road 1037, Wuhan, China}
\affiliation{Hubei Fundamental Research Center for Physics, Wuhan, Hubei 430074, China}
\affiliation{Hubei Key Laboratory of Gravitation and Quantum Physics, Huazhong University of Science and Technology, Wuhan, Hubei 430074, China}
%\correspondingauthor{Qingwen Wu}
%\email{qwwu@hust.edu.cn}

\author[0000-0001-6947-5846]{Luis C. Ho}
\affiliation{Kavli Institute for Astronomy and Astrophysics, Peking University, Beijing 100871, China}
\affiliation{Department of Astronomy, School of Physics, Peking University, Beijing 100871, China}

\author[0000-0001-9449-9268]{Jian-Min Wang \begin{CJK*}{UTF8}{gkai} (王建民)\end{CJK*}}
\affiliation{State Key Laboratory of Particle Astrophysics, Institute of High Energy Physics, Chinese Academy of Sciences, 19B Yuquan Road, Beijing 100049, China}
\affiliation{National Astronomical Observatories, Chinese Academy of Sciences, 20A Datun Road, Chaoyang District, Beijing 100101, China}
\affiliation{School of Astronomy and Space Science, University of Chinese Academy of Sciences, 19A Yuquan Road, Beijing 100049, China}

%\author[0000-0002-7350-6913]{Xue-Bing Wu \begin{CJK*}{UTF8}{gkai} (吴学兵) \end{CJK*}}
%\affiliation{Department of Astronomy, School of Physics, Peking University, Beijing 100871, China}
%\affiliation{Kavli Institute of Astronomy and Astrophysics, Peking University, Beijing 100871, China}

%\author[0000-0001-6947-5846]{Luis C. Ho}
%\affiliation{Department of Astronomy, School of Physics, Peking University, Beijing 100871, China}
%\affiliation{Kavli Institute of Astronomy and Astrophysics, Peking University, Beijing 100871, China}

\begin{abstract}

The cosmic abundance and redshift evolution of little red dots (LRDs) remain poorly constrained, owing in part to differences in the selection criteria and the resulting discrepancies among published measurements. In this work, we measure the rest-frame UV luminosity functions (LFs) of LRDs over \(3.0\leq z<8.5\), using a spectroscopy-informed deep-learning catalog, public JWST/NIRCam imaging, and archival NIRSpec spectroscopy spanning approximately \(700\,\mathrm{arcmin^2}\). We investigate two populations: a broadly selected Full LRD sample without additional continuum-slope restrictions and its Classical V-shaped subset, comprising 298 and 185 candidates, respectively. We develop a comprehensive selection-function framework that combines empirical injection--recovery simulations, probabilistic modeling of photometric-sample purity, and corrections for incomplete spectroscopic acquisition. We derive independent photometric and spectroscopic LFs for both populations and find generally good agreement between the two estimates. The Full LRD photometric LFs exceed those of the Classical V-shaped population by factors of 1.3--1.5 at \(M_{1450}\sim-19\) and 1.6--2.8 at \(M_{1450}\sim-18\) across three broad redshift intervals. The integrated number densities over \(-20.5\leq M_{1450}<-18.5\) are highest at \(z\sim6\)--7 and decline toward both lower and higher redshifts. This evolution is broadly consistent with an early black hole accretion scenario proposed for LRDs, after adjusting its normalization. Despite their different abundances, the two populations exhibit similar redshift evolution, highlighting the importance of population definitions and robust selection-function calibration in establishing the cosmic evolution of LRDs.

\end{abstract}


\section{Introduction}
\label{sec:intro}

The James Webb Space Telescope (JWST) has extended observations of active galactic nuclei (AGNs) in the early universe to luminosities well below those accessible to conventional quasar surveys \citep{Harikane2023,Greene2024,Matthee2024}. Among its discoveries is a population of compact red sources known as little red dots (LRDs; \citealt{Greene2024,Matthee2024,Furtak2024}), some of which were initially identified as luminous high-redshift galaxy candidates \citep{Labbe2023}. LRDs typically exhibit a blue rest-frame ultraviolet (UV) continuum and a red optical continuum, forming a characteristic V-shaped spectral energy distribution (SED) with a turnover near the Balmer limit \citep{Barro2024,Kokorev2024,Kocevski2025,Setton2025,ZhangC2026a}. Their high abundance has revealed a population of compact sources that was largely missed by previous surveys.

Spectroscopic observations have revealed broad Balmer emission lines in many LRDs, often with widths exceeding $1000\,\mathrm{km\,s^{-1}}$, suggesting the presence of accreting black holes \citep{Greene2024,Matthee2024,Kocevski2025,Hviding2025,Zhuang2026}. Virial estimates based on these lines yield typical black hole masses of $10^6$--$10^8\,M_\odot$, although substantial systematic uncertainties remain \citep{Greene2024,Zhuang2026,Taylor2026}. Large-scale clustering analyses show that LRDs reside in under-dense regions \citep[e.g.,][]{ZhangC2026b}. However, the unusual UV--optical continua, Balmer absorption features, and weak X-ray emission distinguish LRDs from classical unobscured AGNs \citep{Ananna2024,Yue2024,Hviding2025}. Their observed properties have been attributed to dust- or gas-enshrouded accretion, radiative transfer through dense gas, and compact stellar populations \citep{Barro2024,Setton2025,Inayoshi&Maiolino2025,deGraaff2025,Sun2026,Naidu2026,Barro2026}. 
Among these interpretations, \citet{Inayoshi&Ho2026} points out that dense gas around an accreting black hole can explain the red optical continuum and Balmer absorption without dust reddening, while allowing stars to contribute to the UV emission.
Recent NEXUS spectroscopy further shows that host galaxies can contribute significantly, and in some cases dominantly, to the observed UV emission of LRDs \citep{Zhuang2026}. The origin of their UV emission and the nature of the underlying population therefore remain uncertain.

The luminosity function (LF) provides a statistical measure of the abundance of LRDs as a function of luminosity and redshift. Using multi-field JWST imaging, \citet{Kokorev2024} and \citet{Kocevski2025} measured the rest-frame UV LFs of LRDs at $z\gtrsim4$, finding substantially higher number densities than those inferred by extrapolating the UV-selected quasar population to comparable UV luminosities. These elevated abundances have motivated evolutionary scenarios in which LRDs represent an early phase of black hole growth \citep{Inayoshi2025}. However, given the uncertain physical origin of their UV emission, the LRD UV LF characterizes the abundance of an observationally defined population rather than directly tracing the intrinsic luminosity distribution of accreting black holes.

Despite these advances, the redshift evolution of the LRD abundance remains poorly constrained. Previous UV LF measurements suggest that LRDs reach their highest number densities at $z\sim5-7$, with lower abundances toward both higher and lower redshifts \citep{Kokorev2024,Kocevski2025,Rinaldi2026}. This trend is qualitatively consistent with the evolutionary scenario of \citet{Inayoshi2025}, which associates LRDs with early episodes of black hole growth. However, recent spectroscopic surveys have revealed a more diverse picture at lower redshifts. The NEXUS sample indicates an increase in LRD abundance from $z\sim3-4$ to $z\sim5-6$ \citep{Zhuang2026}, whereas another study suggests a more gradual decline toward $z\sim2$ \citep{Kapoor2026}. In contrast, \citet{Loiacono2026} find no significant abundance evolution over $z\sim2.4-7$ when adopting a common bolometric-luminosity threshold. At higher redshifts, the identification of an LRD candidate at $z\gtrsim10$ and a sample of broad-line sources at $7<z<9.5$ further extend the known redshift range of this population \citep{Tanaka2025,Taylor2026}. These disparate results leave the shape and characteristic timescale of LRD evolution uncertain, highlighting the need for systematic abundance measurements over a broad redshift baseline.

A major challenge in establishing a consistent evolutionary picture is the lack of a universally adopted definition of the LRD population. Most photometric searches identify compact sources with red optical and blue UV continua using observed-frame color cuts or rest-frame continuum-slope criteria \citep{Barro2024,Kokorev2024,Kocevski2025,Hainline2025}. Although effective at selecting classical V-shaped LRDs, these criteria may exclude sources with less extreme continuum shapes, potentially overlooking a broader population of related objects. The importance of this selection dependence was demonstrated by \citet{Rinaldi2026}, who showed that different color-selection criteria can lead to substantially different UV LFs and inferred number-density evolution in the JADES fields. Thus, discrepancies among existing measurements may partly reflect differences in the populations being selected, rather than genuine differences in their cosmic evolution. Quantifying this dependence is essential for interpreting the LRD abundance and its evolution. Measuring the LFs of both a broadly selected LRD population and its classical V-shaped subset, with independently calibrated selection functions, provides a direct way to distinguish population-definition effects from genuine evolutionary trends.

Robust LF measurements require careful accounting for observational selection effects, which are often not fully accounted for in previous studies. Variations in JWST imaging depth and filter coverage across survey fields affect source detectability and LRD identification, while photometric samples may be contaminated by Galactic brown dwarfs and other galaxies with similar broadband properties \citep{Greene2024,Kokorev2024,Hainline2025}. Although spectroscopy provides a means of confirming LRD identifications, heterogeneous target selection and spectroscopic acquisition introduce additional incompleteness. These challenges are particularly relevant when extending beyond conventional color-selected samples. To address this limitation, \citet[][hereafter Zhang26]{ZhangC2026c} developed a deep-learning classifier trained on matched JWST/NIRCam images and NIRSpec/PRISM spectra. By leveraging spectroscopic information during training while relying solely on imaging for inference, the classifier combines spectroscopic guidance with the scalability of imaging surveys. Designed to prioritize high completeness, it identifies LRD candidates across a broader UV--optical color space and a wider range of continuum slopes than traditional V-shaped color criteria. This provides a basis for measuring the abundance and redshift evolution of a more inclusive LRD population, provided that the associated selection function is carefully calibrated for detection completeness, contamination, and spectroscopic incompleteness.

%A robust application to LF measurements, however, requires dedicated calibration of the selection function, accounting for field-dependent detection completeness, sample contamination, and spectroscopic incompleteness.

In this work, we measure the rest-frame 1450~\AA\ ($M_{1450}$) UV LFs of LRDs over $3.0\leq z<8.5$ using the Zhang26 deep-learning catalog, public JWST/NIRCam imaging, and archival NIRSpec spectroscopy. We adopt a classification threshold of $p_{\rm LRD}\geq0.8$ and focus on 15 non-strong-lensing fields with usable NIRCam imaging and reconstructed NIRSpec Micro-Shutter Assembly coverage. We investigate two nested populations: the \emph{Full LRD} sample, without additional continuum-slope restrictions, and its \emph{Classical V-shaped} subset, satisfying $\beta_{\rm opt}>0$ and $-2.8<\beta_{\rm UV}<-0.37$. We independently calibrate their ML selection completeness through empirical injection--recovery simulations and derive photometric and spectroscopic LFs, accounting for sample contamination and incomplete spectroscopic acquisition, respectively. Comparing these two estimates provides an independent consistency check on the inferred abundances. We present the LFs in three broad redshift intervals and examine their evolution across six finer intervals, quantifying how the inferred abundance depends on the adopted population definition. By integrating the photometric LFs over $-20.5\leq M_{1450}<-18.5$, we further investigate the redshift evolution of both populations and compare our results with previous observations and the evolutionary model of \citet{Inayoshi2025} to explore the possible connection between LRDs and early black hole growth.

The paper is organized as follows. Section~\ref{sec:data} describes the observational data, survey footprint, and LRD samples. Section~\ref{sec:method} presents the methods used to estimate UV absolute magnitudes and continuum slopes, construct empirical mock LRDs, and calibrate the selection functions. 
Section~\ref{sec:LRDLF} presents the LF measurements and integrated number-density evolution. Section~\ref{sec:summary} summarizes our main results and conclusions. The magnitudes used in this paper are based on the AB system \citep{OKE1, OKE2} after applying Galactic extinction corrections \citep{Schlegel1998, Fitzpatrick1999, Schlafly2011}. We adopt the cosmological parameters from Planck 2016 results \citep{Plank2016}: $\rm H_0 = 67.8\ \mathrm{km\ s^{-1}\ Mpc^{-1}}$, $\Omega_m = 0.307$, and $\Omega_\Lambda = 0.693$. %Appendix~\ref{app:LF_six_bins} provides the differential LF measurements in six redshift intervals.

\section{Data and Sample}
\label{sec:data}

Our analysis uses the image-selected LRD catalog of \citet{ZhangC2026c}, together with public JWST/NIRCam imaging and archival NIRSpec spectroscopy. From the 33 fields covered by the parent catalog, we select 15 non-strong-lensing fields with usable NIRCam imaging and reconstructed NIRSpec/MSA (Micro-Shutter Assembly) coverage. The adopted field footprints and imaging--MSA intersection areas are presented in Section~\ref{sec:footprint}, while the candidate selection and sample statistics are described in Section~\ref{sec:LRD_samples}.

\subsection{NIRCam Imaging Data}
\label{sec:NIRCam}

The image-based LRD catalog and classifier inputs are constructed from public JWST/NIRCam imaging products available through the Dawn JWST Archive (DJA; \citealt{Heintz2024DJA,deGraaff2025DJA}) and its constituent survey programs. The DJA mosaics are processed using the \texttt{grizli} workflow, with survey-specific observations and reductions documented in the corresponding data-release papers \citep{Valentino2023DJA,Bagley2023,Rieke2023JADES,Zhuang2026NEXUS}. Given the heterogeneous filter coverage and imaging depth across fields, we retain the available imaging in each field rather than imposing uniform depth requirements. The adopted fields, usable-image masks, and effective survey areas are described in Section~\ref{sec:footprint}.

The Zhang26 classifier uses seven NIRCam filters: F115W, F150W, F200W, F277W, F356W, F410M, and F444W, sampling the observed-frame near-infrared continuum over approximately $1$--$5\,\mu\mathrm{m}$. For the completeness simulations, we use the corresponding field mosaics and weight maps to reproduce the local background and depth variations, while preserving the actual filter coverage at each injection position. F444W serves as the detection image, and the detailed image-processing and photometric selection criteria are presented in Appendix~\ref{app:zhang26_photometric_selection}.

\subsection{NIRSpec Spectroscopic Data}
\label{sec:NIRSpec}

We use publicly available NIRSpec spectra and associated quality information from the DJA, which provides reduced spectroscopic products from multiple JWST programs (see \citealt{Heintz2024DJA,deGraaff2025DJA} for details of the archive and data reduction). NIRSpec enables multi-object spectroscopy through its MSA. Its PRISM/CLEAR configuration covers a broad wavelength range of $0.6$--$5.3\,\mu\mathrm{m}$ at a resolving power of $R\sim30$--330, encompassing the rest-frame UV continuum, Balmer-break region, and optical emission lines of high-redshift sources \citep{Jakobsen2022,Ferruit2022}. These spectra provide the spectroscopic information used to identify and characterize LRDs in the Zhang26 training sample.

For our LF analysis, we cross-match the LRD candidates with the available DJA spectroscopic records. We define the strict spectroscopic subset using sources with direct DJA Grade-3 spectra. For these candidates, we adopt the spectroscopic redshift when available and otherwise use the existing EAZY median photometric redshift ($z_{\rm phot,50}$; \citealt{Brammer2008}). Candidates without available spectra are retained in the photometric sample. Literature-reported LRD confirmations are tracked separately from direct DJA Grade-3 records, as detailed in Section~\ref{sec:LRD_samples}.

\subsection{Zhang26 Deep-learning Model}
\label{sec:DL_model}

We use the pretrained image classifier of \citet{ZhangC2026c} without retraining. The model is trained using matched JWST/NIRCam images and NIRSpec/PRISM spectra, with a labeled sample comprising 127 spectroscopically confirmed LRDs and 6,702 spectroscopically confirmed high-redshift non-LRD galaxies. High-redshift quiescent galaxies and brown dwarfs are also included to represent important contaminant populations. The model is trained in two stages. First, separate image and spectral encoders map matched observations into a shared 128-dimensional representation, using a bidirectional contrastive loss to align matched image--spectrum pairs and distinguish unmatched pairs. The encoders are then frozen, and an image-only classification head is trained to distinguish LRDs from non-LRDs. Thus, although spectroscopic information informs the model during training, candidate selection requires only NIRCam imaging.

Each image input is a $32\times32$-pixel cutout sampled at $0.05''$ per pixel, with seven channels corresponding to F115W, F150W, F200W, F277W, F356W, F410M, and F444W. Missing bands are zero-padded, and sources with fewer than four available bands are excluded. To improve robustness against image orientation, Zhang26 applies test-time augmentation (TTA), evaluating eight rotations and reflected versions of each image and averaging the resulting LRD probabilities. We adopt the published selection threshold of $p_{\rm LRD}\geq0.8$ and use the resulting $p_{\rm LRD}$ as a candidate-selection score. 
% Spectroscopic and literature information are considered separately when establishing LRD confirmation. 
Appendix~\ref{app:zhang26_photometric_selection} describes in detail the procedure by which the Zhang26 LRD candidates were obtained.

It is worth noting that, among the 35 model-selected candidates previously labeled as non-LRD galaxies, 13 have usable medium- or high-resolution NIRSpec grating coverage of H$\alpha$, and 10 of these favor a broad-line component \citep{ZhangC2026c}. 
None of the 13 sources is included in our empirical LRD template library, which instead collects LRDs from \citet{deGraaff2025}, \citet{Hviding2025}, and \citet{Barro2026}, together with the ``Zhang26 positive'' sources (see Appendix~\ref{app:TemplateCatalog} for details).

\subsection{Survey Footprint and Effective Imaging Area}
\label{sec:footprint}

% The survey footprint comprises 15 non-strong-lensing fields with usable NIRCam imaging and reconstructed NIRSpec/MSA coverage: the Abell 2744 parallel pointing; CEERS full and parallel; COS-INFTY; GOODS-N and GOODS-S (including the GDS, MIRI-HUDF, and southwest mosaics); J112716+4228; JWST NEP-TDF NIRCam; NEXUS-NEP; NGDEEP; and PRIMER COSMOS East/West and UDS North/South. Table~\ref{tab:footprint_areas} lists the corresponding pipeline field identifiers and adopted areas. We retain the Abell 2744 parallel field but exclude the cluster-core pointing and other strong-lensing cluster fields, where spatially varying magnification complicates the inferred luminosities, selection functions, and source-plane volumes. \Huanian{We should find references for those fields.}
The survey footprint comprises 15 non-strong-lensing fields with usable NIRCam imaging and reconstructed NIRSpec/MSA coverage: the Abell 2744 parallel pointing \citep{Bezanson2024}; CEERS full and parallel \citep{Bagley2023}; COS-INFTY \citep{Casey2023,Dunlop2021PRIMER}; GOODS-N and GOODS-S, including the GDS, MIRI-HUDF, and southwest mosaics \citep{Eisenstein2026JADES,Rieke2023JADES,Ostlin2025}; J112716+4228; JWST NEP-TDF NIRCam \citep{Windhorst2023}; NEXUS-NEP \citep{Zhuang2026NEXUS}; NGDEEP \citep{Bagley2024NGDEEP}; and PRIMER COSMOS East/West and UDS North/South \citep{Dunlop2021PRIMER,Casey2023}. Table~\ref{tab:footprint_areas} lists the corresponding DJA field identifiers, adopted areas, associated survey references, and JWST program IDs contributing to the NIRCam mosaics. We retain the Abell 2744 parallel field but exclude the cluster-core pointing and other strong-lensing cluster fields, where spatially varying magnification complicates the inferred luminosities, selection functions, and source-plane volumes.

\begin{table*}[!ht]
\centering
\caption{Usable NIRCam imaging areas and reconstructed NIRCam--MSA intersection areas for the 15 fields adopted in the LF analysis. The final column lists the associated surveys, references, and JWST program IDs contributing NIRCam exposures to each DJA mosaic.}
\label{tab:footprint_areas}
\scriptsize
\setlength{\tabcolsep}{3pt}
\resizebox{\textwidth}{!}{%
\begin{tabular}{lrrl}
\toprule
Field & Usable imaging area & MSA--imaging area & Survey / NIRCam programs \\
      & ($\mathrm{arcmin}^2$) & ($\mathrm{arcmin}^2$) & \\
\midrule

\texttt{abell2744par}       & 30.571  & 5.536   & UNCOVER \citep{Bezanson2024}; 2561, 2756 \\
\texttt{ceers-full}         & 96.916  & 90.476  & CEERS \citep{Bagley2023}; 1345, 2279, 2514, 2750, 3990 \\
\texttt{ceers-par}          & 58.745  & 3.171   & CEERS \citep{Bagley2023}; 1345, 2279, 2750, 3990, 4287, 6368, 6434 \\
\texttt{cos-infty}          & 1.598   & 1.461   & COSMOS-Web, PRIMER \citep{Casey2023,Dunlop2021PRIMER}; 1727, 1810, 1837, 2514 \\
\texttt{gdn}                & 69.527  & 60.976  & JADES \citep{Eisenstein2026JADES}; 1181, 1895, 2514, 3577 \\
\texttt{gds}                & 55.621  & 52.038  & JADES, MIDIS, NGDEEP \citep{Rieke2023JADES,Ostlin2025,Bagley2024NGDEEP}; 1180, 1210, 1283, 1895, 2079, 2198, 2514, 6541 \\
\texttt{gds-miri-hudf}      & 6.389   & 6.389   & JADES \citep{Rieke2023JADES}; 1180, 1895, 6541 \\
\texttt{gds-sw} & 62.254 & 46.021 & JADES \citep{Eisenstein2026JADES}; 1180, 1210, 1895, 1963, 2514, 3215 \\
% \texttt{j112716p4228}       & 5.561   & 3.324   & SN H0pe follow-up; 4446 \\
\texttt{jwst-nep-tdf-nrc}   & 10.031  & 5.472   & PEARLS \citep{Windhorst2023}; 2738 \\
\texttt{nexus-nep}          & 86.048  & 60.507  & NEXUS \citep{Zhuang2026NEXUS}; 5105 \\
\texttt{ngdeep}             & 11.120  & 0.165   & NGDEEP, JADES, MIDIS \citep{Bagley2024NGDEEP,Rieke2023JADES,Ostlin2025}; 1180, 1283, 2079, 2198 \\
\texttt{primer-cosmos-east} & 102.355 & 71.340  & PRIMER, COSMOS-Web \citep{Dunlop2021PRIMER,Casey2023}; 1727, 1837 \\
\texttt{primer-cosmos-west} & 92.535  & 76.525  & PRIMER, COSMOS-Web \citep{Dunlop2021PRIMER,Casey2023}; 1727, 1837 \\
\texttt{primer-uds-north}   & 143.018 & 111.336 & PRIMER \citep{Dunlop2021PRIMER}; 1837, 3990 \\
\texttt{primer-uds-south}   & 141.219 & 106.635 & PRIMER \citep{Dunlop2021PRIMER}; 1837, 2514, 3990 \\
\midrule
Sum over fields            & 967.947 & 698.049 & \\
\bottomrule
\end{tabular}%
}
\parbox{\textwidth}{\footnotesize
\textit{Note.} The program IDs are obtained from the NIRCam input exposure lists of the DJA mosaics. Individual mosaics may combine observations from multiple JWST programs. The cited references describe selected contributing surveys and do not necessarily document the entire mosaic or its adopted NIRCam--MSA intersection area.
}
\end{table*}

We define the usable imaging mask on the F444W reference grid. A pixel is retained if its F444W weight is positive, at least four of the seven classifier-filter weight maps have positive weights, and it lies at least $3''$ from the mosaic edge. For each field $f$, we combine the reconstructed footprints of all executed MSA quadrants and intersect them with the usable NIRCam imaging mask to obtain the common area, $\Omega_f$. Areas are calculated by counting retained pixels on the reference grid, which has a pixel scale of $0.04''$ and a pixel area of $0.0016\,\mathrm{arcsec}^2$. The 15 fields provide a total usable imaging area of $967.947\,\mathrm{arcmin}^2$, of which $698.049\,\mathrm{arcmin}^2$ ($0.19390\,\mathrm{deg}^2$) falls within the reconstructed MSA coverage. For NEXUS-NEP, we independently verified the reconstructed MSA footprint using MAST TAP queries and the associated observation products, identifying nine executed observation groups and confirming the coverage of all publicly available executed configurations.

We further verified the science-target geometry of the executed MSA configurations across all 15 fields. %Background-only slitlets in GDN, GDS, and NGDEEP are excluded from the science footprint based on source assignments in the JWST MSA metadata \citep{jwstmsa}. 
Planned observations are included only after execution and product release. The NIRCam--MSA intersection defines the geometric area used in the injection--recovery simulations and LF calculations. The effective survey area, however, also depends on the probability of recovering an LRD as a function of absolute magnitude and redshift. For each LRD population $k$, we calculate the photometric and spectroscopic effective areas as follows:
\begin{equation}
\begin{aligned}
\Omega_{\mathrm{eff},k}
&=\sum_{f=1}^{15}\Omega_f\,C_{\mathrm{img},k},\\
\Omega_{\mathrm{eff,spec},k}
&=\sum_{f=1}^{15}\Omega_f\,C_{\mathrm{img},k}C_{\mathrm{spec},k},
\end{aligned}
\end{equation}
where $C_{\mathrm{img},k}$ is the image-selection completeness and $C_{\mathrm{spec},k}$ is the spectroscopic completeness conditional on image selection. Both depend on $M_{1450}$, redshift, survey field, and LRD population, as described in Section~\ref{sec:completeness_correction}. Field areas are converted to steradians for the effective-volume calculations. %Uncertainties in the reconstructed MSA boundaries and imaging-mask areas may introduce additional systematic uncertainties in the LF normalization.

% \begin{table*}\centering
% \centering
% \caption{
% Usable NIRCam imaging areas and reconstructed NIRCam--MSA intersection areas for the 15 survey fields adopted in the LF analysis.
% }\label{tab:footprint_areas}
% \scriptsize\setlength{\tabcolsep}{3pt}\resizebox{\textwidth}{!}{%
% \begin{tabular}{l r r}
% \toprule
% Field & Usable imaging area ($\mathrm{arcmin}^2$) & MSA--imaging area ($\mathrm{arcmin}^2$) \\
% \midrule
% \texttt{abell2744par} & 30.571 & 5.536 \\
% \texttt{ceers-full} & 96.916 & 90.476 \\
% \texttt{ceers-par} & 58.745 & 3.171 \\
% \texttt{cos-infty} & 1.598 & 1.461 \\
% \texttt{gdn} & 69.527 & 60.976 \\
% \texttt{gds} & 55.621 & 52.038 \\
% \texttt{gds-miri-hudf} & 6.389 & 6.389 \\
% \texttt{gds-sw} & 62.254 & 46.021 \\
% \texttt{j112716p4228} & 5.561 & 3.324 \\
% \texttt{jwst-nep-tdf-nrc} & 10.031 & 5.472 \\
% \texttt{nexus-nep} & 86.048 & 60.507 \\
% \texttt{ngdeep} & 11.120 & 0.165 \\
% \texttt{primer-cosmos-east} & 102.355 & 71.340 \\
% \texttt{primer-cosmos-west} & 92.535 & 76.525 \\
% \texttt{primer-uds-north} & 143.018 & 111.336 \\
% \texttt{primer-uds-south} & 141.219 & 106.635 \\
% \midrule
% Sum over fields & 967.947 & 698.049 \\
% \bottomrule
% \end{tabular}%
% }
% \end{table*}

\subsection{Photometric and Spectroscopic LRD Samples}
\label{sec:final_samples}\label{sec:LRD_samples}

%We construct our LRD sample from the deep-learning catalog of \citet{ZhangC2026c}, which contains 597 unique candidates with $p_{\rm LRD}\geq0.8$ across 33 survey fields. We first restrict the sample to the 15 non-strong-lensing fields used in our LF analysis, leaving 516 candidates. Of these, 445 lie within the usable NIRCam imaging masks, and 328 lie within the NIRCam--MSA intersections defined in Section~\ref{sec:footprint}.

%We adopt a reliable spectroscopic redshift when available and otherwise use the EAZY median photometric redshift, $z_{\rm phot,50}$ \citep{Brammer2008}. 

We construct our LRD sample from the deep-learning catalog of \citet{ZhangC2026c}, which contains 597 unique candidates with $p_{\rm LRD}\geq0.8$ across 33 survey fields. Restricting the catalog to the 15 non-strong-lensing fields included in our LF analysis yields 516 candidates. Of these, 445 lie within the usable NIRCam imaging masks, and 328 fall within the NIRCam--MSA intersections defined in Section~\ref{sec:footprint}.

We further require a finite, positive F444W flux and restrict the sample to $3.0\leq z<8.5$, yielding 299 candidates. We estimate their rest-frame UV absolute magnitudes, $M_{1450}$, using the photometric method described in Section~\ref{sec:M1450}. Our LF magnitude bins have a width of 1 mag and are centered on integer values. 
Of the 299 candidates, 298 fall within the adopted magnitude range of $-21.5<M_{1450}<-15.5$; the remaining source lies below the faint-end limit.

% We define two nested populations using the hybrid continuum slopes introduced in Section~\ref{sec:beta}. 
% The Full LRD sample includes all 298 candidates, while the Classical V-shaped subset comprises 185 sources satisfying $\beta_{\rm opt}>0$ and $-2.8<\beta_{\rm UV}<-0.37$, with relative uncertainties below 10 \Huanian{It is 10\%, right?} in both slopes. 
% These sources account for 62.1\% of the Full LRD sample, which therefore encompasses a broader range of continuum shapes.

We define two nested populations using the hybrid continuum slopes described in Section~\ref{sec:beta}. The Full LRD sample contains all 298 candidates, while the Classical V-shaped subset comprises 185 sources satisfying $\beta_{\rm opt}>0$ and $-2.8<\beta_{\rm UV}<-0.37$. These sources account for 62.1\% of the Full LRD sample. The Full LRD sample thus covers a broader range of continuum shapes.

We cross-match the candidates with available spectroscopy and literature classifications, assigning three identity labels: D for confirmed LRDs, R for spectroscopically classified non-LRDs, and U for sources without a decisive classification. We use D and R as positive and negative labels, respectively, to estimate the LRD membership probabilities of U sources, treating R objects as non-LRDs in our purity model. The Full LRD and Classical V-shaped samples contain 78 and 58 confirmed LRDs, respectively, with direct DJA Grade-3 spectra available for 98 and 68 candidates. The photometric LFs are derived from all 298 and 185 candidates, respectively, with corrections for sample contamination, whereas the spectroscopic LFs use the confirmed LRDs with direct DJA Grade-3 spectra, yielding 72 Full LRDs and 52 Classical V-shaped LRDs. Both estimators use the same candidate-level photometric $M_{1450}$ measurements.

We measure the LFs in six redshift intervals: $3.0\leq z<3.5$, $3.5\leq z<4.5$, $4.5\leq z<5.5$, $5.5\leq z<6.5$, $6.5\leq z<7.5$, and $7.5\leq z<8.5$. Table~\ref{tab:sample_summary} summarizes the selection counts and final sample sizes in each redshift interval for both populations.

\begin{table*}[t]
\centering
\caption{Cumulative selection counts and final redshift-bin sample sizes for the Full LRD and Classical V-shaped LRD luminosity functions.}
\label{tab:sample_summary}
\scriptsize
\setlength{\tabcolsep}{4pt}

\begin{tabular*}{\textwidth}{@{\extracolsep{\fill}}lrrrr@{}}
\toprule
\multicolumn{5}{l}{\textit{(a) Cumulative selection flow}} \\
\midrule
Selection stage & $N_{\rm cand}$ & $N_{\rm confirmed\,LRD}$ & $N_{\rm G3}$ & $N_{\rm G3,LRD}$ \\
\midrule
Zhang26 catalog, 33 fields ($p_{\rm DL}\geq0.8$) & 597 & 95 & 120 & 87 \\
15 non-strong-lensing fields & 516 & 83 & 107 & 75 \\
Within usable NIRCam imaging mask & 445 & 81 & 107 & 75 \\
Within NIRCam--MSA intersection & 328 & 81 & 107 & 75 \\
Assigned redshift, $3.0\leq z<8.5$ & 299 & 78 & 99 & 72 \\
Final Full LRD sample & 298 & 78 & 98 & 72 \\
Classical V-shaped selection & 185 & 58 & 68 & 52 \\
\bottomrule
\end{tabular*}

\par\medskip

\begin{minipage}[t]{0.49\textwidth}
\centering
\setlength{\tabcolsep}{2pt}
\begin{tabular*}{\linewidth}{@{\extracolsep{\fill}}lrrrr@{}}
\toprule
\multicolumn{5}{l}{\textit{(b) Full LRD sample}} \\
\midrule
Redshift interval & $N_{\rm LF}(N_z)$ & $N_{\rm conf}$ & $N_{\rm G3}$ & $N_{\rm G3,LRD}$ \\
\midrule
$3.0\leq z<3.5$ & 15 (15) & 3 & 5 & 3 \\
$3.5\leq z<4.5$ & 88 (89) & 30 & 34 & 28 \\
$4.5\leq z<5.5$ & 105 (105) & 22 & 32 & 21 \\
$5.5\leq z<6.5$ & 57 (57) & 13 & 15 & 10 \\
$6.5\leq z<7.5$ & 30 (30) & 9 & 10 & 9 \\
$7.5\leq z<8.5$ & 3 (3) & 1 & 2 & 1 \\
\midrule
Total & 298 (299) & 78 & 98 & 72 \\
\bottomrule
\end{tabular*}
\end{minipage}
\hfill
\begin{minipage}[t]{0.49\textwidth}
\centering
\setlength{\tabcolsep}{2pt}
\begin{tabular*}{\linewidth}{@{\extracolsep{\fill}}lrrrr@{}}
\toprule
\multicolumn{5}{l}{\textit{(c) Classical V-shaped LRD sample}} \\
\midrule
Redshift interval & $N_{\rm LF}(N_z)$ & $N_{\rm conf}$ & $N_{\rm G3}$ & $N_{\rm G3,LRD}$ \\
\midrule
$3.0\leq z<3.5$ & 8 (8) & 0 & 1 & 0 \\
$3.5\leq z<4.5$ & 55 (55) & 24 & 26 & 22 \\
$4.5\leq z<5.5$ & 69 (69) & 17 & 24 & 16 \\
$5.5\leq z<6.5$ & 34 (34) & 8 & 7 & 5 \\
$6.5\leq z<7.5$ & 16 (16) & 8 & 8 & 8 \\
$7.5\leq z<8.5$ & 3 (3) & 1 & 2 & 1 \\
\midrule
Total & 185 (185) & 58 & 68 & 52 \\
\bottomrule
\end{tabular*}
\end{minipage}

\par\smallskip

\begin{minipage}{\textwidth}
\footnotesize\raggedright
\textit{Notes.} Panel (a) shows the cumulative selection counts for the Full LRD sample and its Classical V-shaped subset. Panels (b) and (c) give the sample sizes in six redshift intervals for the two populations. Confirmed LRDs ($N_{\rm conf}\equiv N_{\rm confirmed\,LRD}$) include literature-classified sources from \citet{deGraaff2025}, \citet{Hviding2025}, and \citet{Barro2026}. The six confirmed LRDs without direct DJA Grade-3 spectra in the Full LRD sample are cross-matched to \citet{deGraaff2025}. $N_{\rm G3}$ counts all candidates with direct DJA Grade-3 spectra, while $N_{\rm G3,LRD}$ counts confirmed LRDs with direct Grade-3 spectra and defines the spectroscopic LF numerator. $N_{\rm LF}$ counts candidates within the adopted magnitude range, and $N_z$ gives the corresponding count before the magnitude cut.
\end{minipage}
\end{table*}

\section{Methodology}
\label{sec:method}

\subsection{Rest-frame 1450 \rm \AA\ Magnitudes}
\label{sec:M1450}

We estimate the rest-frame UV absolute AB magnitude, $M_{1450}$, for each LRD candidate from its broadband photometry. At redshift $z$, rest-frame $1450\,\text{\AA}$ corresponds to an observed wavelength of $\lambda_{1450}^{\rm obs}=1450(1+z)\,\text{\AA}$. Before estimating the UV continuum, we convert the fixed-aperture catalog flux densities into total flux densities for each filter $i$:
\begin{equation}
F_{i,\rm tot}=F_{i,\rm aper}\frac{F_{\rm AUTO}}{F_{\rm aper}}C_{i,\rm tot},
\label{eq:M1450_total_flux}
\end{equation}
where $F_{i,\rm aper}$ is the fixed-aperture flux density, $F_{\rm AUTO}/F_{\rm aper}$ is the AUTO-to-aperture flux ratio measured in the detection image, and $C_{i,\rm tot}$ is the filter-dependent total-flux correction. We scale the corresponding flux uncertainties by the same factors. Both fluxes and uncertainties are then corrected for Milky Way foreground extinction using the reddening values of \citet{Schlafly2011} and the extinction law of \citet{Fitzpatrick1999} with $R_V=3.1$, evaluated at the pivot wavelength of each filter.

We estimate the UV continuum using three photometric bands that bracket the rest-frame wavelength of $1450\,\text{\AA}$ whenever possible. Following \citet{Kocevski2025}, we adopt F814W, F115W, and F150W for $4.5\leq z<4.75$, and F115W, F150W, and F200W for $4.75\leq z<6.5$. F814W is an HST/ACS filter, while the remaining bands are from JWST/NIRCam. If the prescribed filter combination is unavailable or unsuitable for a given source, we use alternative combinations listed in Table~\ref{tab:M1450_fallback_filters}. %\Huanian{I think we should state clearly how we estimate for sources at $z>6.5$.}

\begin{table*}[!ht]
\centering
\caption{Field- and source-specific fallback filter combinations adopted for the estimation of $M_{1450}$ when the prescribed filter combinations are unavailable or unsuitable.}
\label{tab:M1450_fallback_filters}
\scriptsize
\setlength{\tabcolsep}{4pt}
\begin{tabular}{lll}
\hline
Imaging field or subset & Fallback filters & Imaging data origin or note \\
\hline
\texttt{nexus-nep} & F090W, F115W, F200W & NEXUS NEP, JWST/NIRCam \\
\texttt{primer-uds-north} & F090W, F115W, F150W & PRIMER-UDS, JWST/NIRCam \\
\texttt{gds} & F850LP, F105W, F125W & GOODS-S/CANDELS, HST/ACS and WFC3/IR \\
\texttt{gds-sw} & F090W, F150W, F200W & JADES Origins Field, GOODS-S, JWST/NIRCam \\
\texttt{gds-sw} (one source) & F850LP, F105W, F115W & Source-specific; F090W and F200W unavailable \\
\texttt{primer-uds-south} (one source) & F814W, F115W, F200W & Source-specific; negative F150W flux, no field-level fallback \\
\hline
\end{tabular}
\end{table*}

At other redshifts, we estimate $M_{1450}$ by fitting the UV continuum using three photometric bands selected from those with finite flux measurements, positive flux uncertainties, and rest-frame pivot wavelengths within $1216$--$3645\,\text{\AA}$. We choose the combination whose rest-frame pivot wavelengths most closely match $1450$, $2250$, and $3200\,\text{\AA}$ in logarithmic wavelength, respectively, thereby ensuring consistent sampling of the UV continuum while accommodating variations in redshift and field-dependent filter coverage. For nine sources in NEXUS-NEP, we instead use the F090W, F115W, and F150W total-flux measurements from the early data release (EDR). We fit the selected photometry in flux space with a power-law continuum, $f_\nu(\lambda)=A_{1450}(\lambda/\lambda_{1450}^{\rm obs})^\alpha$, where $A_{1450}$ is the flux density at $\lambda_{1450}^{\rm obs}$ and $\alpha$ is the continuum slope in $f_\nu$. To account for the finite filter width and IGM absorption, we approximate each filter response as a top-hat between wavelengths $\lambda_{i,-}$ and $\lambda_{i,+}$. The predicted flux density in filter $i$ is
\begin{equation}
F_i^{\rm model}=
\frac{
\displaystyle\int_{\lambda_{i,-}}^{\lambda_{i,+}}
f_\nu(\lambda)T_{\rm IGM}(\lambda_{\rm rest})
\frac{d\lambda}{\lambda}
}{
\displaystyle\int_{\lambda_{i,-}}^{\lambda_{i,+}}
\frac{d\lambda}{\lambda}
},
\label{eq:M1450_band_response}
\end{equation}
where $\lambda_{\rm rest}=\lambda/(1+z)$ and $T_{\rm IGM}$ is the IGM transmission function defined in Equation~\ref{eq:mock_igm_transmission}.

We compare the predicted flux densities with the observed photometry using a Gaussian likelihood based on the extinction-corrected total flux densities and their uncertainties in the selected bands. We require $A_{1450}>0$ and adopt a Gaussian prior $\alpha\sim\mathcal{N}(0.5,1.5^2)$ restricted to $-3\leq\alpha\leq4$. Fitting in flux space allows us to retain finite negative and low-significance flux measurements.

We convert the fitted flux density at rest-frame 1450~\AA\ to an absolute AB magnitude:
\begin{equation}
\begin{aligned}
M_{1450}={}&23.9-2.5\log_{10}\left(\frac{A_{1450}}{\mu\mathrm{Jy}}\right)\\
&-\mathrm{DM}(z)+2.5\log_{10}(1+z),
\end{aligned}
\label{eq:M1450_absolute}
\end{equation}
where $\mathrm{DM}(z)$ is the distance modulus in the adopted Planck 2018 cosmology \citep{Planck2020}. We adopt the posterior median of $M_{1450}$ as the absolute magnitude of each source. The fitted slope $\alpha$ is used only to estimate $M_{1450}$. The continuum slopes $\beta_{\rm UV}$ and $\beta_{\rm opt}$ used for the Classical V-shaped selection are measured separately in Section~\ref{sec:beta}.

\subsection{\texorpdfstring{$\beta_{\rm UV}$ and $\beta_{\rm opt}$}{β\_UV and β\_opt}}
\label{sec:beta}

We characterize the rest-frame UV and optical continua using the power-law slopes $\beta_{\rm UV}$ and $\beta_{\rm opt}$, respectively, defined by $f_\lambda\propto\lambda^\beta$. Whenever both slopes can be reliably measured from NIRSpec/PRISM spectra, we adopt the spectroscopic measurements; otherwise, we derive them from broadband photometry following \citet{ZhangC2026c}.
For the photometric measurements, we estimate the two slopes over rest-frame wavelength intervals of $1216$--$3645\,\AA$ and $3500$--$7000\,\AA$, respectively.
For PRISM spectra, we convert the observed flux densities from $f_\nu$ to $f_\lambda$ and shift the wavelengths to the rest frame. Following \citet{deGraaff2025}, we fit a broken power law with the break fixed at $3645\,\AA$. The UV and optical branches share a single intercept at the break:
\begin{equation}
f_\lambda(\lambda)=A
\begin{cases}
(\lambda/\lambda_{\rm b})^{\beta_{\rm UV}},
& \lambda\leq\lambda_{\rm b},\\
(\lambda/\lambda_{\rm b})^{\beta_{\rm opt}},
& \lambda>\lambda_{\rm b},
\end{cases}
\end{equation}
where $\lambda_{\rm b}=3645$~\AA\ is fixed at the Balmer limit \citep{Kocevski2025}, and $A$ is the continuum flux density at the break.
The fit is performed in logarithmic space with inverse-variance weighting, using finite, positive spectral fluxes and uncertainties over 1200--7000~\AA. To minimize emission-line contamination, we mask pixels within $50\,\text{\AA}$ of Ly$\alpha$, [O\,II] $\lambda\lambda3727,3729$, [Ne\,III] $\lambda\lambda3869,3968$, He\,I $\lambda3889$ and $\lambda5876$, H$\delta$, H$\gamma$, H$\beta$, [O\,III] $\lambda\lambda4959,5007$, and H$\alpha$. We require at least 12 valid pixels overall, including at least five on either side of the break to measure both slopes. Slope uncertainties are estimated from 500 Monte Carlo (MC) realizations by perturbing the fluxes according to their measurement uncertainties and repeating the fit.

For sources without suitable PRISM spectra, we measure the slopes from broadband photometry. We select filters with rest-frame pivot wavelengths within the corresponding UV and optical intervals, using the AUTO-scaled total fluxes and Milky Way extinction corrections described in Section~\ref{sec:M1450}. After converting the corrected flux densities from $f_\nu$ to $f_\lambda$ at the observed filter pivot wavelengths, we fit independent power laws in logarithmic space using unweighted linear regression. Each fit requires at least two bands with finite, positive fluxes and uncertainties. For two-band fits, we propagate the photometric uncertainties to estimate the slope uncertainty; for fits with three or more bands, we estimate it from the fit residuals. The available filter combinations vary with redshift and field coverage. Typically, the UV continuum is sampled by HST and NIRCam filters from F606W/F814W to F277W, while the optical continuum is sampled by NIRCam filters from F150W to F480M. At $4.5\leq z<6.5$, the typical combinations are F090W--F200W and F277W--F444W, respectively. We also apply this photometric procedure to the one empirical template without suitable PRISM measurements. The common AUTO scaling does not affect the slopes, although wavelength-dependent flux and extinction corrections can.

\begin{figure}[!ht]
\centering
\includegraphics[width=\columnwidth]{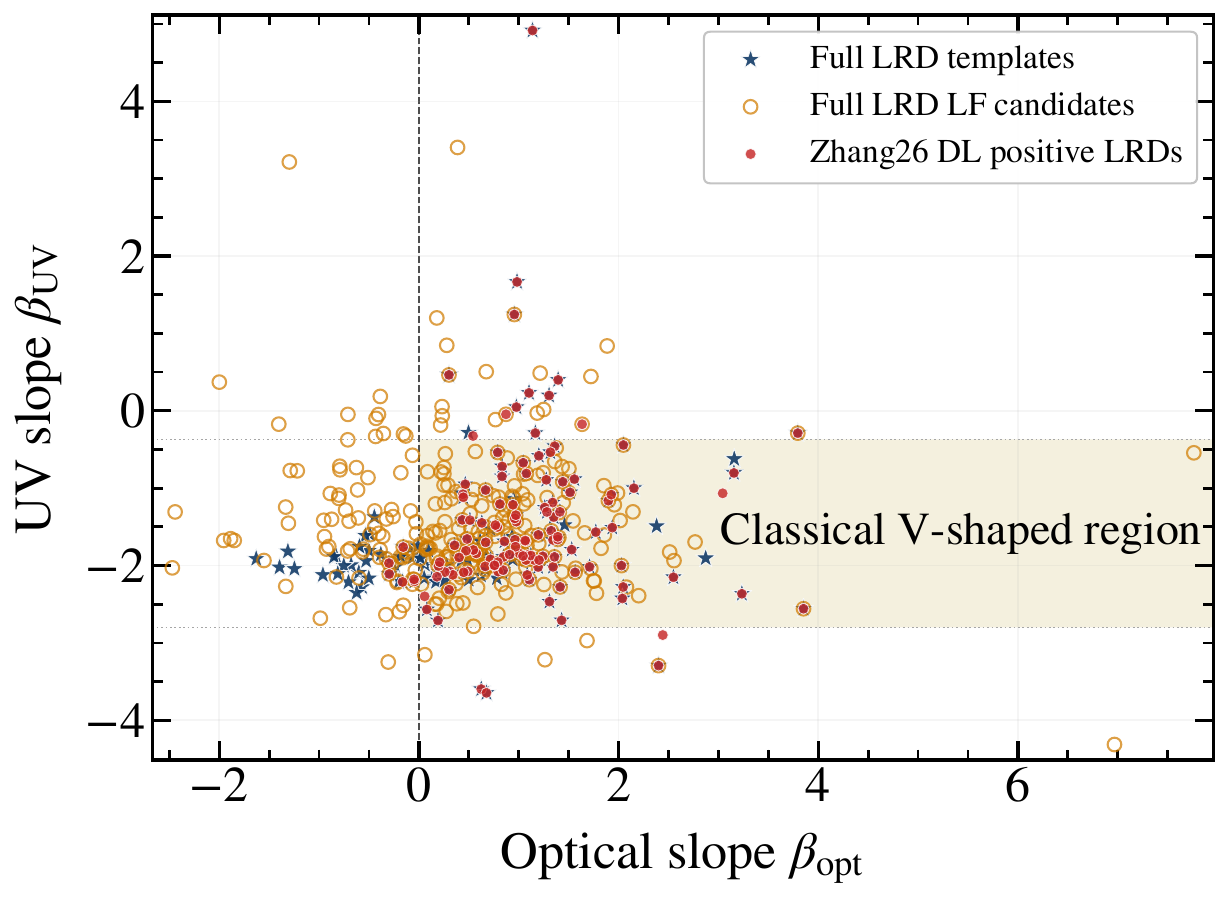}
\caption{Distribution of LRDs in the \(\beta_{\rm opt}\)--\(\beta_{\rm UV}\) plane. Blue stars, orange circles, and red points represent the 173 empirical templates, 290 Full LRD candidates with measurable slope pairs, and 125 spectroscopically confirmed LRDs used to train and validate the Zhang26 classifier, respectively. Of these, 122, 185, and 102 fall within the Classical V-shaped region (shaded), defined by \(\beta_{\rm opt}>0\) and \(-2.8<\beta_{\rm UV}<-0.37\). The samples may overlap.}
\label{fig:beta_beta}
\end{figure}

Following \citet{Kocevski2025}, we define Classical V-shaped candidates as sources satisfying $\beta_{\rm opt}>0$ and $-2.8<\beta_{\rm UV}<-0.37$. We apply these criteria to the measured slopes; measurement uncertainties and differences between spectroscopic and photometric estimates may affect the classification of sources near the selection boundaries. Of the 299 Full LRD candidates in our LF sample, 290 have both slopes measured, while the remaining eight are retained only in the Full LRD sample. 
In the redshift interval $3.0\leq z<8.5$, 185 of the 299 candidates satisfy the Classical V-shaped criteria.

Figure~\ref{fig:beta_beta} compares the slope distributions of the LF candidates, empirical templates, and Zhang26 positive sample. For the latter, we measure both slopes from the available PRISM spectra using the same spectroscopic procedure; both are measurable for 125 of the 127 sources.

\subsection{Simulated LRDs}
\label{sec:Simulated_LRDs}

We estimate the imaging-selection completeness using injection--recovery simulations based on an empirical library of spectroscopically confirmed LRDs (see also \citealt{Ma2026}). Each template represents a distinct source and provides an adopted spectroscopic redshift, a NIRSpec/PRISM spectrum, and associated multi-band NIRCam imaging and photometry for constructing mock spectra and images. The template library serves as the input to the selection-function simulations; it is distinct from the image-selected candidate sample whose LF we measure.

After accounting for sources appearing in more than one input sample, the library contains 173 unique LRDs: 93 from \citet{deGraaff2025}, 61 from \citet{Barro2026}, 15 from \citet{Hviding2025}, and four additional spectroscopically confirmed LRDs from the positive sample of \citet{ZhangC2026c}. The spectra of the four additional sources are shown in Appendix~\ref{app:TemplateCatalog} and Figure~\ref{fig:manual}. We measure their continuum slopes as described in Section~\ref{sec:beta}; for the one template without suitable PRISM slope measurements, we use the photometric measurement described there. Of the 173 templates, 122 satisfy $\beta_{\rm opt}>0$ and $-2.8<\beta_{\rm UV}<-0.37$. We use all 173 templates for the Full LRD simulations and this 122-source subset for the Classical V-shaped simulations.

We perform the simulations on a grid spanning $3.0\leq z\leq8.5$ and $-22.0\leq M_{1450}\leq-15.0$, with spacings of $\Delta z=0.5$ and $\Delta M_{1450}=0.5$ mag. For each grid node, we select templates from the LF redshift bin containing the target redshift and its two adjacent bins, where available. To account for differences between the template and target redshifts, we assign each template a weight:
\begin{equation}
w_t(z)=
\begin{cases}
1, & \text{template in the target bin},\\
\exp(-|z_t-z|/\tau_z), & \text{template in an adjacent bin},
\end{cases}
\label{eq:mock_template_weights}
\end{equation}
where $z_t$ is the template redshift and $\tau_z=0.5$. We retain only templates for which at least 50\% of the response in each of the seven filters used by the deep-learning classifier falls within the observed spectral coverage. 
Each eligible template is injected once per field and grid node. Across the 15 survey fields, this procedure yields 192,150 Full LRD injections, including 137,025 injections from the Classical V-shaped template subset.
Specifically, let $N_{\rm Full}(z)$ and $N_{\rm V}(z)$ denote the numbers of templates eligible for injection at target redshift $z$ in the Full LRD and Classical V-shaped libraries, respectively. Across the 12 redshift nodes, these counts sum to $\sum_z N_{\rm Full}(z)=854$ and $\sum_z N_{\rm V}(z)=609$ template--redshift combinations. We inject each eligible template once at each of the 15 magnitude nodes in each of the 15 survey fields, yielding $15\times15\times854=192{,}150$ Full LRD injections and $15\times15\times609=137{,}025$ Classical V-shaped injections. Because a template can be used at multiple redshift nodes, 854 and 609 are not counts of distinct sources.
Below, we describe how the mock spectra and images are constructed and how the recovered sources are used to determine the completeness.

% \Huanian{How to get those two numbers}. 

\subsubsection{Mock Spectra}

We construct each mock spectrum from the empirical NIRSpec/PRISM spectrum of its template. First, we calibrate the observed $f_\nu$ spectrum against the template's AUTO-scaled total-flux NIRCam photometry. For each filter, we calculate the synthetic flux density by integrating the spectrum over the full filter transmission curve and compare it with the corresponding catalog measurement. We use only filters with at least 98\% spectral coverage and photometric signal-to-noise ratios of at least 2. The resulting flux-correction factors are interpolated in logarithmic space as a function of the filter pivot wavelength and applied to the spectrum. We then shift the calibrated spectrum to the rest frame using $\lambda_{\rm rest}=\lambda_{\rm obs}/(1+z_{\rm temp})$, where $z_{\rm temp}$ is the template redshift.

% To remove the IGM imprint at the original template redshift, we smooth the calibrated spectrum with a one-pixel Gaussian kernel and fit a power-law continuum over rest-frame 1250--1800~\AA. We extrapolate this continuum to replace the spectrum at $\lambda_{\rm rest}<1216$~\AA. We then normalize the spectrum by its flux density at rest-frame 1450~\AA, obtaining a dimensionless spectral shape, $S_\nu(\lambda_{\rm rest})$, with $S_\nu(1450\,\text{\AA})=1$. We interpolate the spectrum in logarithmic wavelength and flux density. Outside the observed spectral range, we extrapolate the fitted UV power law at shorter wavelengths and assume a constant $f_\nu$ at longer wavelengths. \Huanian{I do not know the details here, but make sure it is correct.}

To suppress the IGM imprint at the template redshift, we smooth the photometry-calibrated $f_\nu$ spectrum with a Gaussian of standard deviation one spectral pixel and fit a power law over rest-frame $1250$--$1800\,\AA$. When fewer than five valid pixels are available in this interval, we fit up to the 50 bluest valid pixels instead. We replace the smoothed spectrum at $\lambda_{\rm rest}<1216\,\AA$ with the fitted power-law extrapolation. We normalize the resulting spectrum to its interpolated flux density at rest-frame $1450\,\AA$, obtaining a dimensionless shape $S_\nu(\lambda_{\rm rest})$ with $S_\nu(1450\,\AA)=1$. Within the template's spectral coverage, we interpolate in logarithmic wavelength and flux density. Beyond its blue edge, we extrapolate the fitted UV power law; beyond its red edge, we hold $f_\nu$ constant at the median value of the reddest 5\% of spectral pixels.

For each target redshift, we apply the following IGM transmission function to the rest-frame spectrum:
\begin{equation}
T_{\rm IGM}(\lambda_{\rm rest})=
\begin{cases}
1, & \lambda_{\rm rest}\geq1216\,\text{\AA},\\
0.03, & 912\,\text{\AA}\leq\lambda_{\rm rest}<1216\,\text{\AA},\\
0, & \lambda_{\rm rest}<912\,\text{\AA}.
\end{cases}
\label{eq:mock_igm_transmission}
\end{equation}
We then scale the spectral shape to the target absolute magnitude $M_{1450}^{\rm mock}$ and redshift $z$. The corresponding observed flux density at rest-frame 1450~\AA, $f_{\nu,1450}^{\rm mock}$, is obtained by inverting Equation~\ref{eq:M1450_absolute}. The resulting observed-frame mock spectrum is
\begin{equation}
f_{\nu,\rm mock}^{\rm obs}(\lambda_{\rm obs})=
f_{\nu,1450}^{\rm mock}
S_\nu(\lambda_{\rm rest})
T_{\rm IGM}(\lambda_{\rm rest}),
\label{eq:mock_observed_spectrum}
\end{equation}
where $\lambda_{\rm rest}=\lambda_{\rm obs}/(1+z)$.

Finally, we calculate the synthetic flux density in each NIRCam filter by integrating the mock spectrum over its transmission curve:
\begin{equation}
\left\langle f_{\nu,i}\right\rangle=
\frac{\displaystyle\int f_{\nu,\rm mock}^{\rm obs}(\lambda)R_i(\lambda)\,d\lambda/\lambda}
{\displaystyle\int R_i(\lambda)\,d\lambda/\lambda},
\label{eq:mock_synthetic_photometry}
\end{equation}
where $R_i(\lambda)$ is the transmission curve of filter $i$. We consider nine filters: F115W, F150W, F200W, F277W, F356W, F410M, F430M, F444W, and F480M. These synthetic flux densities set the total fluxes of the corresponding mock images.

\subsubsection{Mock Images}

We use the multi-band NIRCam cutouts associated with each empirical template to reproduce its wavelength-dependent morphology. For each target filter, we construct a mock image by interpolating the template morphology to the corresponding rest-frame wavelength, accounting for the change in angular size with redshift, and convolving the result with an appropriate PSF (point spread function).

First, we subtract the local background from each template cutout and estimate its intrinsic surface-brightness profile, $T_j$, through regularized Wiener deconvolution using the corresponding PSF. The regularization suppresses noise amplification during deconvolution. We retain signed pixel values and align the centroid of each reconstructed profile with that of the observed cutout.

For each target filter $i$, we calculate the rest-frame pivot wavelength, $\lambda_{i,\rm rest}=\lambda_{i,\rm pivot}/(1+z)$. We interpolate between the intrinsic template profiles $T_j$ and $T_k$ in logarithmic rest-frame wavelength to obtain the morphology at this wavelength. Assuming a fixed physical source size, we rescale the angular size according to
\begin{equation}
s(z)=\frac{D_A(z_{\rm temp})}{D_A(z)},
\end{equation}
where $D_A$ is the angular-diameter distance. When the target rest-frame wavelength falls outside the available template imaging range, we adopt the nearest available profile.

% We construct a spectrum-weighted PSF for each target filter using \texttt{STPSF} (version 2.2.0; reference data version 2.3.0). 
We construct a spectrum-weighted PSF for each target filter using \texttt{STPSF}\footnote{\url{https://github.com/spacetelescope/stpsf}; software version 2.2.0 and reference data version 2.3.0.}
Specifically, we generate nine monochromatic PSFs at quantiles of the filter's $R_i(\lambda)/\lambda$ response and combine them using weights determined by the redshifted mock spectrum, filter throughput, and adopted IGM transmission. The PSFs are evaluated at the default detector-center position. We approximate the effects of mosaic resampling by applying filter-dependent Gaussian broadening.

We then rescale the interpolated intrinsic profile by $s(z)$ and convolve it with the spectrum-weighted PSF. Negative pixels are clipped, and the resulting profile, $P_i(x,y)$, is normalized to unit total flux. The final mock image in filter $i$ is
\begin{equation}
I_i^{\rm source}(x,y)=
\left\langle f_{\nu,i}\right\rangle P_i(x,y),
\label{eq:mock_source_image}
\end{equation}
where $\langle f_{\nu,i}\rangle$ is the synthetic total flux density calculated from Equation~\ref{eq:mock_synthetic_photometry}.

We inject the mock sources into the observed NIRCam mosaics within the usable NIRCam--MSA intersection of each field. Each injection is performed on the original mosaic, preserving the real background, noise, and neighboring sources; we additionally include Poisson noise from the injected source. This procedure retains the actual depth and filter coverage of each field, and mock sources are inserted only into filters with available observations. The detection and classification pipeline uses seven NIRCam filters.

\subsubsection{Source Recovery}

We process the injected sources using the same detection and selection procedures applied to the observed LRD candidates. Sources are detected in F444W using local cutouts of the observed mosaics, with the detection noise estimated from the local weight maps and image backgrounds. We then apply the field-specific photometric parent-sample criteria (Appendix~\ref{app:zhang26_photometric_selection}) and the pretrained deep-learning classifier of \citet{ZhangC2026c}, adopting $p_{\rm LRD}\geq0.8$.

Following the field-dependent photometric pre-selection of \citet{ZhangC2026c} (see Appendix~\ref{app:zhang26_photometric_selection}), we treat fields according to the availability of EAZY photometric redshifts. 
For the 12 fields with available EAZY catalogs, we derive photometric redshifts from the recovered seven-band aperture photometry and require $3<z_{\rm phot,7band}\leq12$ and $2\leq a_{\rm image}\leq5$ pixels.
For the remaining three fields, where the photometric-redshift cut cannot be applied, we follow their more restrictive size criterion of $2\leq a_{\rm image}\leq4$ pixels.
For simulated sources, we use the EAZY best-fit redshift, $z_{\rm EAZY}$, to apply the photometric-redshift selection. The input redshift assigned during injection determines the redshift bin used in the LF completeness calculation. 
For observed candidates without reliable spectroscopic redshifts, we use the catalog median photometric redshift, $z_{\rm phot,50}$.

The recovery process accounts for source detection, photometric preselection, and deep-learning classification. We retain the original template classification when defining the Full LRD and Classical V-shaped mock populations; we do not remeasure $M_{1450}$, $\beta_{\rm UV}$, or $\beta_{\rm opt}$ after injection. Consequently, our imaging-selection completeness does not account for sources scattering across the Classical V-shaped selection boundaries or migrating between LF magnitude and redshift bins.

\subsection{Completeness Correction}
\label{sec:completeness_correction}

We account for three sources of incompleteness or contamination in the LF measurements: imaging-selection incompleteness, photometric-sample contamination, and incomplete spectroscopic acquisition. 
% The photometric LF is corrected for imaging-selection incompleteness and sample contamination, whereas the spectroscopic LF additionally accounts for incomplete spectroscopic acquisition.
Both LFs account for imaging-selection incompleteness. The photometric LF also corrects for candidate contamination, while the spectroscopic LF corrects for incomplete acquisition of Grade-3 spectra.
We calibrate these corrections independently for the Full LRD and Classical V-shaped populations.

The imaging-selection and spectroscopic completeness functions are evaluated as functions of absolute magnitude, redshift, and survey field, and enter the effective-volume calculations in Section~\ref{sec:binned_LF}. The photometric-sample purity, in contrast, is estimated for individual candidates and enters the numerator of the photometric LF. In the following, $k$ denotes the LRD population.
%and we omit the Monte Carlo realization index for clarity.

\subsubsection{Photometric and Deep-learning Selection Completeness}
\label{sec:phot_completeness}

We quantify imaging-selection completeness using the injection--recovery simulations described in Section~\ref{sec:Simulated_LRDs}. The selection process consists of three successive stages: source detection, photometric parent-sample selection, and deep-learning classification. For each cell $(M_{1450},z,f)$, we calculate the weighted number of mock sources passing each stage. Specifically,
\begin{equation}
W_{s,k}=\sum_{t\in\mathcal{T}_{s,k}}w_t(z),
\end{equation}
where $s\in\{\mathrm{inj},\mathrm{det},\mathrm{phot},\mathrm{DL}\}$ denotes the injection, detection, photometric selection, and deep-learning selection stages, respectively; $\mathcal{T}_{s,k}$ is the corresponding set of mock sources for population $k$; and $w_t(z)$ is the template weight defined in Equation~\ref{eq:mock_template_weights}. Templates in the target redshift bin contribute a weight of one, while eligible templates from adjacent bins contribute less according to their separation from the target redshift.

The conditional completeness at each stage is given by
\begin{equation}
\begin{aligned}
C_{\mathrm{det},k}
&=\frac{W_{\mathrm{det},k}}{W_{\mathrm{inj},k}},\\
C_{\mathrm{phot|det},k}
&=\frac{W_{\mathrm{phot},k}}{W_{\mathrm{det},k}},\\
C_{\mathrm{DL|phot},k}
&=\frac{W_{\mathrm{DL},k}}{W_{\mathrm{phot},k}}.
\end{aligned}
\label{eq:selection_completeness_factors}
\end{equation}
The total imaging-selection completeness is therefore
\begin{equation}
\begin{aligned}
C_{\mathrm{img},k}
&=C_{\mathrm{det},k}
C_{\mathrm{phot|det},k}
C_{\mathrm{DL|phot},k}\\
&=\frac{W_{\mathrm{DL},k}}{W_{\mathrm{inj},k}}.
\end{aligned}
\label{eq:image_completeness_product}
\end{equation}
Thus, $C_{\mathrm{img},k}$ is the weighted fraction of injected sources that pass the complete imaging-selection procedure. We evaluate this quantity separately for the Full LRD and Classical V-shaped populations using their respective template libraries.

To account for the finite number of empirical templates, we estimate the uncertainty in the recovery fraction using a moment-matched Jeffreys Beta approximation. The effective sample size of the weighted template population is
\begin{equation}
N_{\mathrm{eff},k}
=\frac{\left(\sum_t w_t\right)^2}{\sum_t w_t^2},
\label{eq:weighted_effective_sample_size}
\end{equation}
where the sums include all eligible templates in the corresponding grid cell. We propagate these completeness uncertainties through the effective-volume and LF calculations.

\begin{figure*}[!ht]
\centering
\includegraphics[width=0.49\textwidth]{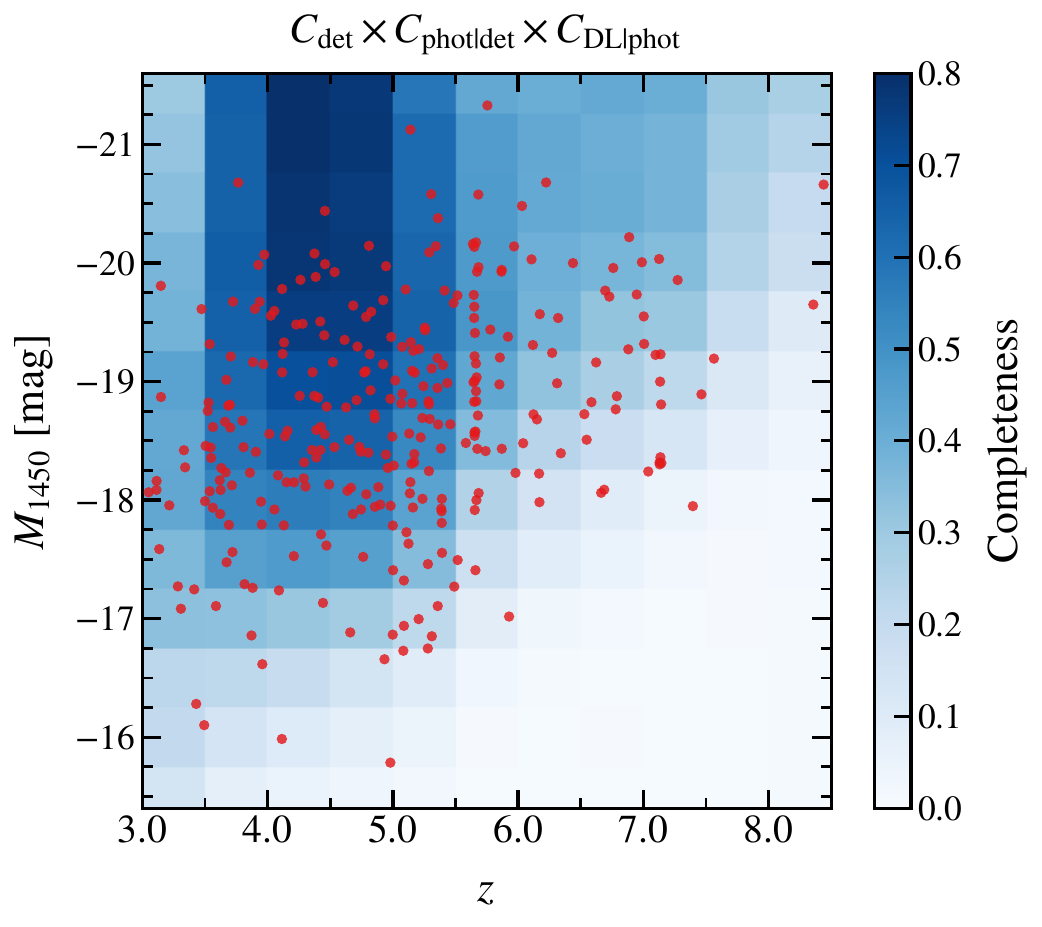}
\hfill
\includegraphics[width=0.49\textwidth]{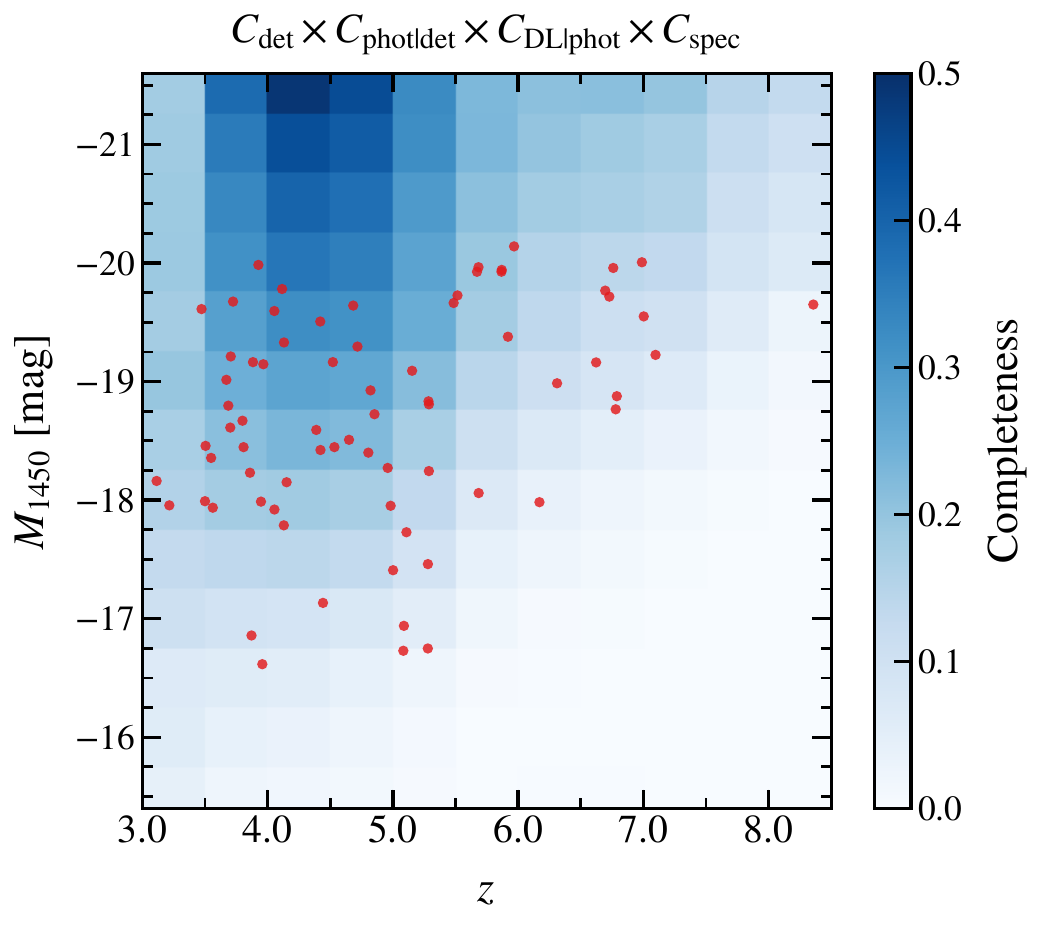}
\caption{
Selection functions for the Full LRD population in the \(M_{1450}\)--\(z\) plane. The left and right panels show the image-selection completeness, \(C_{\rm img}\), and the combined image-selection and spectroscopic completeness, \(C_{\rm img}C_{\rm spec}\), respectively. Red points mark the 298 photometric candidates and 72 Grade-3-confirmed LRDs used in the corresponding LF calculations. The selection functions are calibrated using 173 empirical templates across 15 fields, with field averaging weighted by usable NIRCam--MSA area. The color scale indicates the final completeness.} %Each \(\Delta z=0.5\) cell shows the comoving-volume-weighted completeness between its bounding redshift nodes.}
\label{fig:full_lrd_selection_functions}
\end{figure*}

\begin{figure*}[!ht]
\centering
\includegraphics[width=0.49\textwidth]{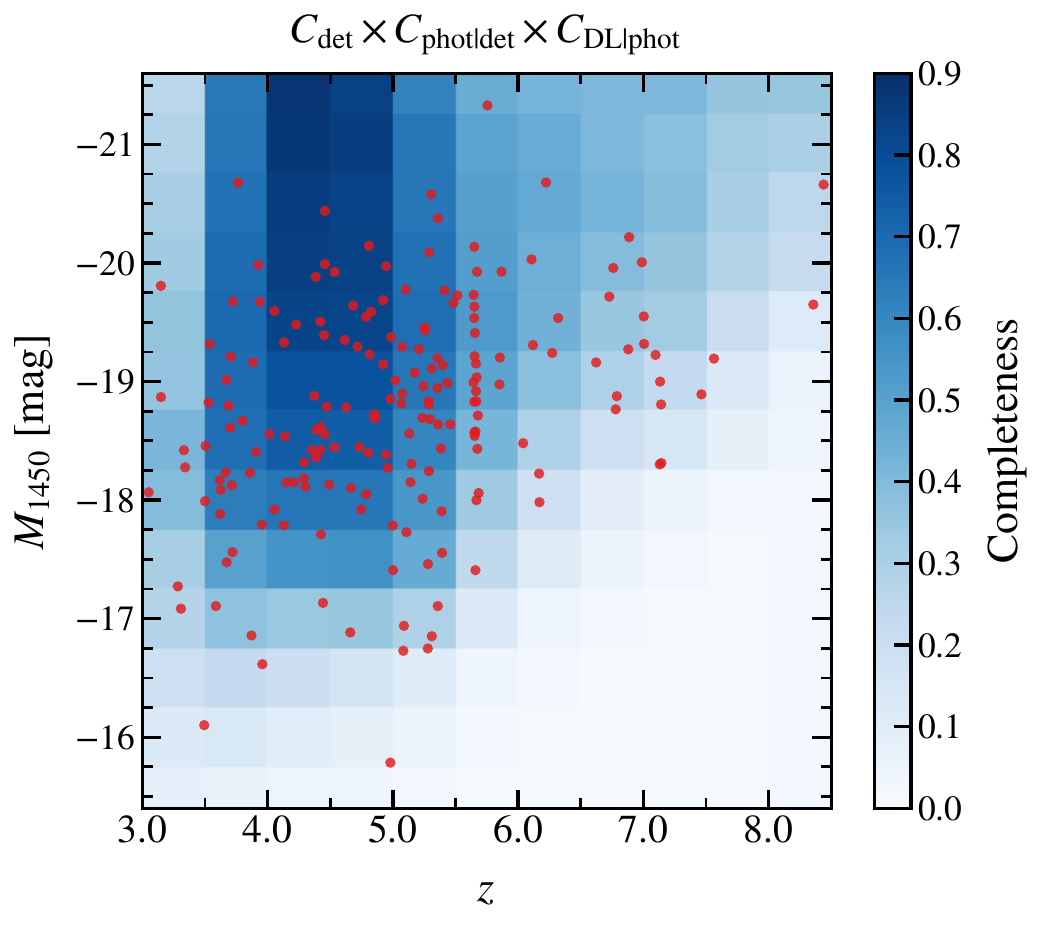}
\hfill
\includegraphics[width=0.49\textwidth]{figure/classical_vshape_image_selection_function.pdf}
\caption{
Same as Figure~\ref{fig:full_lrd_selection_functions}, but for the Classical V-shaped population. The selection functions are calibrated using 122 empirical templates satisfying \(\beta_{\rm opt}>0\) and \(-2.8<\beta_{\rm UV}<-0.37\). Red points mark the 185 photometric candidates and 52 Grade-3-confirmed LRDs used in the corresponding LF calculations.
}
\label{fig:classical_vshape_selection_functions_comparison}
\end{figure*}

The resulting imaging-selection completeness functions for the Full LRD and Classical V-shaped populations are shown in the left panels of Figures~\ref{fig:full_lrd_selection_functions} and~\ref{fig:classical_vshape_selection_functions_comparison}, respectively.

\subsubsection{Photometric Sample Purity}
\label{sec:purity}

We estimate the photometric-sample purity using available spectroscopic information and published LRD classifications \citep{deGraaff2025,Hviding2025,Barro2026}. Following the classification scheme in Section~\ref{sec:LRD_samples}, we use the $D$ and $R$ samples as positive and negative labels, respectively, to estimate the LRD membership probabilities of the unclassified ($U$) candidates. Treating all $R$ sources as non-LRDs may lead to a conservative estimate of the sample purity if some are genuine LRDs.

We model the LRD membership probability of each photometric candidate using a population-specific logistic-regression model with four photometric and redshift predictors and field-dependent offsets \citep{McCullaghNelder1989}. The predictors are the F444W aperture magnitude, $m_{444,i}$; the colors $c_{277,i}=(F277W-F444W)_i$ and $c_{150,i}=(F150W-F444W)_i$; the catalog EAZY median photometric redshift, $z_{\mathrm{phot,50},i}$; and the survey field $f(i)$. The model is
\begin{equation}
\begin{aligned}
\operatorname{logit}(p_{k,i})
={}&b_{0,k}+\sum_{j=1}^{4}b_{j,k}x_{j,i}\\
&+\boldsymbol{\gamma}_k^{\mathsf{T}}\boldsymbol{\delta}_i
+u_{k,f(i)},
\end{aligned}
\label{eq:purity_model}
\end{equation}
where $p_{k,i}$ is the probability that candidate $i$ belongs to LRD population $k$, and $\operatorname{logit}(p)=\ln[p/(1-p)]$. The centered predictors are $x_{j,i}=\{m_{444,i}-25.5,\ c_{277,i}-1,\ c_{150,i}-2,\ (z_{\mathrm{phot,50},i}-6)/2\}$, respectively. For missing colors or photometric redshifts, we set the corresponding centered predictors to zero and use three binary indicators, $\boldsymbol{\delta}_i$, to identify missing measurements. The coefficients $\boldsymbol{\gamma}_k$ account for potential differences associated with missing data, while $u_{k,f(i)}$ captures field-to-field variations.

We fit the model independently for the Full LRD and Classical V-shaped populations using their respective $D$ and $R$ samples within the footprint-restricted parent catalogs, before applying the final redshift and magnitude cuts. The training samples contain 328 and 189 labeled candidates for the two populations, respectively. We adopt independent, zero-centered Gaussian priors for the regression coefficients, with standard deviations of 5 for the intercept, 3, 2, 2, and 2 for the four predictor coefficients, and 1.5 for the missing-data coefficients. The field offsets have Gaussian priors with standard deviation 0.8, allowing partial pooling across survey fields \citep{GelmanHill2007}. We obtain maximum a posteriori estimates and approximate the parameter posterior using a Laplace approximation \citep{TierneyKadane1986}.

In each Monte Carlo realization, we draw model parameters from the approximated posterior and calculate the membership probabilities of the unresolved ($U$) candidates. Confirmed $D$ sources are counted as LRDs, while $R$ sources are treated as non-LRDs. We assign each $U$ candidate an LRD identity through a Bernoulli draw with probability $p_{k,i}$. The resulting number of genuine LRDs in each $(M_{1450},z)$ bin is
\begin{equation}
N_{\mathrm{true},k}
=N_{D,k}+\sum_{i\in U_k}X_{k,i},
\label{eq:purity_latent_count}
\end{equation}
where $N_{D,k}$ is the number of confirmed LRDs in the bin and $X_{k,i}\sim\mathrm{Bernoulli}(p_{k,i})$ indicates the LRD identity of each unresolved candidate. The resulting photometric LF reflects uncertainty in the estimated sample purity and in the LRD status of unconfirmed candidates.

\subsubsection{Spectroscopic Completeness}
\label{sec:spec_completeness}

The spectroscopic LF uses confirmed LRDs with direct DJA Grade-3 spectra. We define spectroscopic completeness as the probability that an image-selected candidate has a direct Grade-3 spectrum, regardless of its LRD classification.

We adopt the same logistic-regression framework as in Equation~\ref{eq:purity_model} to estimate the Grade-3 acquisition probability, $q_{k,i}$. We use the same predictors, prior widths, and treatment of missing measurements as in the purity model described in Section~\ref{sec:purity}, but fit the model coefficients separately. All candidates with direct Grade-3 spectra are assigned positive labels, while the remaining candidates are assigned negative labels.

In each MC realization, we evaluate the Grade-3 acquisition probabilities for the mock sources that pass the full image-selection procedure. The spectroscopic completeness in each $(M_{1450},z,f)$ cell is their template-weighted mean probability:
\begin{equation}
C_{\mathrm{spec},k}
=
\frac{
\sum_{t\in\mathcal{T}_{\mathrm{DL},k}}w_tq_{k,t}
}{
\sum_{t\in\mathcal{T}_{\mathrm{DL},k}}w_t
},
\label{eq:spec_completeness_weighted}
\end{equation}
where $q_{k,t}$ is the predicted Grade-3 acquisition probability of mock source $t$.

The combined image-selection and spectroscopic completeness is
\begin{equation}
C_{\mathrm{img+spec},k}
=C_{\mathrm{img},k}C_{\mathrm{spec},k}.
\label{eq:combined_spec_completeness}
\end{equation}
We assume that the fitted acquisition probabilities are representative of genuine LRDs at fixed predictor values. Differences in spectroscopic targeting strategies may introduce additional systematic uncertainties.

The combined selection functions for the two populations are shown in the right panels of Figures~\ref{fig:full_lrd_selection_functions} and~\ref{fig:classical_vshape_selection_functions_comparison}. We use $C_{\mathrm{img},k}$ to evaluate the photometric effective volume and $C_{\mathrm{img},k}C_{\mathrm{spec},k}$ to estimate the spectroscopic effective volume, as described in Section~\ref{sec:binned_LF}.

\section{The UV Luminosity Function of LRDs}
\label{sec:LRDLF}

Using the image-selection completeness ($C_{\rm img}$), photometric-sample purity, and spectroscopic completeness ($C_{\rm spec}$), we measure the rest-frame UV luminosity functions of the Full LRD and Classical V-shaped populations defined in Section~\ref{sec:LRD_samples}. The Full LRD population encompasses the broader image-selected sample, whereas the Classical V-shaped population represents the subset satisfying the adopted continuum-slope criteria. Comparing their LFs allows us to quantify how the inferred LRD abundance depends on the population definition.

For each population, we derive two independent LF estimates. The photometric LF is based on the full image-selected candidate sample, with corrections for imaging incompleteness and sample contamination. The spectroscopic LF uses confirmed LRDs with direct DJA Grade-3 spectra and additionally corrects for incomplete spectroscopic acquisition through $C_{\rm spec}$. Both estimates account for imaging-selection incompleteness and are designed to recover the same underlying population. Their comparison also provides an independent consistency check on the inferred LRD number densities.

\subsection{Binned Luminosity Function Estimators}
\label{sec:binned_LF}

We estimate binned luminosity functions using an accessible-volume approach extended to incorporate the field-dependent selection function of our survey \citep{Page&Carrera2000}, equivalent to the binned $1/V_a$ method \citep{Schmidt1968,Avni1980}. For each $(M_{1450},z)$ bin, we define the geometric comoving volume integral $V_{\mathrm{geom}}$, the imaging effective volume integral $V_{\mathrm{img},k}$ weighted by $C_{\mathrm{img},k}$, and the spectroscopic effective volume integral $V_{\mathrm{spec},k}$ weighted jointly by $C_{\mathrm{img},k}$ and $C_{\mathrm{spec},k}$ as
\begin{equation}
\begin{aligned}
V_{\mathrm{geom}}
&=\sum_f\Omega_f
\iint_{\Delta M,\Delta z}
\frac{dV_{\mathrm{c}}}{dz\,d\Omega}\,dz\,dM,\\
V_{\mathrm{img},k}
&=\sum_f\Omega_f
\iint_{\Delta M,\Delta z}
C_{\mathrm{img},k}
\frac{dV_{\mathrm{c}}}{dz\,d\Omega}\,dz\,dM,\\
V_{\mathrm{spec},k}
&=\sum_f\Omega_f
\iint_{\Delta M,\Delta z}
C_{\mathrm{img},k}C_{\mathrm{spec},k}
\frac{dV_{\mathrm{c}}}{dz\,d\Omega}\,dz\,dM.
\end{aligned}
\label{eq:effective_volumes}
\end{equation}
Here, $\Omega_f$ is the usable imaging--MSA intersection area in field $f$, expressed in steradians, $\Delta z$ and $\Delta M$ denote the redshift and absolute-magnitude intervals of the bin, and $dV_{\mathrm{c}}/(dz\,d\Omega)$ is the differential comoving volume element evaluated under the adopted Planck 2018 cosmology \citep{Planck2020}. The index $k$ denotes the LRD population. The selection functions depend on absolute magnitude, redshift, and survey field. We calculate $V_{\mathrm{img},k}$ and $V_{\mathrm{spec},k}$ separately for the Full LRD and Classical V-shaped populations.

The LF is defined as the number density per unit comoving volume and per unit absolute magnitude. We assume Poisson counting statistics in each bin, with an expected count $\lambda$. Adopting a flat prior on $\lambda>0$, we obtain the posterior distribution
\begin{equation}
\lambda\mid N_{\mathrm{obs}}
\sim\mathrm{Gamma}(N_{\mathrm{obs}}+1,1),
\label{eq:poisson_count_posterior}
\end{equation}
where the Gamma distribution has shape $N_{\mathrm{obs}}+1$ and unit rate.

In each MC realization, we adopt the latent purity-corrected count $N_{\mathrm{true},k}$ for the photometric LF and the Grade-3-confirmed LRD count $N_{3,\mathrm{LRD},k}$ for the spectroscopic LF. We draw the corresponding expected counts, $\lambda_{\mathrm{phot},k}$ and $\lambda_{\mathrm{spec},k}$, from Equation~\ref{eq:poisson_count_posterior}. The photometric and spectroscopic LF estimators are
\begin{equation}
\Phi_{\mathrm{phot},k}
=
\frac{\lambda_{\mathrm{phot},k}}
{V_{\mathrm{img},k}},
\label{eq:photometric_lf_estimator}
\end{equation}
and
\begin{equation}
\Phi_{\mathrm{spec},k}
=
\frac{\lambda_{\mathrm{spec},k}}
{V_{\mathrm{spec},k}}.
\label{eq:spectroscopic_lf_estimators}
\end{equation}
The integration over absolute magnitude in Equation~\ref{eq:effective_volumes} provides the normalization per unit magnitude. The spectroscopic completeness enters directly into the effective-volume integral rather than acting as a single multiplicative correction to the LF.

We estimate the LF uncertainties through MC propagation. In each realization, we sample the image-selection recovery probabilities using the moment-matched Jeffreys Beta approximation and the weighted effective sample size defined in Equation~\ref{eq:weighted_effective_sample_size}. We propagate these uncertainties through the effective-volume calculations.

For the photometric LF, we draw the purity-model parameters from the Laplace posterior approximation and sample the LRD identities of unresolved candidates to obtain $N_{\mathrm{true},k}$. For the spectroscopic LF, we draw the spectroscopic-acquisition model parameters and recalculate $C_{\mathrm{spec},k}$. Poisson counting uncertainties are included in both estimators through Equation~\ref{eq:poisson_count_posterior}.

We report the posterior median in each LF bin, with the 16th--84th percentile range as its uncertainty interval. These intervals include Poisson counting uncertainty and uncertainties in the selection and purity corrections estimated from the mock samples and fitted models. They do not include possible systematic effects from source classifications, survey-footprint geometry, or the representativeness of the empirical templates. A bin containing no LRDs can still have a positive posterior LF if its effective volume is nonzero. This prior-dependent value should not be interpreted as a detection.

\subsection{LRD LFs for Two Populations}
\label{sec:LF_two_definitions}

\begin{figure*}[ht!]
\centering

% 3.0 <= z < 4.5
\includegraphics[width=.48\linewidth]{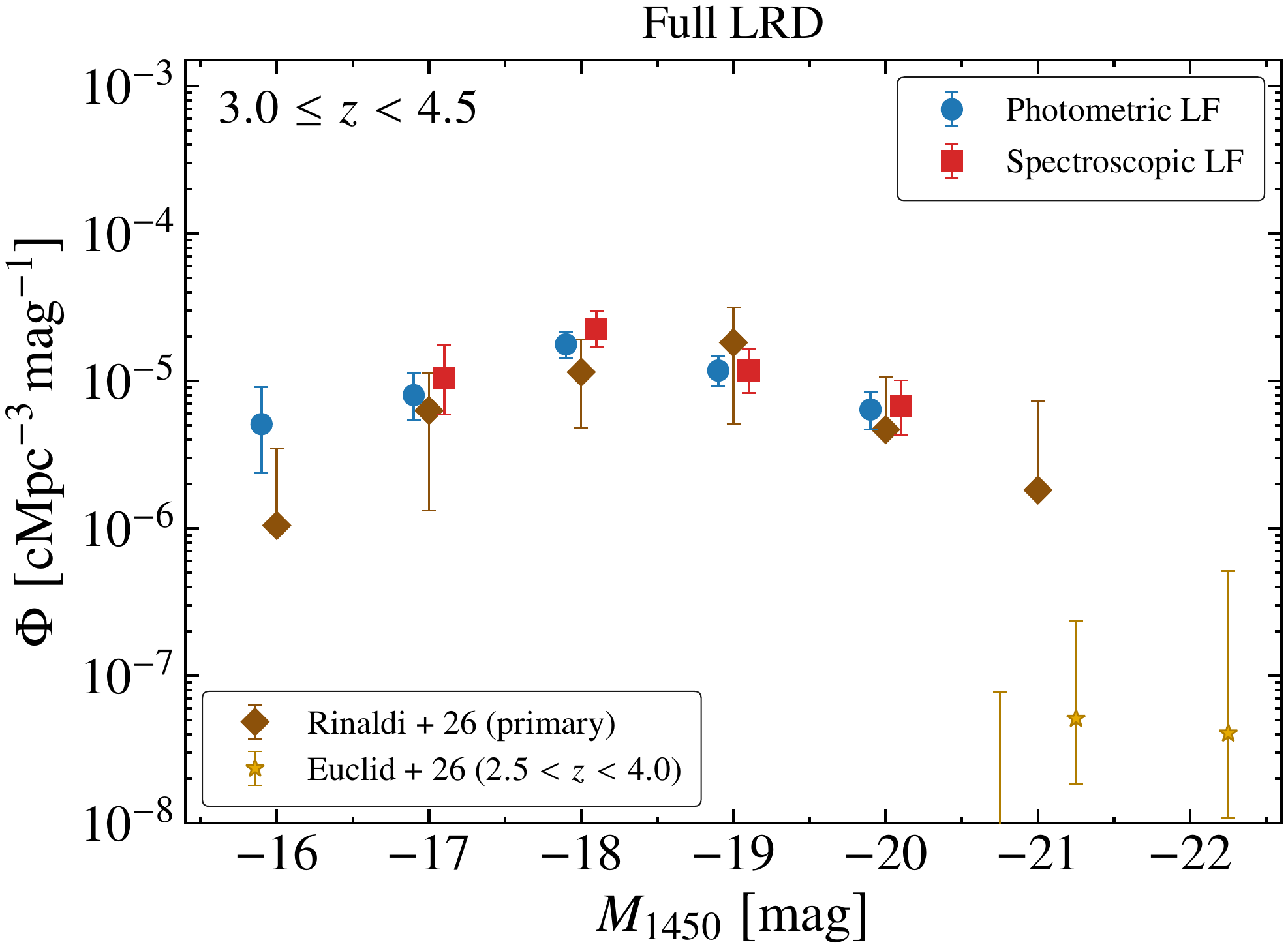}\hfill
\includegraphics[width=.48\linewidth]{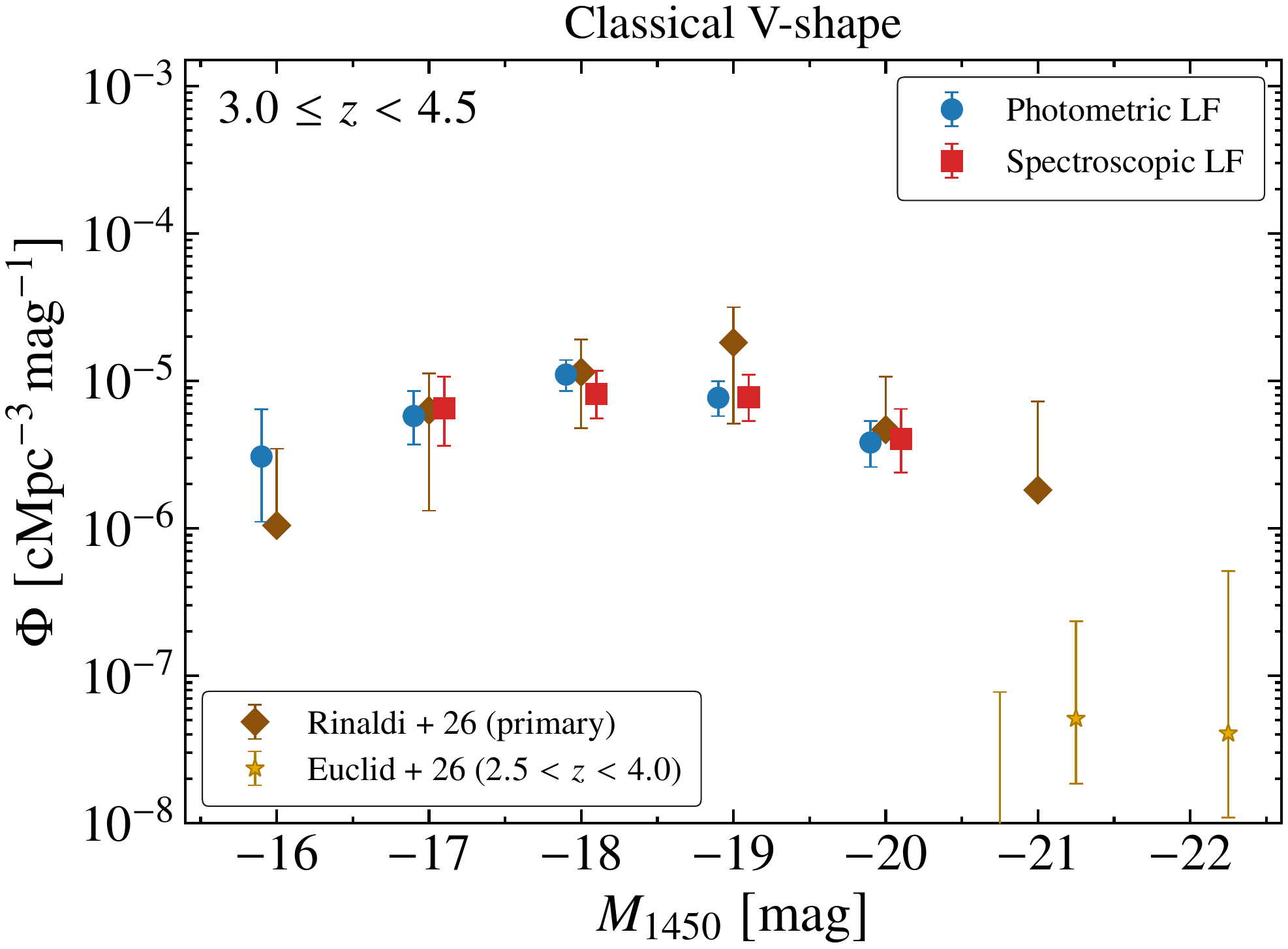}\\[2pt]

% 4.5 <= z < 6.5
\includegraphics[width=.48\linewidth]{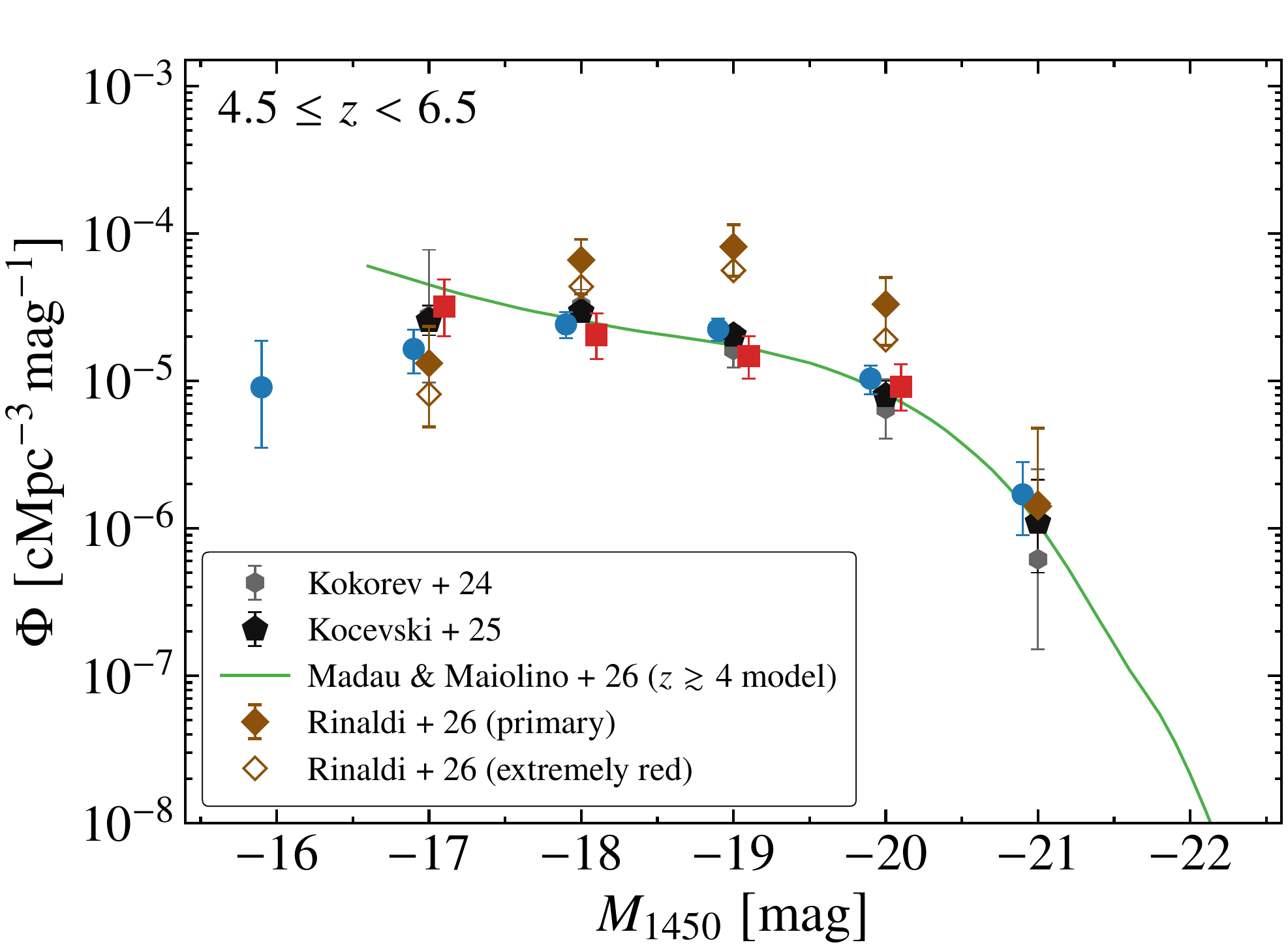}\hfill
\includegraphics[width=.48\linewidth]{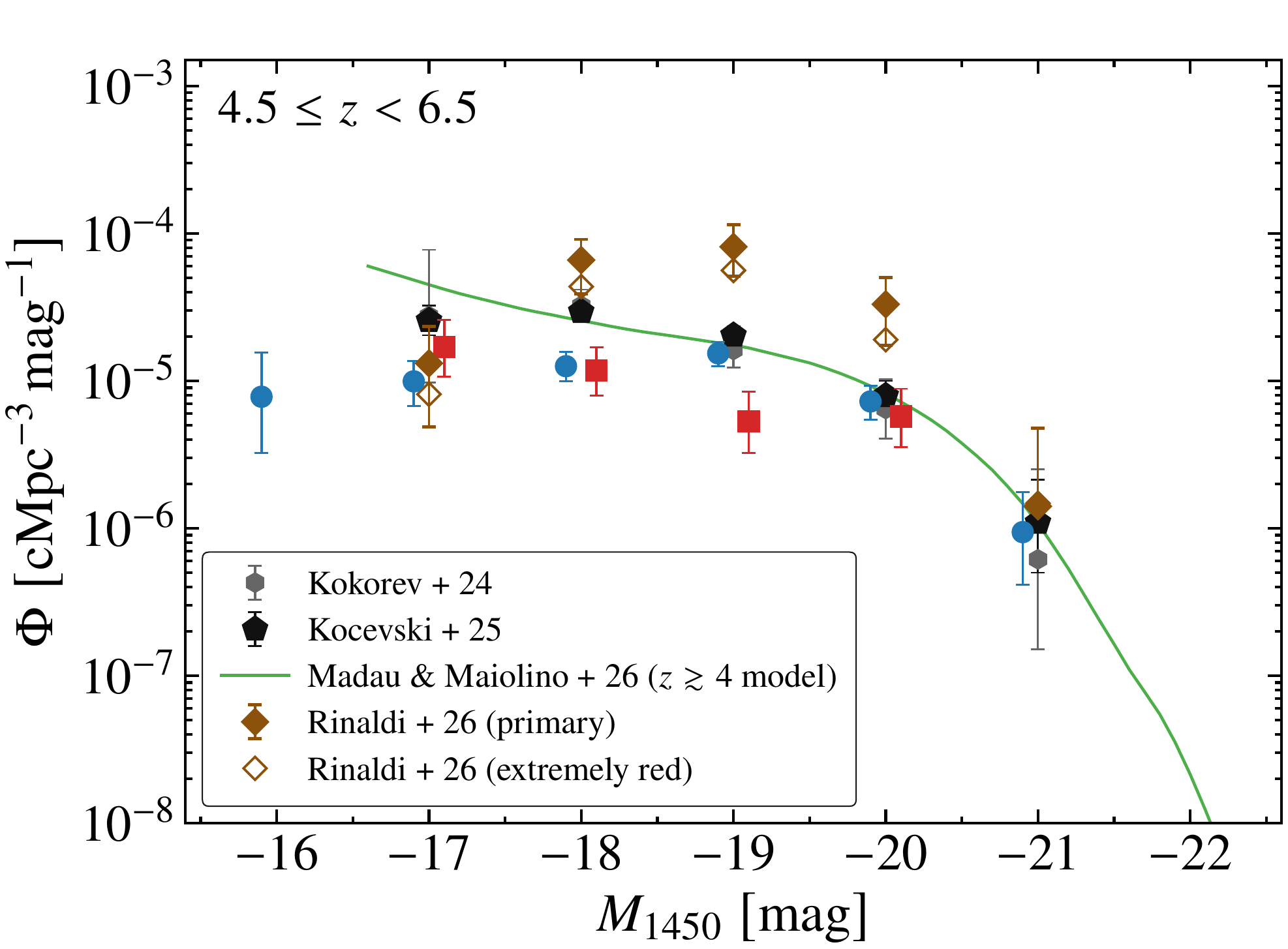}\\[2pt]

% 6.5 <= z < 8.5
\includegraphics[width=.48\linewidth]{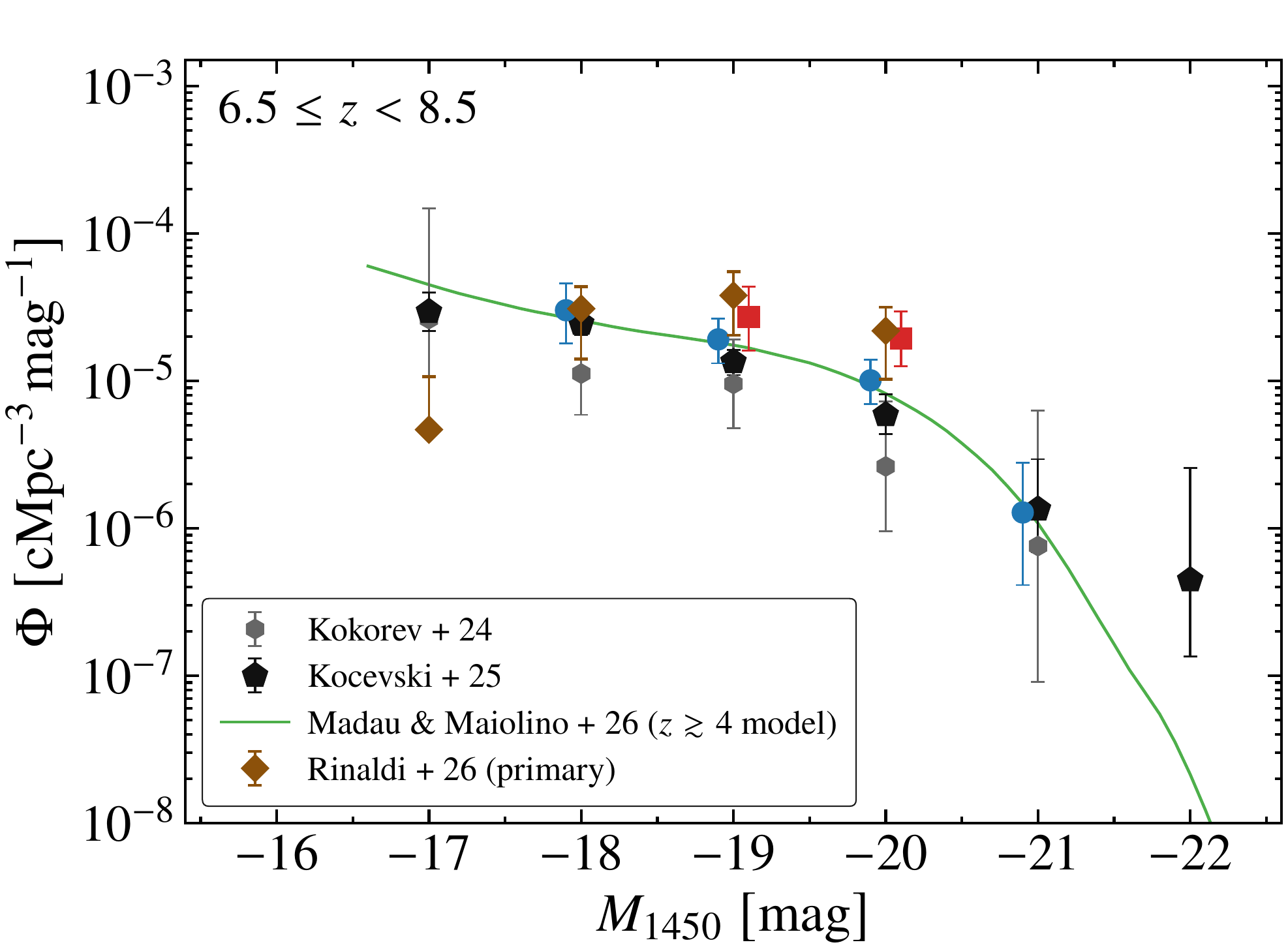}\hfill
\includegraphics[width=.48\linewidth]{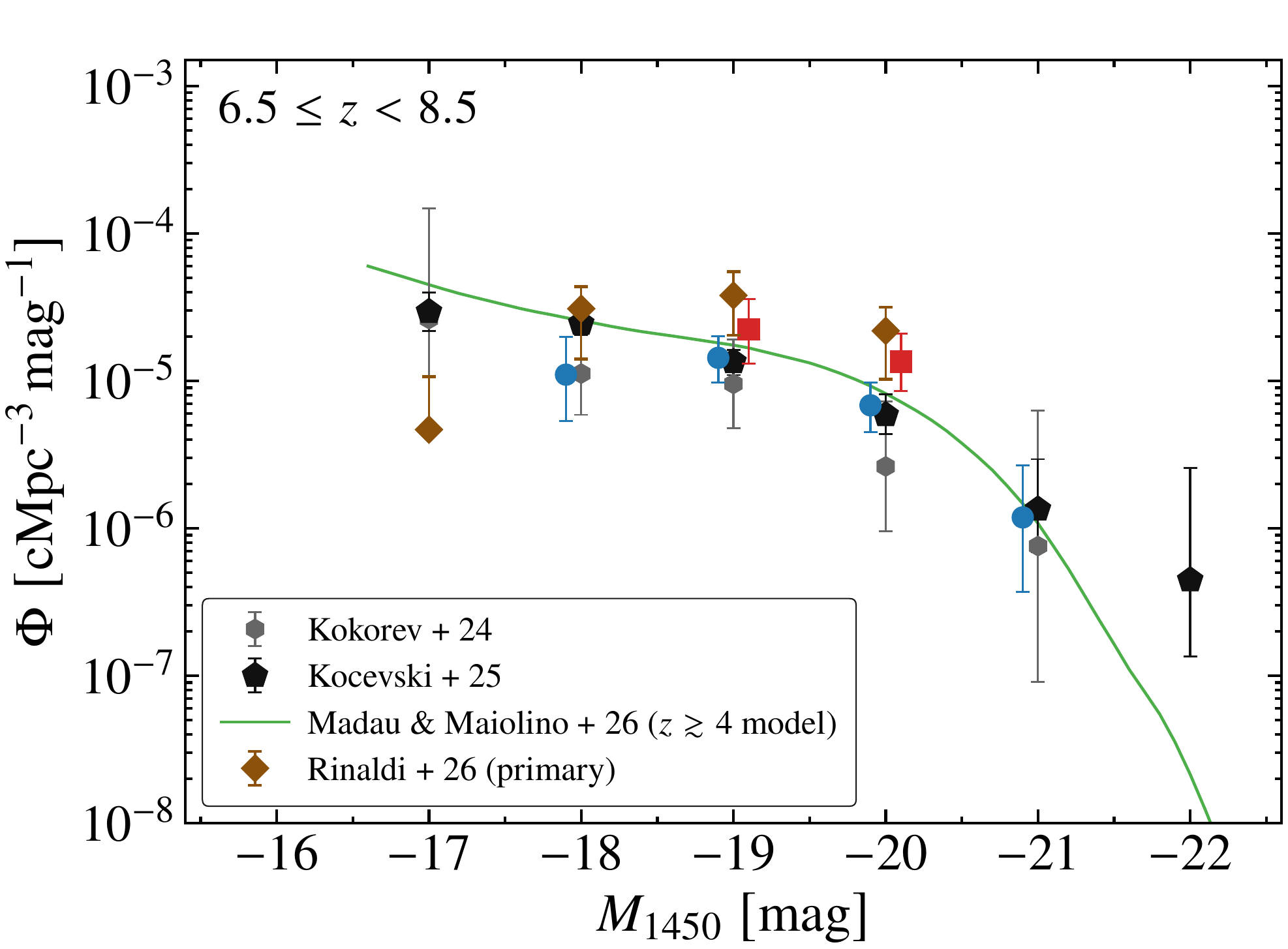}
\caption{
Rest-frame UV LFs of the Full LRD (left) and Classical V-shaped (right) populations in three redshift intervals (top to bottom). Blue circles and red squares show the posterior medians of the photometric and spectroscopic LFs, respectively, with 16th–84th percentile uncertainties. Each population is corrected using its independently calibrated selection functions and effective volumes. Previous measurements are shown for comparison, including \citet{Rinaldi2026} (\(2.0<z<4.5\)) and \citet{Bisigello2026} (\(2.5\leq z<4.0\)) in the top row, and the model predictions of \citet{Madau&Maiolino2026} in green in the middle and bottom rows. Binned LF measurements are reported in Table~\ref{tab:LRD_LF_broad}.
}
\label{fig:LRD_LF}
\end{figure*}

Figure~\ref{fig:LRD_LF} presents the rest-frame UV LFs of the Full LRD population (left column) and the Classical V-shaped subsample (right column) across three broad redshift intervals: \(3.0\leq z<4.5\), \(4.5\leq z<6.5\), and \(6.5\leq z<8.5\). For each population, the photometric and spectroscopic LF measurements are displayed together. The corresponding LF measurements and sample counts are summarized in Table~\ref{tab:LRD_LF_broad}.

For both populations, the photometric and spectroscopic LFs are generally consistent over their overlapping magnitude ranges, with no systematic offset across the measured bins. For example, at \(M_{1450}=-19\) and \(3.0\leq z<4.5\), the two Full LRD estimates agree to within 0.01 dex. Larger differences occur in individual bins; notably, the Classical V-shaped photometric LF exceeds the spectroscopic estimate by 0.44 dex at \(M_{1450}=-19\) and \(4.5\leq z<6.5\), where the latter is based on only four Grade-3-confirmed LRDs. Overall, the agreement supports the consistency of our adopted purity and spectroscopic-completeness corrections.

The Full LRD LFs generally have higher normalizations than the Classical V-shaped LFs. At \(M_{1450}=-19\), the photometric LFs differ by factors of approximately 1.3–1.5 across the three redshift intervals, increasing to 1.6–2.8 at \(M_{1450}=-18\). These posterior-median ratios suggest a larger contribution from sources outside the classical V-shaped selection at fainter UV luminosities, although the trend is not statistically significant due to large uncertainties. Because the two populations are corrected using independently calibrated selection functions and effective volumes, their LF differences provide a direct measure of the abundance missed by the Classical V-shaped selection. Thus, restricting LRD selection to the classical V-shaped criteria may underestimate the abundance of the broader population.

At \(3.0\leq z<4.5\), our Full LRD LF shows no systematic offset from the primary-sample measurements of \citet{Rinaldi2026}, whereas the Classical V-shaped LF is lower in several magnitude bins. Our measurements are also broadly comparable to the Euclid results of \citet{Bisigello2026}. At \(4.5\leq z<6.5\), the Full LRD LF agrees well with previous estimates of \citet{Kokorev2024} and \citet{Kocevski2025}, with differences of only \(-0.19\) to \(+0.13\) dex relative to the latter over \(-20\leq M_{1450}\leq-17\). The Classical V-shaped LF is comparable to previous measurements at the bright end but falls below them at fainter magnitudes. At \(6.5\leq z<8.5\), both populations remain broadly consistent with previous estimates, although the limited sample sizes provide weaker constraints on the LF shape.

These comparisons should be interpreted in light of differing LRD selection criteria.Conventional color- and slope-based selections primarily identify LRDs with pronounced V-shaped continua, whereas the primary sample of \citet{Rinaldi2026} also includes sources with less pronounced optical redness. Our Full LRD sample also spans a broader range of continuum properties, selected through a spectroscopy-informed image classifier rather than conventional color cuts. The differences in LF normalization therefore likely reflect, at least in part, the distinct populations probed by these selection methods.

We further compare our measurements with the model of \citet{Madau&Maiolino2026}, which interprets LRDs as obscured counterparts of intrinsically blue AGNs. Its predicted LF at \(z\gtrsim4\) is comparable to several of our measurements. However, because the observed UV emission may include contributions from both host galaxies and reprocessed AGN emission, agreement in the UV LF alone cannot establish this physical interpretation.

Overall, the Full LRD population has a higher inferred abundance than the Classical V-shaped subset, while both exhibit broadly similar redshift evolution. We next investigate this evolution in more detail.

\begin{table*}[ht!]
\centering
\scriptsize
\setlength{\tabcolsep}{4pt}
\renewcommand{\arraystretch}{1.18}

\caption{
Binned rest-frame UV LFs of the Full LRD and Classical V-shaped populations in three broad redshift intervals (Figure~\ref{fig:LRD_LF}). For each magnitude bin, we list candidate counts, inferred true-LRD counts, Grade-3-confirmed counts, spectroscopically corrected counts, and the corresponding photometric and spectroscopic LFs.
}
\label{tab:LRD_LF_broad}

\begin{tabular*}{\textwidth}{@{\extracolsep{\fill}}rrrrrcc@{}}
\toprule
&
\multicolumn{2}{c}{Photometric sample} &
\multicolumn{2}{c}{Spectroscopic sample} &
\multicolumn{2}{c}{$\log_{10}\!\left[\Phi/(\mathrm{cMpc}^{-3}\,\mathrm{mag}^{-1})\right]$} \\
\cmidrule(lr){2-3}
\cmidrule(lr){4-5}
\cmidrule(lr){6-7}
$M_{1450}$ &
$N_{\rm cand}$ &
$N_{\rm true,med}$ &
$N_{\rm G3,LRD}$ &
$N_{\rm spec}^{\rm eq}$ &
Photometric &
Spectroscopic \\
$[\mathrm{mag}]$ & & & & & & \\
\midrule

\multicolumn{7}{l}{\textbf{$3.0\leq z<4.5$}} \\[2pt]
\multicolumn{7}{l}{\hspace{5pt}\textit{Full LRDs}} \\

$-21$ & 1 & 0 & 0 & 0.0 &
$\cdots$ &
$\cdots$ \\

$-20$ & 16 & 12 & 6 & 12.3 &
$-5.19^{+0.12}_{-0.13}$ &
$-5.17^{+0.17}_{-0.20}$ \\

$-19$ & 31 & 23 & 9 & 21.8 &
$-4.93^{+0.10}_{-0.11}$ &
$-4.93^{+0.15}_{-0.16}$ \\

$-18$ & 41 & 30 & 13 & 36.7 &
$-4.75^{+0.09}_{-0.10}$ &
$-4.65^{+0.12}_{-0.13}$ \\

$-17$ & 11 & 8 & 3 & 9.6 &
$-5.10^{+0.15}_{-0.17}$ &
$-4.98^{+0.22}_{-0.25}$ \\

$-16$ & 3 & 2 & 0 & 0.0 &
$-5.29^{+0.25}_{-0.33}$ &
$\cdots$ \\

\addlinespace[3pt]
\multicolumn{7}{l}{\hspace{5pt}\textit{Classical V-shaped LRDs}} \\

$-21$ & 1 & 0 & 0 & 0.0 &
$\cdots$ &
$\cdots$ \\

$-20$ & 9 & 8 & 4 & 7.1 &
$-5.42^{+0.15}_{-0.17}$ &
$-5.40^{+0.21}_{-0.22}$ \\

$-19$ & 19 & 16 & 8 & 15.1 &
$-5.11^{+0.11}_{-0.12}$ &
$-5.11^{+0.15}_{-0.16}$ \\

$-18$ & 26 & 20 & 7 & 13.8 &
$-4.96^{+0.10}_{-0.11}$ &
$-5.09^{+0.16}_{-0.17}$ \\

$-17$ & 7 & 6 & 3 & 6.1 &
$-5.24^{+0.17}_{-0.19}$ &
$-5.19^{+0.22}_{-0.25}$ \\

$-16$ & 1 & 1 & 0 & 0.0 &
$-5.51^{+0.32}_{-0.44}$ &
$\cdots$ \\

\midrule

\multicolumn{7}{l}{\textbf{$4.5\leq z<6.5$}} \\[2pt]
\multicolumn{7}{l}{\hspace{5pt}\textit{Full LRDs}} \\

$-21$ & 5 & 3 & 0 & 0.0 &
$-5.77^{+0.22}_{-0.28}$ &
$\cdots$ \\

$-20$ & 30 & 22 & 8 & 18.3 &
$-4.98^{+0.09}_{-0.11}$ &
$-5.04^{+0.15}_{-0.16}$ \\

$-19$ & 64 & 44 & 10 & 27.2 &
$-4.65^{+0.07}_{-0.08}$ &
$-4.83^{+0.13}_{-0.15}$ \\

$-18$ & 46 & 33 & 8 & 25.8 &
$-4.62^{+0.08}_{-0.09}$ &
$-4.69^{+0.14}_{-0.17}$ \\

$-17$ & 16 & 10 & 5 & 18.6 &
$-4.78^{+0.13}_{-0.16}$ &
$-4.49^{+0.18}_{-0.20}$ \\

$-16$ & 1 & 1 & 0 & 0.0 &
$-5.04^{+0.32}_{-0.41}$ &
$\cdots$ \\

\addlinespace[3pt]
\multicolumn{7}{l}{\hspace{5pt}\textit{Classical V-shaped LRDs}} \\

$-21$ & 3 & 2 & 0 & 0.0 &
$-6.03^{+0.27}_{-0.36}$ &
$\cdots$ \\

$-20$ & 21 & 17 & 5 & 11.9 &
$-5.14^{+0.10}_{-0.12}$ &
$-5.24^{+0.19}_{-0.21}$ \\

$-19$ & 46 & 34 & 4 & 10.1 &
$-4.81^{+0.08}_{-0.09}$ &
$-5.27^{+0.20}_{-0.22}$ \\

$-18$ & 23 & 21 & 7 & 17.8 &
$-4.90^{+0.10}_{-0.10}$ &
$-4.93^{+0.16}_{-0.17}$ \\

$-17$ & 9 & 8 & 5 & 12.6 &
$-5.00^{+0.14}_{-0.17}$ &
$-4.77^{+0.18}_{-0.20}$ \\

$-16$ & 1 & 1 & 0 & 0.0 &
$-5.11^{+0.30}_{-0.38}$ &
$\cdots$ \\

\midrule

\multicolumn{7}{l}{\textbf{$6.5\leq z<8.5$}} \\[2pt]
\multicolumn{7}{l}{\hspace{5pt}\textit{Full LRDs}} \\

$-21$ & 1 & 1 & 0 & 0.0 &
$-5.89^{+0.34}_{-0.49}$ &
$\cdots$ \\

$-20$ & 10 & 8 & 6 & 15.5 &
$-5.00^{+0.14}_{-0.16}$ &
$-4.71^{+0.18}_{-0.19}$ \\

$-19$ & 14 & 10 & 4 & 12.8 &
$-4.72^{+0.14}_{-0.16}$ &
$-4.57^{+0.21}_{-0.23}$ \\

$-18$ & 8 & 6 & 0 & 0.0 &
$-4.52^{+0.18}_{-0.23}$ &
$\cdots$ \\

\addlinespace[3pt]
\multicolumn{7}{l}{\hspace{5pt}\textit{Classical V-shaped LRDs}} \\

$-21$ & 1 & 1 & 0 & 0.0 &
$-5.93^{+0.35}_{-0.50}$ &
$\cdots$ \\

$-20$ & 6 & 6 & 5 & 11.6 &
$-5.17^{+0.15}_{-0.18}$ &
$-4.87^{+0.19}_{-0.20}$ \\

$-19$ & 10 & 8 & 4 & 11.3 &
$-4.84^{+0.14}_{-0.17}$ &
$-4.65^{+0.20}_{-0.23}$ \\

$-18$ & 2 & 2 & 0 & 0.0 &
$-4.96^{+0.26}_{-0.31}$ &
$\cdots$ \\

\bottomrule
\end{tabular*}

\vspace{5pt}
\parbox{\textwidth}{\scriptsize \textit{Note.} All magnitude bins have \(\Delta M_{1450}=1.0\) mag. \(N_{\rm cand}\) is the observed candidate count, and \(N_{\rm true,med}\) is the posterior median latent LRD count inferred from the purity model. \(N_{\rm G3,LRD}\) is the number of confirmed LRDs with direct DJA Grade-3 spectra. The equivalent spectroscopic count, \(N_{\rm spec}^{\rm eq}=N_{\rm G3,LRD}(V_{\rm img}/V_{\rm spec})\), illustrates the correction for incomplete spectroscopic acquisition; the spectroscopic LF is calculated using \(N_{\rm G3,LRD}\) and \(V_{\rm spec}\). Both LFs account for imaging incompleteness through their effective volumes. LF values are posterior medians of \(\log_{10}\Phi\), with 16th–84th percentile uncertainties. Ellipses indicate unavailable measurements.}

\end{table*}

\subsection{Evolution of the Integrated LRD Number Density}
\label{sec:density}

To examine the redshift evolution of the LRD abundance, we measure the UV LFs in six redshift bins: \(3.0\leq z<3.5\), \(3.5\leq z<4.5\), \(4.5\leq z<5.5\), \(5.5\leq z<6.5\), \(6.5\leq z<7.5\), and \(7.5\leq z<8.5\). The corresponding LFs are presented in Appendix~\ref{app:LF_six_bins} (Figure~\ref{fig:LF_six_bins} and Table~\ref{tab:LRD_LF_six_bins}). Although the differential LFs overlap substantially across redshift, their integrated number densities provide a more direct measure of abundance evolution. We therefore integrate the photometric LFs over a common luminosity interval, \(-20.5\leq M_{1450}<-18.5\), which offers broader coverage across redshift and luminosity than the spectroscopic LFs.

For each population, we calculate the integrated number density as
\begin{equation}
n_{{\rm phot},k}(z)
=
\int_{-20.5}^{-18.5}
\Phi_{{\rm phot},k}(M_{1450},z)\,
dM_{1450},
\label{eq:integrated_density}
\end{equation}
where \(k\) denotes the Full LRD or Classical V-shaped population. In practice, we approximate this integral by summing the LF values in the two one-magnitude bins centered at \(M_{1450}=-20\) and \(-19\), weighted by their respective bin widths. Thus, the resulting number densities represent the abundance of LRDs within this finite luminosity interval.

Both magnitude bins have positive purity-corrected LRD counts in the four intermediate redshift intervals. In the two endpoint intervals (\(3.0\leq z<3.5\) and \(7.5\leq z<8.5\)), however, the only candidate in the \(M_{1450}=-19\) bin is classified as category \(R\) for both populations, leaving no positive purity-corrected count in this bin. To estimate the integrated density despite the limited sampling, we adopt \(\Phi_{{\rm phot},k}(-19,z)\approx\Phi_{{\rm phot},k}(-20,z)\), assuming a nearly flat LF across the two adjacent magnitude bins, consistent with the observed trend. This provides a simple estimate without imposing an unconstrained faint-end slope. Uncertainties are summarized by the median and 16th–84th percentile ranges of the resulting density distributions, as discussed above. %The resulting endpoint measurements are shown as open symbols in Figure~\ref{fig:density}. For the endpoint bins, these uncertainties are conditional on the adopted flat-LF approximation and do not include the systematic uncertainty associated with this assumption.

\begin{figure*}[ht!]
\centering
\includegraphics[width=.96\linewidth]{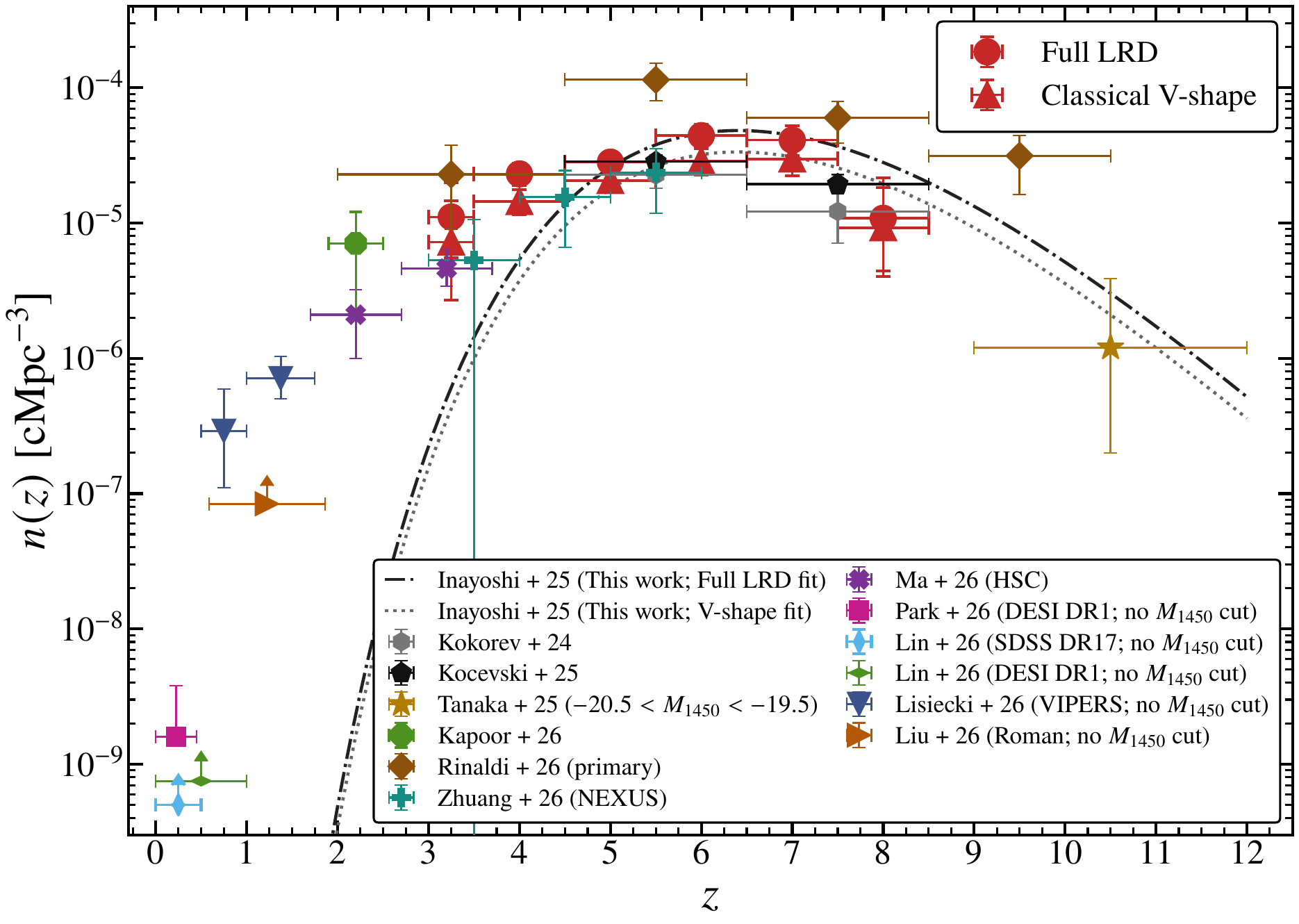}
\caption{
Redshift evolution of the integrated comoving number densities of the Full LRD (red diamonds) and Classical V-shaped (red triangles) populations in six redshift bins. Densities are obtained by integrating the photometric LFs over $-20.5\leq M_{1450}<-18.5$. Horizontal bars indicate redshift-bin widths. 
The dash-dotted and dotted curves show the \citet{Inayoshi2025} model, independently normalized to the Full and Classical V-shaped densities over $4.5\leq z<7.5$, respectively. Literature measurements are shown for comparison. The densities from \citet{Kokorev2024}, \citet{Kocevski2025}, and \citet{Rinaldi2026} are integrated over the same UV-magnitude interval, while \citet{Zhuang2026} adopts $M_{\rm UV}<-18.5$. The optical-luminosity ranges used by \citet{Ma2026} and \citet{Kapoor2026} overlap approximately with our UV selection but do not define the same source luminosity interval. \citet{Tanaka2025} uses a narrower UV-magnitude interval. 
The two VIPERS measurements of LRD-like sources from \citet{Lisiecki2026} cover $0.5\leq z<1$ and $1\leq z<1.75$.
The Roman measurement of \citet{Liu2026} is a lower limit based on one source at $0.59<z<1.86$. We also show the low-redshift number-density lower limits from \citet{Park2026,Lin2026a,Lin2026b}. 
The VIPERS, Roman, and other low-redshift estimates are included for context and are not restricted to our $M_{1450}$ interval.
In the lower legend, the left column lists JWST-based literature measurements, while the right column lists ground-based survey measurements and the two model curves fitted in this work.
All literature values retain their original luminosity definitions and population selections.
}
\label{fig:density}
\end{figure*}

%We quantify the preference for a maximum at intermediate redshift using the 5,000 joint MC realizations, restricting the comparison to the four redshift intervals with measurements in both magnitude bins. For the Full LRD population, the highest integrated density occurs at $5.5\leq z<6.5$ and $6.5\leq z<7.5$ in 54.3\% and 43.9\% of the realizations, respectively. The corresponding fractions for the Classical V-shaped population are 42.8\% and 52.7\%. Thus, the highest density falls within $5.5\leq z<7.5$ in 98.2\% of the Full LRD realizations and 95.5\% of the Classical V-shaped realizations. Neither population shows a strong preference for one of the two adjacent redshift bins. These results favor a broad enhancement in the LRD abundance at $z\sim6$--7 rather than a well-defined peak redshift.

Figure~\ref{fig:density} shows the redshift evolution of the integrated comoving number densities of the Full LRD and Classical V-shaped populations. Both populations exhibit a clear increase in abundance from \(z\sim4\) toward intermediate redshifts. For the Full LRD population, the number density rises from \(2.31\times10^{-5}\,\mathrm{cMpc}^{-3}\) at \(3.5\leq z<4.5\) to \(4.42\times10^{-5}\,\mathrm{cMpc}^{-3}\) at \(5.5\leq z<6.5\), an increase by a factor of approximately two. The Classical V-shaped population shows a nearly identical trend, increasing from \(1.44\times10^{-5}\) to \(2.88\times10^{-5}\,\mathrm{cMpc}^{-3}\) over the same redshift range. 
% \Huanian{Check the numbers, looks not correct} 
Its abundance remains comparable at \(6.5\leq z<7.5\), with a posterior median of \(2.97\times10^{-5}\,\mathrm{cMpc}^{-3}\), before declining toward higher redshifts. The lower densities in the two endpoint intervals suggest a decline in abundance toward both lower and higher redshifts, although the exact amplitude is somewhat sensitive to the adopted LF approximation.

The Classical V-shaped population has a systematically lower abundance than the Full LRD population, but both exhibit a similar rise toward intermediate redshifts. This indicates that the enhancement in LRD abundance is not confined to sources satisfying the classical V-shaped continuum criteria. The broad redshift evolution is also consistent with previous measurements. Integrating the published UV LFs of \citet{Kokorev2024}, \citet{Kocevski2025}, and the primary sample of \citet{Rinaldi2026} over the same magnitude interval, we find that the measurements of \citet{Kokorev2024} and \citet{Kocevski2025} likewise indicate relatively high abundances at \(z\sim5\)--7. The estimate at higher redshift from \citet{Kokorev2024}, however, is sensitive to the faint-end LF. %as our adopted integration interval extends 0.5 mag beyond their median completeness limit.

The primary sample of \citet{Rinaldi2026} also shows an increase in abundance toward intermediate redshifts, reaching \(1.14\times10^{-4}\,\mathrm{cMpc}^{-3}\) at \(4.5<z<6.5\), substantially above our estimates. Notably, it retains a relatively high abundance of \(3.14\times10^{-5}\,\mathrm{cMpc}^{-3}\) at \(8.5<z<10.5\). As discussed in Section~\ref{sec:LF_two_definitions}, their selection includes sources with less pronounced optical redness than those typically identified by classical V-shaped criteria, potentially encompassing a broader range of LRD properties. In addition, their abundance estimates are based on photometrically selected candidates, which may be subject to contamination by non-LRD sources and could therefore be elevated if the sample purity is not fully accounted for. These differences in population definition and sample purity may partly explain the higher inferred abundances and suggest that the apparent decline toward high redshift depends on the adopted LRD selection criteria. Differences in selection completeness and luminosity estimation methodology may also contribute to the discrepancy.

Independent spectroscopic measurements provide further support for an increase in abundance toward intermediate redshifts. The NEXUS sample of \citet{Zhuang2026} shows an increase in number density from \((0.53\pm0.53)\times10^{-5}\,\mathrm{cMpc}^{-3}\) at \(3\leq z<4\) to \((2.36\pm1.18)\times10^{-5}\,\mathrm{cMpc}^{-3}\) at \(5\leq z\leq6\), consistent with our measurements. Although their integration limit is \(M_{\rm UV}<-18.5\), all contributing sources fall within our adopted magnitude interval. At lower redshifts, the measurements of \citet{Ma2026} and \citet{Kapoor2026} likewise suggest lower LRD abundances at \(z\sim2\)--4.
At \(z<2\), \citet{Lisiecki2026} measure number densities of LRD-like objects of \(2.9^{+3.0}_{-1.8}\times10^{-7}\) and \(7.1^{+3.2}_{-2.1}\times10^{-7}\,\mathrm{cMpc}^{-3}\) in the redshift intervals \(0.5\leq z<1\) and \(1\leq z<1.75\), respectively. 
At $0.59<z<1.86$, \citet{Liu2026} report a lower limit of $8.4\times10^{-8}\,\mathrm{cMpc}^{-3}$ from one Roman LRD. 
At even lower redshifts, \citet{Lin2026a}, \citet{Park2026}, and \citet{Lin2026b} report lower limits on the number density of \(5.0\times10^{-10}\), \(1.6\times10^{-9}\), and \(7.5\times10^{-10}\,\mathrm{cMpc}^{-3}\) over \(z<0.5\), \(z<0.45\), and \(z<1\), respectively. 
We include these measurements \citep{Lisiecki2026, Liu2026, Lin2026a, Park2026, Lin2026b} in Figure~\ref{fig:density} to provide context for the low-redshift LRD population. However, differences in sample selection and the absence of a common \(M_{1450}\) interval preclude direct comparison with our integrated number densities. 
At higher redshifts, \citet{Tanaka2025} report a number density of \(1.2^{+2.7}_{-1.0}\times10^{-6}\,\mathrm{cMpc}^{-3}\) at \(9<z<12\), based on a single candidate over \(-20.5<M_{\rm UV}<-19.5\). This low abundance contrasts with the higher value reported by \citet{Rinaldi2026} at \(8.5<z<10.5\), highlighting the substantial uncertainties in the LRD abundance beyond \(z\sim9\). Finally, \citet{Loiacono2026} find no significant evolution in the abundance of LRDs from \(z\sim7\) to \(z\sim2.4\) above a common bolometric-luminosity threshold. This result is not directly comparable to our UV-selected number densities, as observed UV luminosity does not necessarily provide a uniform measure of intrinsic AGN power across the LRD population. Obscuration, reprocessed emission, and host-galaxy contributions can all affect the observed UV output. Differences in luminosity selection and sample definition may therefore contribute to the different inferred evolutionary trends.  
%More generally, the inferred evolution depends on the adopted luminosity definition: \citet{Loiacono2026}, for example, find no significant evolution from \(z\sim7\) to \(z\sim2.4\) above a common bolometric-luminosity threshold. 

We further compare our measurements with the analytical model of \citet{Inayoshi2025}, which associates LRDs with early episodes of black hole accretion. We adopt the redshift dependence of their \(M_{\rm UV}<-18\) model and allow only its normalization to vary:
\begin{equation}
n_{{\rm model},k}(z)
=
A_k f(z)
\exp\left[
-\frac{
\left\{\ln(1+z)-\ln(1+z_0)\right\}^{2}
}{
2\sigma_z^{2}
}
\right],
\label{eq:inayoshi_renorm}
\end{equation}
where \(z_0\), \(\sigma_z\), and \(f(z)\) follow \citet{Inayoshi2025}. We adopt their parameters \(t_0=850\) Myr and \(\sigma_0=0.278\), with \(\sigma_z=2\sigma_0/3\) and \(s=0.903\) in the expression for \(f(z)\). The normalization \(A_k\) is fitted independently for the two populations using the three redshift bins spanning \(4.5\leq z<7.5\). We perform a weighted least-squares fit to the posterior median number densities, using the mean of the upper and lower uncertainties in each bin as the measurement error.

The best-fitting normalizations are $A_{\rm Full}=5.09\times10^{-6}\,\mathrm{cMpc}^{-3}$ and $A_{\rm V}=3.53\times10^{-6}\,\mathrm{cMpc}^{-3}$, with $\chi^2=0.38$ and $0.74$, respectively, for two degrees of freedom. The model follows both populations over $4.5\leq z<7.5$, the interval used to fit its normalization. Its low-redshift extrapolation provides a separate test of the fixed model shape. At $3.5\leq z<4.5$, the measured integrated densities of both populations lie above that extrapolation. The $M_{1450}=-20$ and $-19$ LF bins are both measured in this redshift interval, so the offset does not depend on the approximation used for our endpoint bins.

The analytical model of \citet{Inayoshi2025} was calibrated on a different photometrically selected LRD sample. It associates the LRD phase with the first one or two accretion episodes of a newly formed black hole and consequently predicts a rapid decline toward low redshift. Our measurements suggest a slower decline, as do more recent measurements extending to $z\sim2$ \citep{Kapoor2026}. One possibility is that LRD activity persists or occurs later than assumed in that scenario. Differences in sample selection and luminosity range could also affect the comparison: the model adopts a different UV-luminosity selection, while our densities cover only $-20.5\leq M_{1450}<-18.5$. The offset is present even for our Classical V-shaped subset, so it cannot be explained solely by the additional non-V-shaped sources in the Full sample. We cannot distinguish these explanations with the present data. Our $3.0\leq z<3.5$ estimates also exceed the model curves, but they assume $\Phi_{\rm phot}(-19,z)\simeq\Phi_{\rm phot}(-20,z)$ because the former bin has no reported LF measurement. At higher redshift, the abundance reported by \citet{Rinaldi2026} at $8.5<z<10.5$ lies above the model extrapolation, where population selection may again affect the comparison.

Overall, the Full LRD and Classical V-shaped populations have different absolute abundances but exhibit similar redshift evolution, with both showing an enhancement around \(z\sim6\)--7. The observed trend is consistent with the redshift dependence predicted by \citet{Inayoshi2025}, although the current measurements do not uniquely establish the proposed connection between LRDs and early black hole accretion. Extending the measurements to higher and lower redshifts with consistent population definitions and selection-function corrections will be essential for establishing the full evolutionary history of LRDs.

\section{Summary and Conclusions}
\label{sec:summary}

We measure the rest-frame 1450~\AA\ UV LFs of LRDs over $3.0\leq z<8.5$ to examine how the adopted LRD population definition affects the inferred LF and its redshift evolution. We compare the Full LRD sample with its Classical V-shaped subset, both to assess the contribution of sources outside the classical selection and to see whether the two populations follow a similar evolutionary trend. Our analysis covers 15 JWST fields with a total area of $698.049\,\mathrm{arcmin^2}$. We identify 299 LRD candidates with $p_{\rm LRD}\geq0.8$, of which 298 lie within the adopted LF magnitude range. The Full and Classical V-shaped samples contain 298 and 185 candidates, respectively, including 78 and 58 spectroscopically confirmed LRDs. Of these, 72 and 52 have direct DJA Grade-3 spectra and enter the spectroscopic LF calculations.

We calibrate the selection functions through injection--recovery simulations using 173 empirical LRD templates for the Full sample and the corresponding subset of 122 templates for the Classical V-shaped sample. The LF measurements account for imaging incompleteness, photometric contamination, and incomplete spectroscopic acquisition. Within each population, the photometric and spectroscopic LFs generally agree over their overlapping magnitude ranges, supporting the adopted completeness and purity corrections.

The Full LRD LFs have higher normalizations than the Classical V-shaped LFs. Across the three redshift intervals, the ratios of their photometric LFs are approximately 1.3--1.5 at $M_{1450}=-19$ and 1.6--2.8 at $M_{1450}=-18$. Sources outside the classical V-shaped selection therefore contribute substantially to the broader LRD population. Their contribution may be larger at fainter UV magnitudes, although the current uncertainties limit this conclusion.

When integrated over $-20.5\leq M_{1450}<-18.5$, the Full LRD photometric LF gives a number density that rises from $2.31\times10^{-5}\,\mathrm{cMpc}^{-3}$ at $3.5\leq z<4.5$ to $4.42\times10^{-5}\,\mathrm{cMpc}^{-3}$ at $5.5\leq z<6.5$, an increase by a factor of about two. Over the same redshift range, the Classical V-shaped density rises from $1.44\times10^{-5}$ to $2.88\times10^{-5}\,\mathrm{cMpc}^{-3}$, also a factor of two. Both populations are more abundant at intermediate redshifts, with lower inferred densities toward either end of the redshift range, although they are more sensitive to the adopted LF approximation.

At $4.5\leq z<6.5$, our Full LRD LFs broadly agree with previous measurements over the same redshift interval, while the Classical V-shaped LFs tend to be lower at fainter magnitudes. The integrated densities also indicate an enhancement in LRD abundance at $z\sim5$--7. After fitting its normalization separately to each population, the evolutionary model of \citet{Inayoshi2025} describes the observed trends over $4.5\leq z<7.5$, with $\chi^2=0.38$ and $0.74$ for the Full and Classical V-shaped populations, respectively, for two degrees of freedom. This agreement is consistent with a connection between LRDs and early black hole growth, but does not uniquely establish one.

%The inferred LRD abundance thus depends on the population definition, even though the two populations show broadly similar redshift evolution. The intermediate-redshift enhancement is present in the Full sample as well as its Classical V-shaped subset.

The measurements are subject to uncertainties associated with the representativeness of the empirical templates, candidate classification, heterogeneous spectroscopic targeting, and slope measurements near the Classical V-shaped selection boundaries. Observed UV luminosities may also include host-galaxy emission and reprocessed AGN radiation, so they do not necessarily trace intrinsic black hole accretion directly. In addition, the integrated number densities describe only the adopted magnitude interval. A larger spectroscopic census across redshift and luminosity, together with better characterization of LRD spectral diversity, will help refine these measurements and clarify the role of LRDs in early supermassive black hole growth.

\section{Acknowledgments}

%We thank Haowen Zhang for helpful discussions and the anonymous referees for their thoughtful and constructive comments, which have helped us substantially improve the clarity, rigor, and presentation of our manuscript. 
G.Y., H.Z., and Q.W. acknowledge the support for this work from the National Natural Science Foundation of China (Grant Nos. 12303007, 12533005, and 12233007), the China Manned Space Program (Grant Nos. CMS-CSST-2025-A06 and CMS-CSST-2025-A07) and the financial support from the start-up funding of Huazhong University of Science and Technology. C.Z. acknowledges the support from the National Natural Science Foundation of China\,(Grant No. 126B2062). L.C.H. acknowledges the support from the National Science Foundation of China (12233001) and the China Manned Space Program (CMS-CSST-2025-A09). 

The data products presented herein were retrieved from the Dawn JWST Archive (DJA). DJA is an initiative of the Cosmic Dawn Center (DAWN), which is funded by the Danish National Research Foundation under grant DNRF140. We acknowledge the many developers and contributors to the JWST Science Calibration Pipeline.

\appendix

\raggedbottom

\setlength{\textfloatsep}{5pt}
\setlength{\intextsep}{5pt}
\setlength{\floatsep}{5pt}

\begin{figure*}[ht!]
\centering
% photo LF
\includegraphics[width=.48\linewidth]{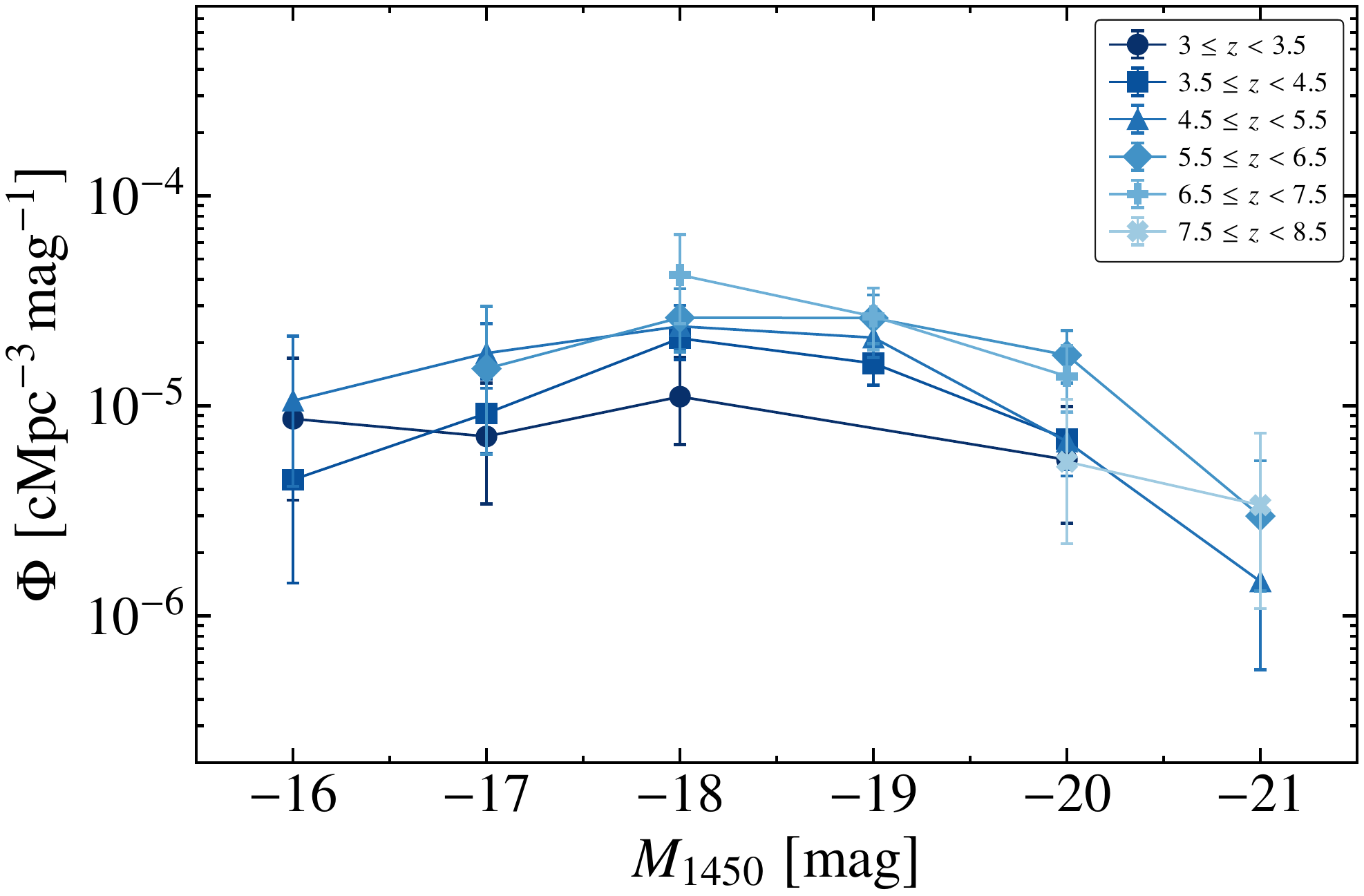}\hfill
\includegraphics[width=.48\linewidth]{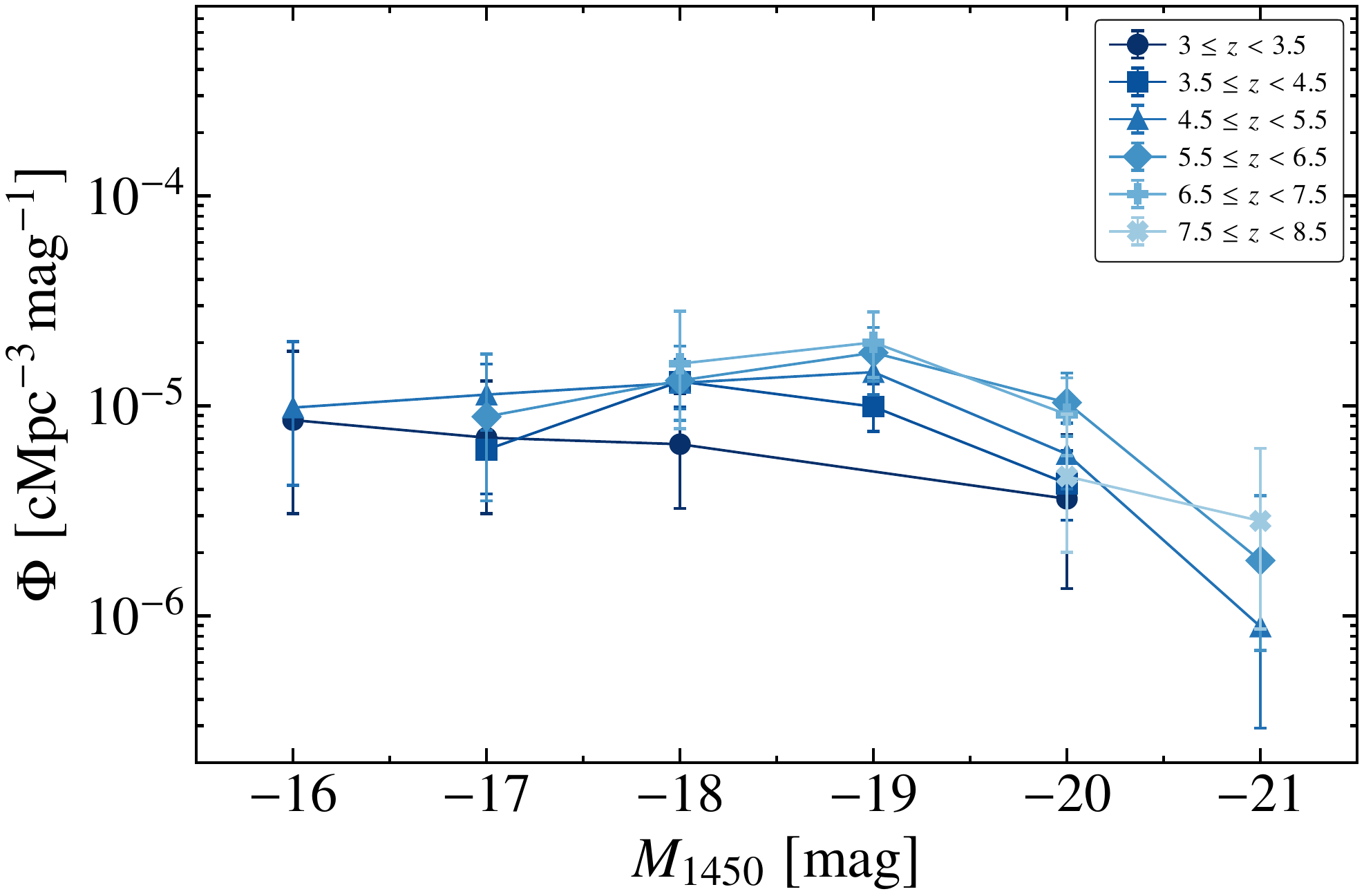}\\[2pt]
% spec LF
\includegraphics[width=.48\linewidth]{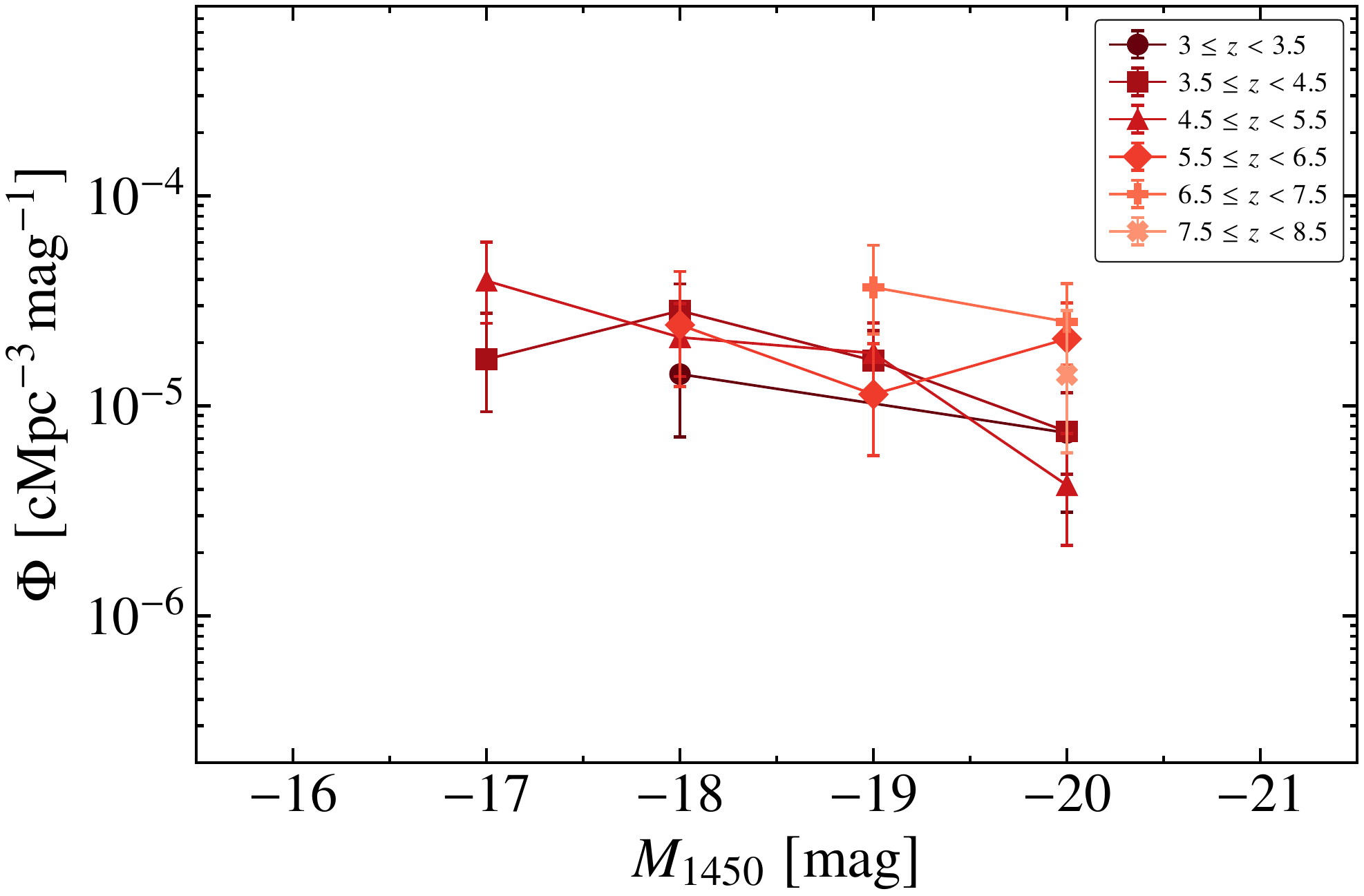}\hfill
\includegraphics[width=.48\linewidth]{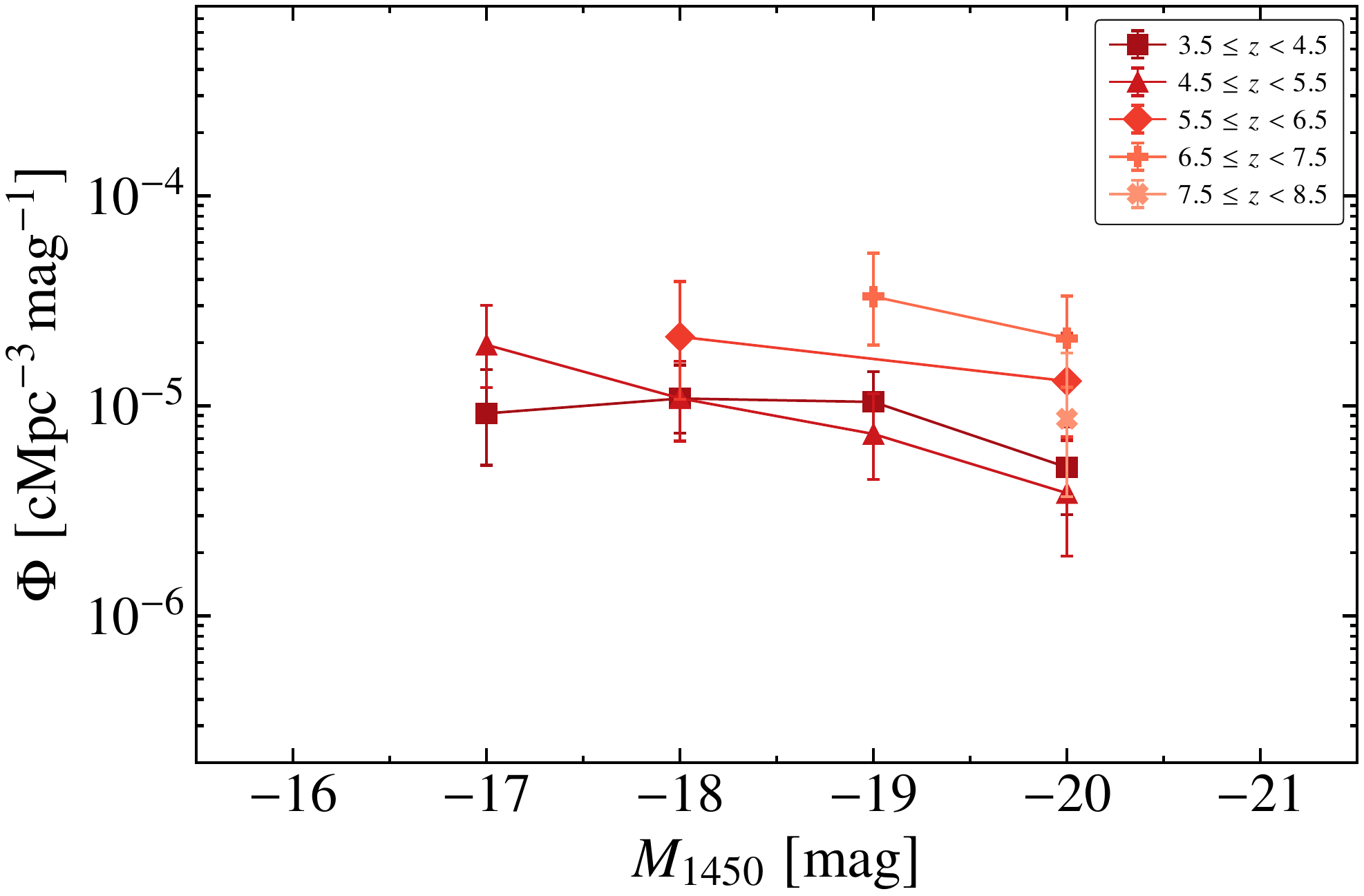}
\caption{
Rest-frame UV luminosity functions of LRDs in six redshift intervals: \(3.0\leq z<3.5\), \(3.5\leq z<4.5\), \(4.5\leq z<5.5\), \(5.5\leq z<6.5\), \(6.5\leq z<7.5\), and \(7.5\leq z<8.5\). The upper and lower panels show the photometric and spectroscopic LFs, respectively, for the Full (left) and Classical V-shaped (right) populations. Both estimators correct for image-selection incompleteness; the photometric LFs additionally account for candidate contamination, while the spectroscopic LFs correct for incomplete Grade-3 acquisition. Different colors and symbols denote the redshift intervals. Points and error bars show the posterior medians and 16th--84th percentile intervals, respectively. Empty magnitude bins are omitted. Measurements are listed in Table~\ref{tab:LRD_LF_six_bins}.}
\label{fig:LF_six_bins}
\end{figure*}

\section{Photometric Selection Criteria}
\label{app:zhang26_photometric_selection}

We apply the image-based selection of \citet{ZhangC2026c} to the injected sources. After each injection, we run source extraction on the F444W image patch using a grizli/SEP configuration based on the DJA CEERS v7.4 catalog setup. We adopt a $1.5\sigma$ detection threshold and a minimum detection area of 9 pixels. A mock is detected if a SEP source lies within 4 pixels of its injected position.

The classifier uses seven NIRCam bands: F115W, F150W, F200W, F277W, F356W, F410M, and F444W. Missing bands are set to zero, and sources with fewer than four valid bands are excluded. The parent sample requires an F444W signal-to-noise ratio above 15 and a flux density above $0.05\,\mu\mathrm{Jy}$. We measure the recovered F444W flux in a $0\farcs36$-diameter aperture and the semi-major axis with SEP. In the 12 fields with available EAZY catalogs, we estimate photometric redshifts from the recovered seven-band photometry and require $3<z_{\rm phot,7band}\leq12$ and $2\leq a_{\rm image}\leq5$ pixels. In the other three fields, we apply $2\leq a_{\rm image}\leq4$ pixels without a photometric-redshift cut, following the field-specific selection of \citet{ZhangC2026c}.

We apply the frozen image-based classifier to sources that pass the parent-sample cuts. A mock is selected if $p_{\rm DL}\geq0.8$.

\section{LRD UV Luminosity Functions in Six Redshift Bins}
\label{app:LF_six_bins}

We present the rest-frame UV LFs of the Full LRD and Classical V-shaped populations in six redshift intervals: $3.0\leq z<3.5$, $3.5\leq z<4.5$, $4.5\leq z<5.5$, $5.5\leq z<6.5$, $6.5\leq z<7.5$, and $7.5\leq z<8.5$. These measurements complement the three broad-redshift LFs presented in Section~4.2 and provide the basis for the integrated number-density measurements in Section~4.3. We adopt a magnitude-bin width of $\Delta M_{1450}=1.0$ mag throughout. The LFs are calculated separately in each redshift interval by integrating the corresponding selection functions over the full magnitude and redshift bins. As in the main analysis, the photometric LFs incorporate the candidate-purity correction, while the spectroscopic LFs account for incomplete Grade-3 acquisition through the effective volume.

Figure~\ref{fig:LF_six_bins} compares the LFs across the six redshift intervals. The upper and lower panels show the photometric and spectroscopic LFs, respectively, with the Full LRD and Classical V-shaped populations presented in the left and right columns. Both populations show a moderate enhancement in the photometric LF normalization at intermediate redshifts, particularly around $M_{1450}=-20$. However, the measurements in adjacent redshift intervals generally overlap within their uncertainties. Neither population exhibits a clear monotonic evolution in LF normalization or shape across the full redshift range. The highest-redshift interval contains only three candidates in each population, including one Grade-3-confirmed LRD, limiting the constraints on the LF at $7.5\leq z<8.5$. The corresponding integrated number-density evolution is discussed in Section~4.3.

Table~\ref{tab:LRD_LF_six_bins} lists the binned LF measurements for both populations. For each magnitude bin, we report the observed candidate count, the posterior median of the latent true-LRD count, the number of Grade-3-confirmed LRDs, and the equivalent spectroscopically corrected count, together with the photometric and spectroscopic LF estimates and their 16th--84th percentile uncertainties. The equivalent spectroscopic count illustrates the correction for incomplete spectroscopic acquisition, while the spectroscopic LF itself uses the observed Grade-3-confirmed LRD count and the corrected effective volume. These measurements facilitate comparisons with other surveys and theoretical models over different UV-luminosity ranges. The joint MC realizations used for the integrated number-density calculation preserve the shared selection-model uncertainties across magnitude bins.

\section{Empirical LRD Template Catalog}
\label{app:TemplateCatalog}

Our empirical library contains 173 unique spectroscopically confirmed LRD templates: 93 from \citet{deGraaff2025}, 61 from \citet{Barro2026}, 15 from \citet{Hviding2025}, and four additional sources identified by cross-matching with the spectroscopically confirmed LRD sample of \citet{ZhangC2026c}. The complete catalog is presented in Table~\ref{tab:empirical_template_catalog}. We use the templates' spectra and associated imaging to construct the mock sources for the injection--recovery simulations described in Section~3.3. Based on the measured continuum slopes, 122 of the 173 templates satisfy the Classical V-shaped criteria. For one template without suitable PRISM slope measurements, the slopes are estimated from photometry as described in Section~\ref{sec:beta}.

\begin{figure*}[ht!]
\centering
\includegraphics[width=.48\linewidth]{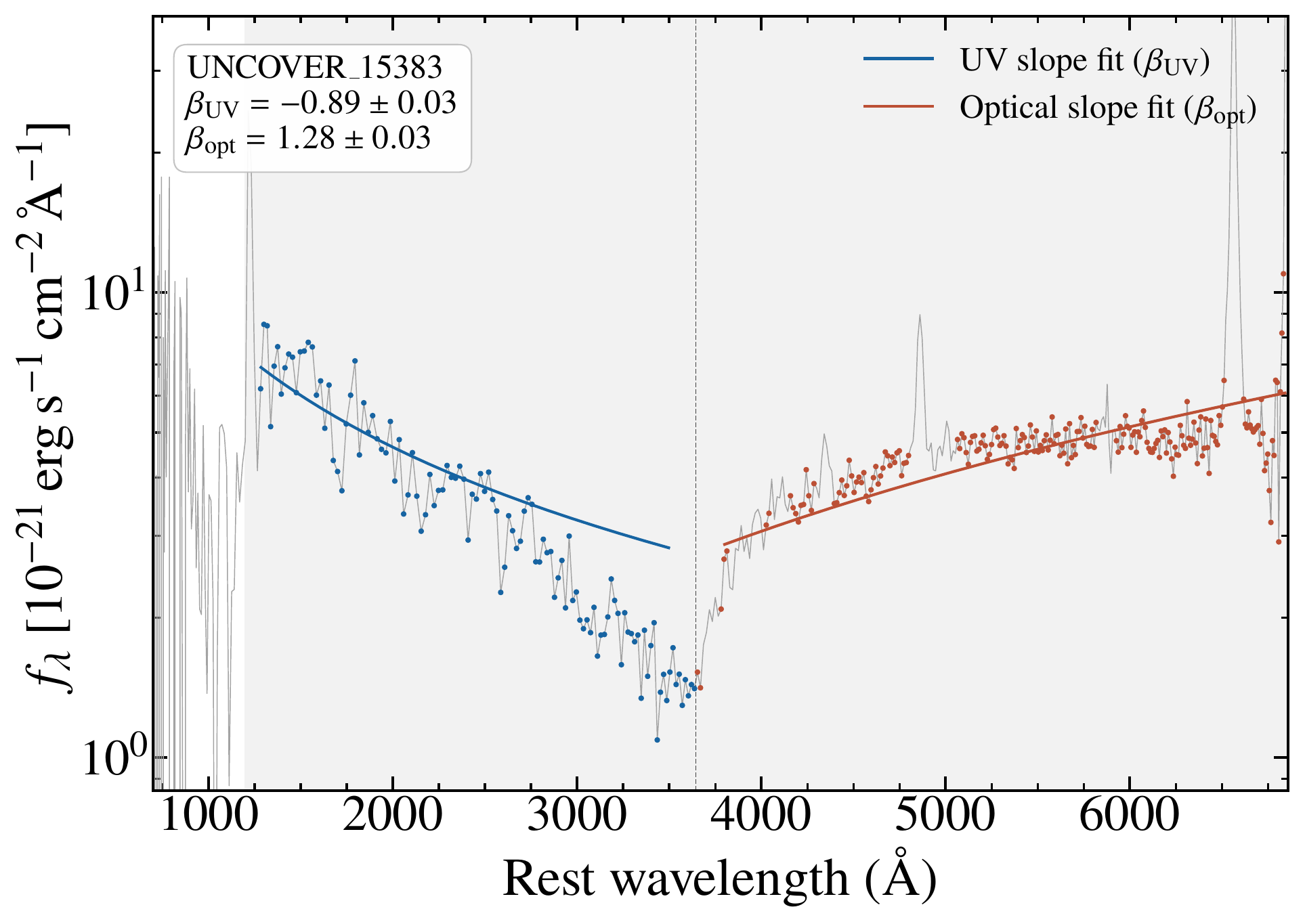}\hfill
\includegraphics[width=.48\linewidth]{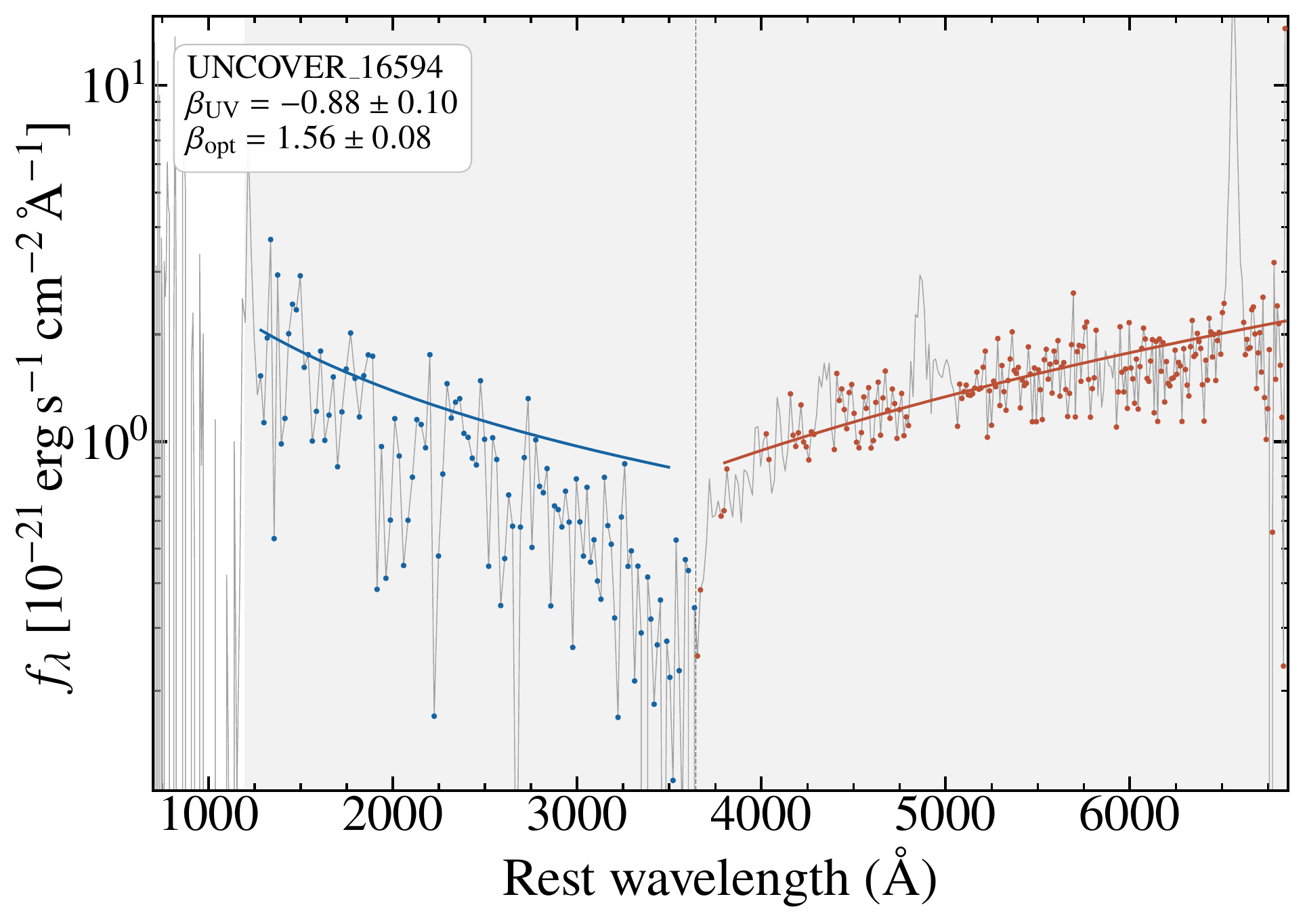}\\[2pt]
\includegraphics[width=.48\linewidth]{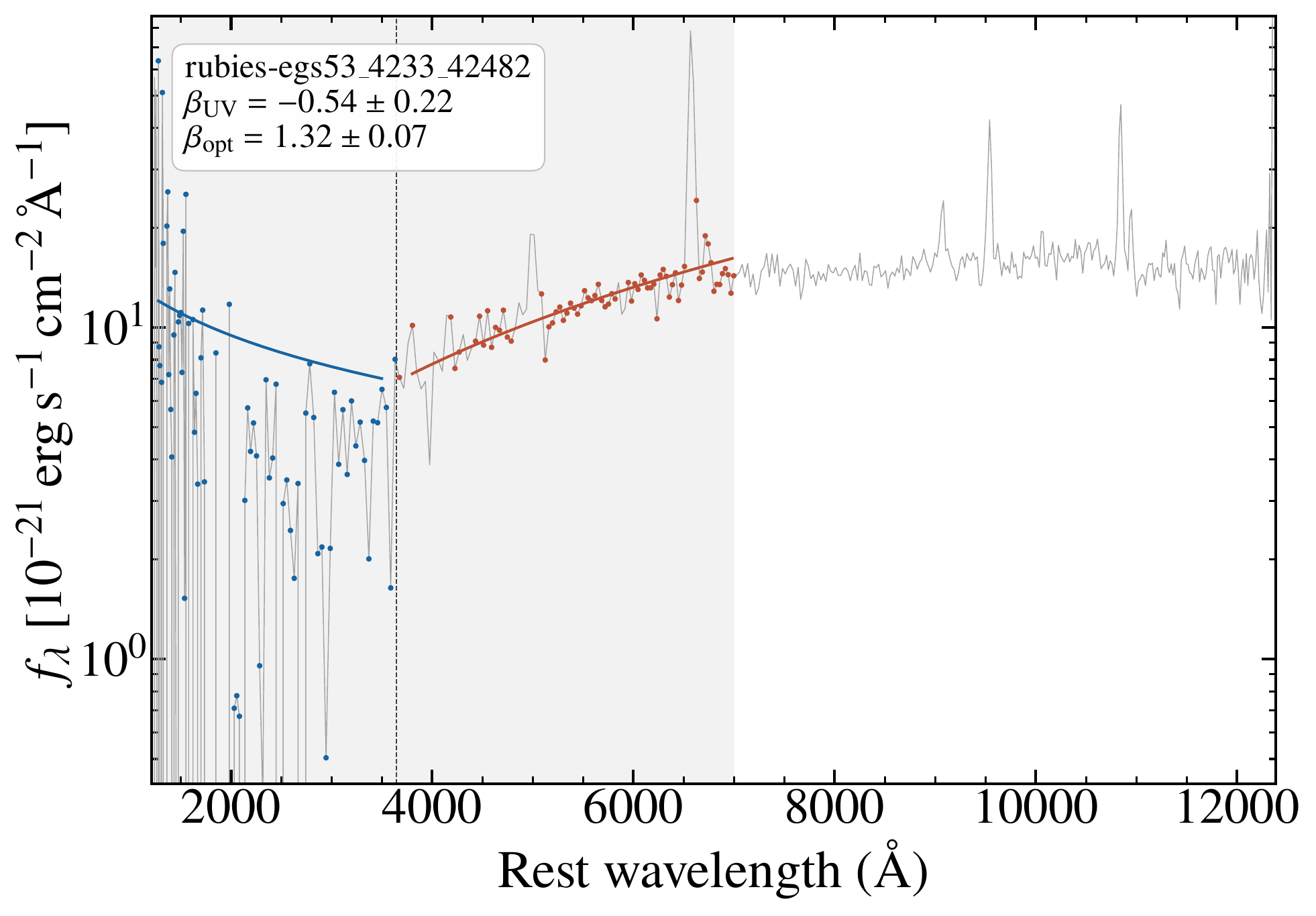}\hfill
\includegraphics[width=.48\linewidth]{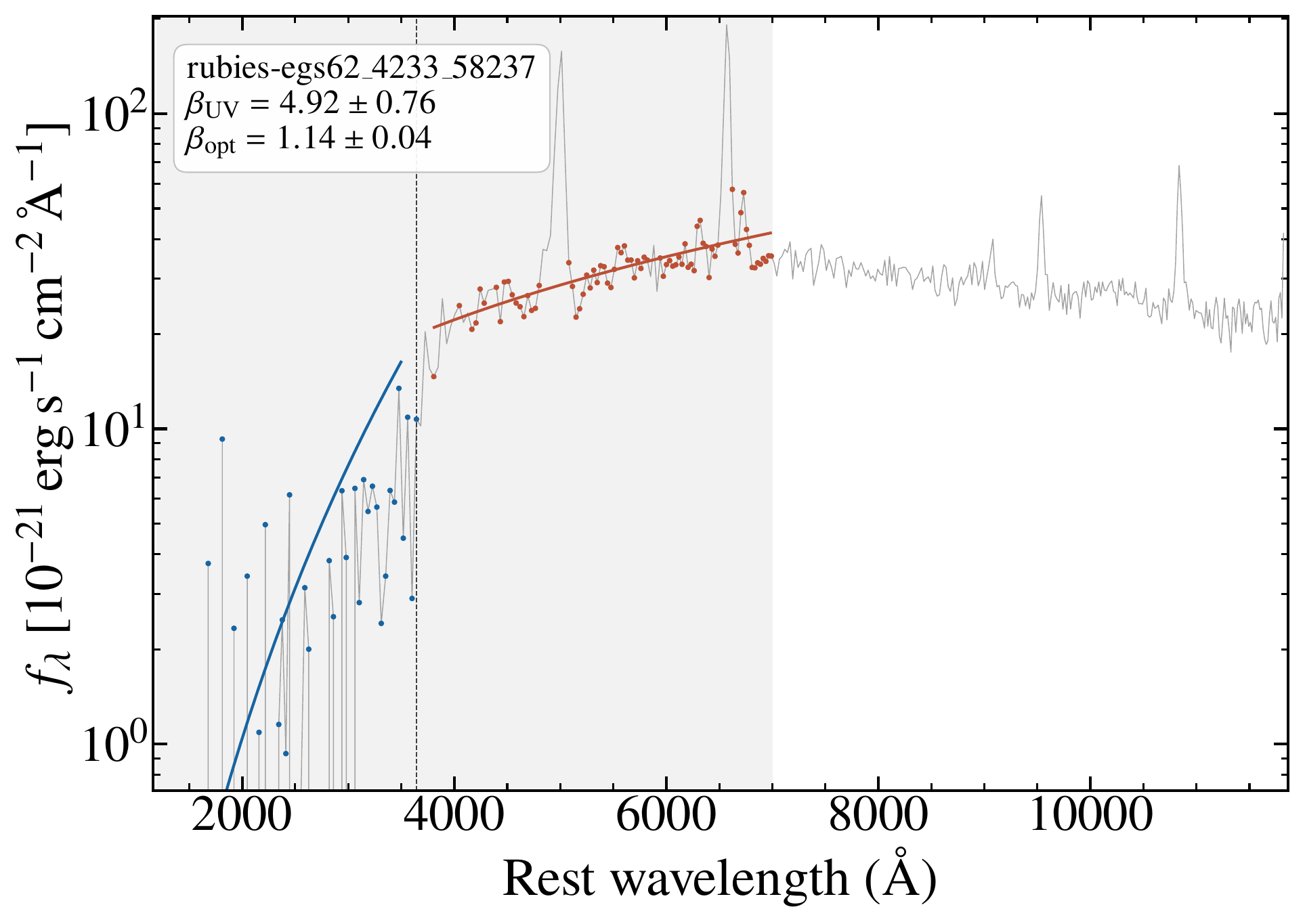}
\caption{
NIRSpec/PRISM spectra and continuum fits for four additional spectroscopically confirmed LRD templates. From left to right and top to bottom, the panels show \texttt{UNCOVER\_15383}, \texttt{UNCOVER\_16594}, \texttt{rubies-egs53\_4233\_42482}, and \texttt{rubies-egs62\_4233\_58237}. Gray curves show the spectra, while blue and red points mark the pixels used in the UV and optical continuum fit, respectively. The blue and red curves show the two branches of a single continuous broken-power-law fit with a fixed break at $3645\,\AA$. Each panel lists the fitted slopes. The first three sources satisfy the Classical V-shaped slope criteria; the fourth does not.
}
\label{fig:manual}
\end{figure*}

Figure~\ref{fig:manual} shows the NIRSpec/PRISM spectra and continuum fits of the four additional sources. The fitted UV and optical slopes determine whether each source belongs to the Classical V-shaped template subset.

Both UNCOVER sources have a relatively shallow UV continuum and a redder optical continuum across the fixed break at 3645~\AA. For \texttt{UNCOVER\_15383}, we measure $\beta_{\rm UV}=-0.89\pm0.03$ and $\beta_{\rm opt}=1.28\pm0.03$ from 115 UV and 209 optical fit pixels. For \texttt{UNCOVER\_16594}, the corresponding slopes are $-0.88\pm0.10$ and $1.56\pm0.08$, measured from 113 UV and 208 optical fit pixels. Both sources satisfy the Classical V-shaped criteria.

The RUBIES source \texttt{rubies-egs53\_4233\_42482} has $\beta_{\rm UV}=-0.54\pm0.22$ and $\beta_{\rm opt}=1.32\pm0.07$, based on 73 UV and 70 optical fit pixels. Its measured slopes satisfy the Classical V-shaped criteria, although $\beta_{\rm UV}$ lies close to the upper boundary of $-0.37$. The classification is therefore sensitive to uncertainty in its UV slope. In contrast, \texttt{rubies-egs62\_4233\_58237} has $\beta_{\rm UV}=4.92\pm0.76$ and $\beta_{\rm opt}=1.14\pm0.04$, based on 32 UV and 77 optical fit pixels. It belongs to the Full LRD template library but fails the Classical V-shaped UV-slope criterion. Thus, three of the four additional sources are included in the Classical V-shaped template subset.

\begingroup
\makeatletter
\patchcmd{\longdeluxetable}{\LTcapwidth=\wd\longtablebox}{\LTcapwidth=\textwidth}{}{}
\patchcmd{\longdeluxetable}{\hsize=\wd\longtablebox}{\hsize=\textwidth}{}{}
\patchcmd{\longdeluxetable}{\hsize=\wd\longtablebox}{\hsize=\textwidth}{}{}
\patchcmd{\endlongdeluxetable}{\hsize\wd\longtablebox}{\hsize\textwidth}{}{}
\makeatother
\startlongtable
\begin{deluxetable*}{@{\extracolsep{\fill}}rrrrrcc@{}}
\tabletypesize{\scriptsize}
\setlength{\tabcolsep}{4pt}
\renewcommand{\arraystretch}{1.12}
\tablecaption{Binned rest-frame UV luminosity functions of the Full and Classical V-shaped LRD populations in six redshift intervals, including candidate counts, posterior median true-LRD counts, spectroscopically confirmed counts, spectroscopically corrected counts, and the corresponding photometric and spectroscopic LFs.}
\label{tab:LRD_LF_six_bins}
\tablehead{
& \multicolumn{2}{c}{Photometric sample} & \multicolumn{2}{c}{Spectroscopic sample} & \multicolumn{2}{c}{$\log_{10}\!\left[\Phi/(\mathrm{cMpc}^{-3}\,\mathrm{mag}^{-1})\right]$} \\
\cmidrule(lr){2-3} \cmidrule(lr){4-5} \cmidrule(lr){6-7}
$M_{1450}$ & $N_{\rm cand}$ & $N_{\rm true,med}$ & $N_{\rm G3,LRD}$ & $N_{\rm spec}^{\rm eq}$ & Photometric & Spectroscopic \\
$[\mathrm{mag}]$ & & & & & &
}

\startdata
\multicolumn{7}{l}{\textbf{$3.0\leq z<3.5$}} \\*[1pt]
\multicolumn{7}{l}{\hspace{4pt}\textit{Full LRDs}} \\*
$-20$ & 2 & 2 & 1 & 1.9 & $-5.26^{+0.25}_{-0.30}$ & $-5.13^{+0.31}_{-0.38}$ \\
$-19$ & 1 & 0 & 0 & 0.0 & $\cdots$ & $\cdots$ \\
$-18$ & 7 & 5 & 2 & 5.1 & $-4.96^{+0.19}_{-0.23}$ & $-4.85^{+0.24}_{-0.30}$ \\
$-17$ & 3 & 2 & 0 & 0.0 & $-5.15^{+0.25}_{-0.32}$ & $\cdots$ \\
$-16$ & 2 & 2 & 0 & 0.0 & $-5.06^{+0.29}_{-0.39}$ & $\cdots$ \\
\addlinespace[2pt]
\multicolumn{7}{l}{\hspace{4pt}\textit{Classical V-shaped LRDs}} \\*
$-20$ & 1 & 1 & 0 & 0.0 & $-5.44^{+0.31}_{-0.43}$ & $\cdots$ \\
$-19$ & 1 & 0 & 0 & 0.0 & $\cdots$ & $\cdots$ \\
$-18$ & 3 & 3 & 0 & 0.0 & $-5.18^{+0.24}_{-0.31}$ & $\cdots$ \\
$-17$ & 2 & 2 & 0 & 0.0 & $-5.15^{+0.27}_{-0.36}$ & $\cdots$ \\
$-16$ & 1 & 1 & 0 & 0.0 & $-5.07^{+0.33}_{-0.44}$ & $\cdots$ \\
\midrule
\multicolumn{7}{l}{\textbf{$3.5\leq z<4.5$}} \\*[1pt]
\multicolumn{7}{l}{\hspace{4pt}\textit{Full LRDs}} \\*
$-21$ & 1 & 0 & 0 & 0.0 & $\cdots$ & $\cdots$ \\
$-20$ & 14 & 10 & 5 & 10.5 & $-5.16^{+0.13}_{-0.15}$ & $-5.12^{+0.18}_{-0.20}$ \\
$-19$ & 30 & 23 & 9 & 22.5 & $-4.80^{+0.09}_{-0.10}$ & $-4.78^{+0.14}_{-0.15}$ \\
$-18$ & 34 & 25 & 11 & 32.4 & $-4.68^{+0.09}_{-0.10}$ & $-4.55^{+0.13}_{-0.14}$ \\
$-17$ & 8 & 6 & 3 & 10.0 & $-5.04^{+0.16}_{-0.19}$ & $-4.78^{+0.22}_{-0.25}$ \\
$-16$ & 1 & 1 & 0 & 0.0 & $-5.35^{+0.35}_{-0.49}$ & $\cdots$ \\
\addlinespace[2pt]
\multicolumn{7}{l}{\hspace{4pt}\textit{Classical V-shaped LRDs}} \\*
$-21$ & 1 & 0 & 0 & 0.0 & $\cdots$ & $\cdots$ \\
$-20$ & 8 & 7 & 4 & 7.3 & $-5.37^{+0.16}_{-0.17}$ & $-5.29^{+0.19}_{-0.23}$ \\
$-19$ & 18 & 16 & 8 & 15.5 & $-5.00^{+0.11}_{-0.12}$ & $-4.98^{+0.14}_{-0.16}$ \\
$-18$ & 23 & 18 & 7 & 14.0 & $-4.88^{+0.10}_{-0.12}$ & $-4.96^{+0.16}_{-0.17}$ \\
$-17$ & 5 & 5 & 3 & 6.1 & $-5.21^{+0.19}_{-0.21}$ & $-5.04^{+0.21}_{-0.25}$ \\
\midrule
\multicolumn{7}{l}{\textbf{$4.5\leq z<5.5$}} \\*[1pt]
\multicolumn{7}{l}{\hspace{4pt}\textit{Full LRDs}} \\*
$-21$ & 2 & 1 & 0 & 0.0 & $-5.84^{+0.30}_{-0.42}$ & $\cdots$ \\
$-20$ & 13 & 9 & 2 & 4.4 & $-5.17^{+0.14}_{-0.16}$ & $-5.38^{+0.25}_{-0.29}$ \\
$-19$ & 42 & 27 & 8 & 21.1 & $-4.68^{+0.09}_{-0.09}$ & $-4.75^{+0.14}_{-0.16}$ \\
$-18$ & 34 & 23 & 6 & 18.8 & $-4.62^{+0.10}_{-0.11}$ & $-4.67^{+0.16}_{-0.19}$ \\
$-17$ & 13 & 9 & 5 & 18.2 & $-4.75^{+0.14}_{-0.17}$ & $-4.40^{+0.18}_{-0.20}$ \\
$-16$ & 1 & 1 & 0 & 0.0 & $-4.98^{+0.31}_{-0.41}$ & $\cdots$ \\
\addlinespace[2pt]
\multicolumn{7}{l}{\hspace{4pt}\textit{Classical V-shaped LRDs}} \\*
$-21$ & 1 & 1 & 0 & 0.0 & $-6.05^{+0.33}_{-0.48}$ & $\cdots$ \\
$-20$ & 12 & 8 & 2 & 4.2 & $-5.23^{+0.15}_{-0.17}$ & $-5.42^{+0.25}_{-0.30}$ \\
$-19$ & 30 & 20 & 4 & 8.8 & $-4.84^{+0.10}_{-0.11}$ & $-5.13^{+0.19}_{-0.22}$ \\
$-18$ & 17 & 15 & 5 & 11.2 & $-4.89^{+0.11}_{-0.12}$ & $-4.96^{+0.18}_{-0.20}$ \\
$-17$ & 8 & 7 & 5 & 11.3 & $-4.95^{+0.15}_{-0.17}$ & $-4.71^{+0.19}_{-0.20}$ \\
$-16$ & 1 & 1 & 0 & 0.0 & $-5.01^{+0.31}_{-0.37}$ & $\cdots$ \\
\midrule
\multicolumn{7}{l}{\textbf{$5.5\leq z<6.5$}} \\*[1pt]
\multicolumn{7}{l}{\hspace{4pt}\textit{Full LRDs}} \\*
$-21$ & 3 & 2 & 0 & 0.0 & $-5.52^{+0.26}_{-0.36}$ & $\cdots$ \\
$-20$ & 17 & 13 & 6 & 14.6 & $-4.76^{+0.12}_{-0.13}$ & $-4.68^{+0.17}_{-0.19}$ \\
$-19$ & 22 & 17 & 2 & 5.8 & $-4.58^{+0.11}_{-0.12}$ & $-4.95^{+0.24}_{-0.29}$ \\
$-18$ & 12 & 9 & 2 & 7.0 & $-4.58^{+0.14}_{-0.16}$ & $-4.61^{+0.25}_{-0.29}$ \\
$-17$ & 3 & 1 & 0 & 0.0 & $-4.82^{+0.30}_{-0.41}$ & $\cdots$ \\
\multicolumn{7}{l}{\hspace{4pt}\textit{Classical V-shaped LRDs}} \\*
$-21$ & 2 & 1 & 0 & 0.0 & $-5.74^{+0.31}_{-0.43}$ & $\cdots$ \\
$-20$ & 9 & 8 & 3 & 9.2 & $-4.98^{+0.14}_{-0.16}$ & $-4.88^{+0.23}_{-0.27}$ \\
$-19$ & 16 & 13 & 0 & 0.0 & $-4.75^{+0.12}_{-0.14}$ & $\cdots$ \\
$-18$ & 6 & 6 & 2 & 7.7 & $-4.88^{+0.16}_{-0.19}$ & $-4.67^{+0.26}_{-0.30}$ \\
$-17$ & 1 & 1 & 0 & 0.0 & $-5.05^{+0.30}_{-0.40}$ & $\cdots$ \\
\midrule
\multicolumn{7}{l}{\textbf{$6.5\leq z<7.5$}} \\*[1pt]
\multicolumn{7}{l}{\hspace{4pt}\textit{Full LRDs}} \\*
$-20$ & 9 & 7 & 5 & 12.9 & $-4.86^{+0.14}_{-0.17}$ & $-4.60^{+0.18}_{-0.20}$ \\
$-19$ & 13 & 10 & 4 & 12.4 & $-4.57^{+0.14}_{-0.16}$ & $-4.44^{+0.20}_{-0.22}$ \\
$-18$ & 8 & 6 & 0 & 0.0 & $-4.38^{+0.19}_{-0.23}$ & $\cdots$ \\
\addlinespace[2pt]
\multicolumn{7}{l}{\hspace{4pt}\textit{Classical V-shaped LRDs}} \\*
$-20$ & 5 & 5 & 4 & 10.7 & $-5.04^{+0.17}_{-0.20}$ & $-4.68^{+0.20}_{-0.23}$ \\
$-19$ & 9 & 8 & 4 & 12.0 & $-4.70^{+0.14}_{-0.17}$ & $-4.48^{+0.21}_{-0.23}$ \\
$-18$ & 2 & 2 & 0 & 0.0 & $-4.80^{+0.25}_{-0.31}$ & $\cdots$ \\
\midrule
\multicolumn{7}{l}{\textbf{$7.5\leq z<8.5$}} \\*[1pt]
\multicolumn{7}{l}{\hspace{4pt}\textit{Full LRDs}} \\*
$-21$ & 1 & 1 & 0 & 0.0 & $-5.47^{+0.34}_{-0.49}$ & $\cdots$ \\
$-20$ & 1 & 1 & 1 & 2.6 & $-5.27^{+0.30}_{-0.39}$ & $-4.85^{+0.31}_{-0.37}$ \\
$-19$ & 1 & 0 & 0 & 0.0 & $\cdots$ & $\cdots$ \\
\addlinespace[2pt]
\multicolumn{7}{l}{\hspace{4pt}\textit{Classical V-shaped LRDs}} \\*
$-21$ & 1 & 1 & 0 & 0.0 & $-5.55^{+0.35}_{-0.51}$ & $\cdots$ \\
$-20$ & 1 & 1 & 1 & 1.9 & $-5.34^{+0.30}_{-0.36}$ & $-5.06^{+0.31}_{-0.37}$ \\
$-19$ & 1 & 0 & 0 & 0.0 & $\cdots$ & $\cdots$ \\
\enddata
%\tablecomments{All magnitude bins have $\Delta M_{1450}=1.0$ mag. $N_{\rm cand}$ is the observed candidate count, and $N_{\rm true,med}$ is the posterior median of the integer-valued latent LRD count inferred from the purity model. $N_{\rm G3,LRD}$ counts confirmed LRDs with direct DJA Grade-3 spectra. The equivalent spectroscopically corrected count, $N_{\rm spec}^{\rm eq}=N_{\rm G3,LRD}(V_{\rm img}/V_{\rm spec})$, illustrates the correction for incomplete spectroscopic acquisition. The spectroscopic LF itself uses $N_{\rm G3,LRD}$ and the corrected effective volume $V_{\rm spec}$. Both LFs account for image-selection incompleteness through their effective volumes. The LF values are posterior medians of $\log_{10}\Phi$ with 16th--84th percentile uncertainties. Equivalent counts are approximate and rounded to one decimal place. Ellipses indicate bins without a reported LF measurement. Magnitude bins containing no candidates are omitted.}
\end{deluxetable*}
\endgroup

\begingroup
\makeatletter
\patchcmd{\longdeluxetable}{\LTcapwidth=\wd\longtablebox}{\LTcapwidth=\textwidth}{}{}
\patchcmd{\longdeluxetable}{\hsize=\wd\longtablebox}{\hsize=\textwidth}{}{}
\patchcmd{\longdeluxetable}{\hsize=\wd\longtablebox}{\hsize=\textwidth}{}{}
\patchcmd{\endlongdeluxetable}{\hsize\wd\longtablebox}{\hsize\textwidth}{}{}
\makeatother
\startlongtable
\begin{deluxetable*}{@{\extracolsep{\fill}}lrrrrrrcl@{}}
\tabletypesize{\scriptsize}
\setlength{\tabcolsep}{2pt}
\renewcommand{\arraystretch}{1.12}
\tablecaption{The 173 empirical LRD templates used for the Full LRD selection-function calculation. The Classical V-shaped subset contains the 122 entries marked Y.}
\label{tab:empirical_template_catalog}
\tablehead{
Source name & RA & Dec & $z_{\rm spec}$ & $\mathrm{M}_{1450}$ & $\beta_{\rm UV}$ & $\beta_{\rm opt}$ & V-shaped & References \\
 & [deg] & [deg] & & [mag] & & & & \\
}
\startdata
\texttt{\detokenize{jades-gdn2-28074}} & 189.064582 & +62.273823 & 2.2735 & -20.119 & -1.9059 & +2.8726 & Y & Barro26 \\
\texttt{\detokenize{uncover-61-20698}} & 3.556700 & -30.408200 & 2.4173 & -18.017 & -2.1517 & +2.5495 & Y & de Graaff25 \\
\texttt{\detokenize{rubies-uds1-11917}} & 34.268300 & -5.295200 & 2.5857 & -15.888 & -3.6463 & +0.6764 & N & de Graaff25 \\
\texttt{\detokenize{rubies-egs63-38434}} & 214.887100 & +52.845400 & 2.8590 & -17.526 & -3.5977 & +0.6245 & N & de Graaff25 \\
\texttt{\detokenize{nexus-obs5-20152}} & 268.526000 & +65.227700 & 2.8693 & -19.573 & -2.4258 & +2.0380 & Y & de Graaff25 \\
\texttt{\detokenize{rubies-uds21-175975}} & 34.210400 & -5.098700 & 2.9520 & -17.035 & -2.7086 & +1.4293 & Y & de Graaff25 \\
\texttt{\detokenize{rubies-uds1-40579}} & 34.244200 & -5.245871 & 3.1136 & -18.162 & -0.2887 & +3.7953 & N & de Graaff25; Hviding25; Barro26 \\
\texttt{\detokenize{jades-gds-wide-12402}} & 53.132669 & -27.765482 & 3.1927 & -17.538 & +0.2313 & +1.1028 & N & de Graaff25; Barro26 \\
\texttt{\detokenize{rubies-uds23-144195}} & 34.325156 & -5.143685 & 3.3600 & -16.608 & -0.2830 & +0.4964 & N & Hviding25; Barro26 \\
\texttt{\detokenize{jades-gdn198-53501}} & 189.295056 & +62.193572 & 3.4360 & -18.430 & -1.8569 & +0.6678 & Y & de Graaff25; Barro26 \\
\texttt{\detokenize{rubies-egs53-42482}} & 214.837700 & +52.820000 & 3.4531 & -18.279 & -0.5354 & +1.3167 & Y & Zhang26 positive \\
\texttt{\detokenize{gto-wide-uds11-3284}} & 34.483585 & -5.168945 & 3.4724 & -19.612 & -2.2780 & -0.5702 & N & Barro26 \\
\texttt{\detokenize{capers-cos10-30440}} & 150.120910 & +2.317934 & 3.5045 & -18.457 & -1.9576 & +0.2082 & Y & de Graaff25; Barro26 \\
\texttt{\detokenize{rubies-egs62-50812}} & 214.845490 & +52.848281 & 3.5259 & -18.907 & -2.1216 & -0.9618 & N & Barro26 \\
\texttt{\detokenize{rubies-uds31-154183}} & 34.410749 & -5.129664 & 3.5489 & -18.356 & +1.2450 & +0.9559 & N & Hviding25; Barro26 \\
\texttt{\detokenize{rubies-egs62-58237}} & 214.850600 & +52.866000 & 3.6486 & -16.541 & +4.9168 & +1.1380 & N & Zhang26 positive \\
\texttt{\detokenize{nexus-obs3-21941}} & 268.532500 & +65.267700 & 3.6705 & -19.015 & -2.2766 & +1.4143 & Y & de Graaff25 \\
\texttt{\detokenize{rubies-uds42-23438}} & 34.338271 & -5.280895 & 3.6860 & -18.797 & -2.0766 & +0.4891 & Y & de Graaff25; Hviding25; Barro26 \\
\texttt{\detokenize{capers-egs55-24745}} & 214.814779 & +52.748950 & 3.6865 & -19.935 & -2.3520 & -0.6239 & N & Barro26 \\
\texttt{\detokenize{capers-udsp1-24309}} & 34.515779 & -5.195181 & 3.7009 & -18.579 & -1.3731 & -0.4464 & N & Barro26 \\
\texttt{\detokenize{capers-udsp2-15322}} & 34.419840 & -5.154228 & 3.7019 & -18.612 & -0.8102 & +1.0765 & Y & de Graaff25; Barro26 \\
\texttt{\detokenize{gds-barrufet-s67-4490}} & 53.041044 & -27.854484 & 3.7058 & -19.212 & -2.0602 & +0.8435 & Y & de Graaff25; Barro26 \\
\texttt{\detokenize{capers-cos19-2783}} & 150.158040 & +2.484196 & 3.7151 & -18.674 & -2.0928 & -0.6023 & N & Barro26 \\
\texttt{\detokenize{capers-cos19-9226}} & 150.175938 & +2.432430 & 3.7241 & -19.674 & -1.8885 & +1.3580 & Y & de Graaff25; Barro26 \\
\texttt{\detokenize{gds-barrufet-s67-4820}} & 53.034891 & -27.852193 & 3.7994 & -18.670 & -1.8432 & +0.5744 & Y & de Graaff25; Barro26 \\
\texttt{\detokenize{rubies-uds42-10036}} & 34.381664 & -5.303754 & 3.8080 & -18.447 & -1.8851 & -0.1844 & N & Barro26 \\
\texttt{\detokenize{capers-egs53-7761}} & 214.840034 & +52.860648 & 3.8592 & -18.231 & -1.8714 & +0.6724 & Y & Barro26 \\
\texttt{\detokenize{jades-gdn10-27830}} & 189.254465 & +62.249256 & 3.9213 & -19.673 & -2.1290 & +0.6221 & Y & Barro26 \\
\texttt{\detokenize{cosmos-transients-58018}} & 150.144443 & +2.344393 & 3.9263 & -19.984 & -1.9297 & +1.2034 & Y & de Graaff25; Barro26 \\
\texttt{\detokenize{jades-gds-wide-13329}} & 53.139038 & -27.784433 & 3.9350 & -18.988 & -2.0773 & +0.3087 & Y & de Graaff25; Barro26 \\
\texttt{\detokenize{rubies-uds42-16053}} & 34.367090 & -5.293532 & 3.9578 & -16.616 & -2.0493 & +0.6618 & Y & Barro26 \\
\texttt{\detokenize{rubies-uds23-147411}} & 34.360710 & -5.139081 & 3.9638 & -18.190 & -1.9903 & +0.0616 & Y & Barro26 \\
\texttt{\detokenize{mom-uds01-149501}} & 34.386713 & -5.136108 & 3.9660 & -19.146 & -2.1799 & -0.0488 & N & de Graaff25; Barro26 \\
\texttt{\detokenize{gto-wide-uds13-4273}} & 34.363495 & -5.176980 & 4.0539 & -19.595 & -2.1829 & +1.1062 & Y & de Graaff25; Barro26 \\
\texttt{\detokenize{rubies-uds23-167741}} & 34.334603 & -5.110269 & 4.1157 & -19.781 & -2.1096 & -0.2979 & N & Hviding25; Barro26 \\
\texttt{\detokenize{rubies-uds1-31747}} & 34.223757 & -5.260245 & 4.1294 & -17.787 & -1.0242 & +0.6680 & Y & Hviding25; Barro26 \\
\texttt{\detokenize{jades-gdn09-73488}} & 189.197396 & +62.177233 & 4.1309 & -19.330 & -2.0111 & +0.6638 & Y & de Graaff25; Barro26 \\
\texttt{\detokenize{rubies-uds22-119957}} & 34.268908 & -5.176722 & 4.1516 & -18.151 & -1.9283 & +1.1535 & Y & de Graaff25; Hviding25; Barro26 \\
\texttt{\detokenize{capers-egs65-19799}} & 214.924146 & +52.849047 & 4.2236 & -18.679 & +0.0478 & +0.9765 & N & de Graaff25; Hviding25; Barro26 \\
\texttt{\detokenize{rxj2129-ddt-11024}} & 322.416334 & +0.098129 & 4.2949 & -20.568 & -2.4665 & +1.3076 & Y & de Graaff25 \\
\texttt{\detokenize{capers-cos16-18263}} & 150.175833 & +2.378730 & 4.3837 & -19.122 & -2.0164 & -0.2360 & N & Barro26 \\
\texttt{\detokenize{mom-cos04-292585}} & 150.072000 & +2.297300 & 4.3837 & -19.883 & -1.3908 & +0.9596 & Y & de Graaff25 \\
\texttt{\detokenize{nexus-obs3-10868}} & 268.441000 & +65.167600 & 4.3886 & -18.592 & -1.2146 & +0.9414 & Y & de Graaff25 \\
\texttt{\detokenize{mom-cos05-324506}} & 150.110243 & +2.402209 & 4.3891 & -18.359 & -0.9181 & +1.4404 & Y & de Graaff25 \\
\texttt{\detokenize{capers-cos07-43711}} & 150.102626 & +2.249597 & 4.4204 & -19.506 & -1.6776 & +1.0643 & Y & de Graaff25; Barro26 \\
\texttt{\detokenize{nexus-obs5-2314}} & 268.541900 & +65.138800 & 4.4221 & -18.423 & -2.5588 & +3.8526 & Y & de Graaff25 \\
\texttt{\detokenize{capers-cos10-32659}} & 150.124025 & +2.306827 & 4.4422 & -17.133 & -1.9974 & +0.7568 & Y & de Graaff25; Barro26 \\
\texttt{\detokenize{jades-gdn198-53757}} & 189.269777 & +62.194210 & 4.4503 & -19.118 & -2.0879 & +0.8387 & Y & Barro26 \\
\texttt{\detokenize{uncover-45924}} & 3.584760 & -30.343628 & 4.4634 & -19.869 & +0.1979 & +1.3037 & N & de Graaff25; Barro26 \\
\texttt{\detokenize{mom-cos04-298768}} & 150.060600 & +2.306000 & 4.4744 & -16.507 & -2.5680 & +0.0793 & Y & de Graaff25 \\
\texttt{\detokenize{macsj0647-1045}} & 101.933400 & +70.198300 & 4.5276 & -19.377 & -2.0203 & +1.1945 & Y & de Graaff25 \\
\texttt{\detokenize{capers-egs47-19300}} & 215.022070 & +52.920786 & 4.5333 & -18.447 & -1.8770 & +1.0429 & Y & de Graaff25; Hviding25 \\
\texttt{\detokenize{nexus-obs3-10835}} & 268.437700 & +65.167500 & 4.6501 & -18.509 & -2.3652 & +3.2351 & Y & de Graaff25 \\
\texttt{\detokenize{jades-gdn11-20621}} & 189.122513 & +62.292852 & 4.6832 & -18.106 & -2.0241 & -1.3962 & N & Barro26 \\
\texttt{\detokenize{gto-wide-uds14-4446}} & 34.270712 & -5.217671 & 4.6835 & -19.641 & -1.5510 & +1.3252 & Y & de Graaff25; Barro26 \\
\texttt{\detokenize{rubies-uds21-182791}} & 34.213813 & -5.087050 & 4.7174 & -19.295 & -1.6637 & +1.3907 & Y & de Graaff25; Hviding25; Barro26 \\
\texttt{\detokenize{egs-nelsonx-71365}} & 214.895545 & +52.906722 & 4.8042 & -18.400 & -1.7573 & +0.9677 & Y & de Graaff25 \\
\texttt{\detokenize{jades-gds02-38562}} & 53.135864 & -27.871645 & 4.8218 & -18.926 & -1.9696 & -0.3002 & N & de Graaff25; Barro26 \\
\texttt{\detokenize{jades-gds-w09-2993}} & 53.088975 & -27.738197 & 4.8245 & -17.985 & -0.2877 & +1.1663 & N & de Graaff25 \\
\texttt{\detokenize{jades-gdn198-39353}} & 189.293952 & +62.153091 & 4.8534 & -18.724 & -2.7103 & +0.1911 & Y & de Graaff25; Barro26 \\
\texttt{\detokenize{uncover-49702}} & 3.547714 & -30.333702 & 4.8667 & -16.043 & -1.4139 & +0.5108 & Y & de Graaff25; Barro26 \\
\texttt{\detokenize{mom-cos05-312568}} & 150.105849 & +2.446823 & 4.9161 & -18.679 & -0.8480 & +0.8325 & Y & de Graaff25 \\
\texttt{\detokenize{egs-nelsonx-51623}} & 214.886818 & +52.855389 & 4.9589 & -18.271 & -0.5813 & +1.2012 & Y & de Graaff25; Hviding25; Barro26 \\
\texttt{\detokenize{uncover-38108}} & 3.530009 & -30.358013 & 4.9685 & -19.103 & -2.1220 & +1.0849 & Y & de Graaff25; Barro26 \\
\texttt{\detokenize{rubies-uds43-40800}} & 34.324122 & -5.252789 & 4.9824 & -17.952 & -1.7617 & -0.1574 & N & de Graaff25 \\
\texttt{\detokenize{capers-egs61-23961}} & 214.899699 & +52.812840 & 5.0019 & -17.409 & -0.5381 & +0.7892 & Y & de Graaff25 \\
\texttt{\detokenize{jades-gdn198-68797}} & 189.229137 & +62.146190 & 5.0433 & -20.163 & -0.6228 & +3.1590 & Y & de Graaff25; Barro26 \\
\texttt{\detokenize{uncover-61-21547}} & 3.550838 & -30.406598 & 5.0579 & -18.915 & -0.7190 & +0.8335 & Y & de Graaff25; Barro26 \\
\texttt{\detokenize{jades-gds06-159717}} & 53.097528 & -27.901260 & 5.0744 & -20.333 & -2.0176 & +1.7092 & Y & de Graaff25; Barro26 \\
\texttt{\detokenize{rubies-egs61-61496}} & 214.972441 & +52.962192 & 5.0837 & -16.729 & -1.6569 & +0.4828 & Y & de Graaff25; Hviding25; Barro26 \\
\texttt{\detokenize{ceers-ddt-1768}} & 214.925759 & +52.945662 & 5.0884 & -16.939 & -1.4326 & +0.9759 & Y & de Graaff25; Barro26 \\
\texttt{\detokenize{mom-cos03-233464}} & 150.071671 & +2.200408 & 5.1024 & -19.777 & -2.0008 & +2.0287 & Y & de Graaff25 \\
\texttt{\detokenize{capers-egs61-12630}} & 214.869654 & +52.855608 & 5.1060 & -19.213 & -1.9128 & -1.6299 & N & Barro26 \\
\texttt{\detokenize{rubies-egs61-952625}} & 214.975529 & +52.925268 & 5.1086 & -17.729 & -2.3120 & +0.3014 & Y & de Graaff25; Hviding25 \\
\texttt{\detokenize{rubies-uds42-830237}} & 34.374852 & -5.275529 & 5.1200 & -17.527 & -2.2048 & -0.0448 & N & Hviding25 \\
\texttt{\detokenize{capers-udsp2-10997}} & 34.424311 & -5.136491 & 5.1531 & -19.091 & +0.4637 & +0.3007 & N & Hviding25; Barro26 \\
\texttt{\detokenize{uncover-61-27114}} & 3.545783 & -30.395726 & 5.1957 & -17.610 & -1.3744 & +1.3502 & Y & Barro26 \\
\texttt{\detokenize{capers-egs47-9244}} & 214.985675 & +52.956230 & 5.2002 & -19.206 & -1.9939 & -0.6794 & N & Barro26 \\
\texttt{\detokenize{cosmos-transients-65449}} & 150.132193 & +2.380441 & 5.2050 & -18.129 & -2.1447 & +0.1809 & Y & de Graaff25 \\
\texttt{\detokenize{jades-gdn09-77652}} & 189.293228 & +62.199003 & 5.2322 & -19.201 & -1.9393 & -0.5290 & N & Barro26 \\
\texttt{\detokenize{capers-egs65-24425}} & 214.987487 & +52.873114 & 5.2325 & -19.139 & -1.8805 & -0.8297 & N & Barro26 \\
\texttt{\detokenize{capers-egs53-11320}} & 214.823450 & +52.830278 & 5.2369 & -19.937 & -2.1657 & -0.5020 & N & Barro26 \\
\texttt{\detokenize{rubies-uds33-53692}} & 34.455376 & -5.231814 & 5.2793 & -16.748 & -1.4103 & +0.4343 & Y & Hviding25 \\
\texttt{\detokenize{capers-egs61-20952}} & 214.880185 & +52.812566 & 5.2832 & -19.486 & -1.7867 & -0.0375 & N & Barro26 \\
\texttt{\detokenize{rubies-egs53-42046}} & 214.795368 & +52.788847 & 5.2845 & -18.833 & -0.4422 & +2.0483 & Y & de Graaff25; Hviding25; Barro26 \\
\texttt{\detokenize{rubies-egs51-926125}} & 215.137081 & +52.988554 & 5.2879 & -18.245 & -1.9289 & +1.0726 & Y & de Graaff25; Hviding25; Barro26 \\
\texttt{\detokenize{rubies-uds21-970351}} & 34.261900 & -5.105205 & 5.2891 & -17.464 & -1.0651 & +0.4292 & Y & Hviding25 \\
\texttt{\detokenize{mom-cos04-279078}} & 150.082816 & +2.277726 & 5.3801 & -18.583 & -1.7944 & +1.5301 & Y & de Graaff25 \\
\texttt{\detokenize{rubies-uds33-29813}} & 34.453355 & -5.270717 & 5.4400 & -19.028 & -2.0074 & +0.1952 & Y & Hviding25 \\
\texttt{\detokenize{jades-gds05-204851}} & 53.138593 & -27.790253 & 5.4855 & -19.663 & -1.6671 & +0.9621 & Y & de Graaff25; Barro26 \\
\texttt{\detokenize{jades-gds03-73690}} & 53.060546 & -27.848403 & 5.5017 & -17.546 & -1.8993 & -0.0651 & N & Barro26 \\
\texttt{\detokenize{capers-udsp1-23419}} & 34.471107 & -5.190455 & 5.5160 & -19.764 & -1.6039 & +1.1958 & Y & de Graaff25; Barro26 \\
\texttt{\detokenize{rubies-uds23-172350}} & 34.368951 & -5.103941 & 5.5865 & -18.481 & -1.1178 & +0.4449 & Y & de Graaff25; Hviding25; Barro26 \\
\texttt{\detokenize{capers-cos01-55600}} & 150.132298 & +2.169688 & 5.5948 & -19.137 & -1.7589 & -0.5899 & N & Barro26 \\
\texttt{\detokenize{jades-gdn11-1093}} & 189.179742 & +62.224628 & 5.5975 & -17.713 & -1.8086 & +0.0955 & Y & Barro26 \\
\texttt{\detokenize{rubies-egs61-69475}} & 214.949188 & +52.964137 & 5.6204 & -18.025 & -1.8019 & -0.0861 & N & Barro26 \\
\texttt{\detokenize{ceers-746}} & 214.809142 & +52.868484 & 5.6298 & -17.971 & -2.0172 & +1.3434 & Y & de Graaff25 \\
\texttt{\detokenize{rubies-uds42-19521}} & 34.383658 & -5.287738 & 5.6716 & -19.071 & -2.1535 & +0.1266 & Y & Barro26 \\
\texttt{\detokenize{rubies-uds3-47509}} & 34.264602 & -5.232586 & 5.6720 & -19.926 & -1.8092 & +0.4712 & Y & de Graaff25; Barro26 \\
\texttt{\detokenize{rubies-uds22-139709}} & 34.296000 & -5.149900 & 5.6840 & -19.965 & -3.2941 & +2.4004 & N & de Graaff25 \\
\texttt{\detokenize{rubies-egs52-37124}} & 214.990977 & +52.916524 & 5.6852 & -18.059 & -1.1376 & +0.9485 & Y & Hviding25 \\
\texttt{\detokenize{uncover-4286}} & 3.619201 & -30.423270 & 5.8352 & -19.040 & -1.3061 & +1.4124 & Y & de Graaff25; Barro26 \\
\texttt{\detokenize{mom-cos04-296671}} & 150.067839 & +2.303305 & 5.8509 & -18.976 & -2.0035 & +0.7554 & Y & de Graaff25 \\
\texttt{\detokenize{mom-cos04-279058}} & 150.078025 & +2.277620 & 5.8543 & -19.203 & -0.6715 & +1.0445 & Y & de Graaff25 \\
\texttt{\detokenize{nexus-obs3-12143}} & 268.428300 & +65.173500 & 5.8674 & -19.927 & -2.0882 & +1.5645 & Y & de Graaff25 \\
\texttt{\detokenize{jades-gdn-38147}} & 189.270675 & +62.148418 & 5.8713 & -20.114 & -1.8789 & +0.0014 & Y & Barro26 \\
\texttt{\detokenize{jades-gdn10-61888}} & 189.168016 & +62.217013 & 5.8782 & -18.801 & -1.8872 & -0.8509 & N & Barro26 \\
\texttt{\detokenize{jades-gds-wide2-9698}} & 53.140779 & -27.802179 & 5.9177 & -19.573 & -2.2158 & -0.7054 & N & Barro26 \\
\texttt{\detokenize{gds-deep-13704}} & 53.126540 & -27.818090 & 5.9190 & -19.408 & -2.2123 & -0.1639 & N & Barro26 \\
\texttt{\detokenize{jades-gds08-30148179}} & 53.142078 & -27.779851 & 5.9221 & -20.373 & -2.0422 & -1.2471 & N & Barro26 \\
\texttt{\detokenize{capers-cos19-4771}} & 150.161029 & +2.465804 & 5.9273 & -18.960 & -2.2776 & +2.0456 & Y & de Graaff25; Barro26 \\
\texttt{\detokenize{gds-egami-ddt-89635}} & 53.128053 & -27.829166 & 5.9431 & -19.050 & -2.0045 & -0.7525 & N & Barro26 \\
\texttt{\detokenize{gto-wide-uds12-1259}} & 34.422285 & -5.250725 & 5.9679 & -20.140 & -1.8996 & -0.1660 & N & Barro26 \\
\texttt{\detokenize{mom-cos04-347410}} & 150.072904 & +2.323621 & 6.0405 & -18.480 & -1.7002 & +0.6690 & Y & de Graaff25 \\
\texttt{\detokenize{mom-cos05-314237}} & 150.093818 & +2.438553 & 6.0426 & -18.073 & -1.3077 & +1.2818 & Y & de Graaff25 \\
\texttt{\detokenize{rubies-uds21-174752}} & 34.205831 & -5.100451 & 6.0457 & -20.490 & -2.1073 & -0.8131 & N & Barro26 \\
\texttt{\detokenize{rubies-uds2-59492}} & 34.277587 & -5.210143 & 6.1099 & -19.226 & -2.1701 & +0.1320 & Y & Barro26 \\
\texttt{\detokenize{rubies-uds32-966096}} & 34.466744 & -5.100901 & 6.1657 & -19.079 & -2.0812 & +0.2006 & Y & Barro26 \\
\texttt{\detokenize{rubies-uds3-50716}} & 34.313154 & -5.226781 & 6.1706 & -17.983 & -1.8813 & +1.2411 & Y & de Graaff25; Hviding25 \\
\texttt{\detokenize{jades-gds02-13418}} & 53.107225 & -27.890604 & 6.1715 & -19.490 & -2.2110 & -0.2008 & N & Barro26 \\
\texttt{\detokenize{jades-gds07-210600}} & 53.166114 & -27.772039 & 6.3113 & -18.985 & -1.6009 & -0.4902 & N & Barro26 \\
\texttt{\detokenize{uncover-61-24968}} & 3.620607 & -30.399951 & 6.3468 & -18.842 & -1.8896 & +0.8466 & Y & de Graaff25; Barro26 \\
\texttt{\detokenize{capers-cos13-160387}} & 150.129404 & +2.393668 & 6.3800 & -17.951 & -1.8957 & +0.4022 & Y & de Graaff25 \\
\texttt{\detokenize{uds-57040}} & 34.470042 & -5.238069 & 6.4200 & -20.720 & -1.4916 & +2.3810 & Y & Hviding25 \\
\texttt{\detokenize{rubies-uds42-36171}} & 34.345003 & -5.260115 & 6.4700 & -16.138 & -0.9496 & +0.4644 & Y & Hviding25 \\
\texttt{\detokenize{capers-cos07-35805}} & 150.055361 & +2.291588 & 6.5284 & -20.562 & -2.2121 & +0.1713 & Y & Barro26 \\
\texttt{\detokenize{rubies-uds21-967770}} & 34.228526 & -5.101526 & 6.5900 & -17.783 & -1.6883 & +0.8563 & Y & Hviding25; Barro26 \\
\texttt{\detokenize{capers-egs53-10108}} & 214.797532 & +52.818752 & 6.6231 & -19.162 & -1.7393 & +0.3571 & Y & de Graaff25; Hviding25; Barro26 \\
\texttt{\detokenize{rubies-uds1-33938}} & 34.266442 & -5.256391 & 6.6300 & -18.524 & -1.9202 & +0.7166 & Y & Hviding25 \\
\texttt{\detokenize{mom-uds02-136569}} & 34.228875 & -5.154019 & 6.6317 & -18.504 & -2.1956 & +0.2563 & Y & Barro26 \\
\texttt{\detokenize{jades-gdn2-38509}} & 189.091472 & +62.228109 & 6.6805 & -19.102 & -1.9066 & +0.0140 & Y & Barro26 \\
\texttt{\detokenize{capers-egs49-11585}} & 214.892249 & +52.877403 & 6.6958 & -19.767 & +0.3992 & +1.3946 & N & de Graaff25; Hviding25; Barro26 \\
\texttt{\detokenize{egs-nelsonx-47962}} & 214.892479 & +52.856891 & 6.7286 & -19.716 & -1.7995 & +0.5454 & Y & de Graaff25; Hviding25; Barro26 \\
\texttt{\detokenize{uncover-61-10065}} & 3.592416 & -30.432824 & 6.7410 & -18.229 & -2.0878 & +0.4488 & Y & Barro26 \\
\texttt{\detokenize{jades-gdn2-954}} & 189.151970 & +62.259640 & 6.7600 & -19.958 & -1.8651 & +1.0903 & Y & Barro26 \\
\texttt{\detokenize{uncover-41225}} & 3.533994 & -30.353307 & 6.7700 & -19.352 & -1.4490 & +0.6301 & Y & Barro26 \\
\texttt{\detokenize{rubies-uds42-807469}} & 34.376139 & -5.310366 & 6.7795 & -18.766 & -1.0842 & +1.9271 & Y & Hviding25 \\
\texttt{\detokenize{rubies-egs51-927271}} & 215.078259 & +52.948497 & 6.7886 & -18.876 & -1.8588 & +0.9084 & Y & de Graaff25; Hviding25; Barro26 \\
\texttt{\detokenize{rubies-uds1-928474}} & 34.243700 & -5.271400 & 6.9295 & -17.840 & -1.8713 & +1.1212 & Y & de Graaff25 \\
\texttt{\detokenize{rubies-uds33-842741}} & 34.504932 & -5.257991 & 6.9629 & -19.682 & -1.8569 & -0.3813 & N & Barro26 \\
\texttt{\detokenize{rubies-egs61-55604}} & 214.983026 & +52.956001 & 6.9886 & -20.006 & -1.1617 & +1.8978 & Y & de Graaff25; Hviding25; Barro26 \\
\texttt{\detokenize{cosmos-transients-61234}} & 150.106900 & +2.360046 & 7.0034 & -19.549 & -1.2057 & +0.8110 & Y & de Graaff25; Barro26 \\
\texttt{\detokenize{cosmos-transients-66964}} & 150.125820 & +2.389714 & 7.0290 & -19.398 & -2.1666 & +0.0529 & Y & Barro26 \\
\texttt{\detokenize{uncover-28876}} & 3.569597 & -30.373223 & 7.0362 & -18.169 & -1.6691 & +1.3430 & Y & de Graaff25; Barro26 \\
\texttt{\detokenize{uncover-13123}} & 3.579829 & -30.401569 & 7.0370 & -18.794 & -0.4578 & +1.3598 & Y & de Graaff25; Barro26 \\
\texttt{\detokenize{UNCOVER 15383}} & 3.583534 & -30.396678 & 7.0400 & -20.463 & -0.8922 & +1.2760 & Y & Zhang26 positive \\
\texttt{\detokenize{UNCOVER 16594}} & 3.597203 & -30.394330 & 7.0400 & -17.730 & -0.8837 & +1.5573 & Y & Zhang26 positive \\
\texttt{\detokenize{jades-gdn11-13041}} & 189.203772 & +62.268424 & 7.0902 & -19.538 & -1.8182 & -1.3123 & N & Barro26 \\
\texttt{\detokenize{mom-uds02-920396}} & 34.247828 & -5.151996 & 7.0976 & -19.225 & -1.5022 & +0.7853 & Y & de Graaff25 \\
\texttt{\detokenize{rubies-uds42-33451}} & 34.352435 & -5.264601 & 7.1123 & -18.518 & -1.9332 & +0.4249 & Y & Barro26 \\
\texttt{\detokenize{rubies-uds43-848745}} & 34.310575 & -5.249898 & 7.1175 & -18.553 & -1.6288 & +1.3912 & Y & de Graaff25; Hviding25 \\
\texttt{\detokenize{capers-cos07-43390}} & 150.070915 & +2.251688 & 7.1236 & -20.532 & -1.6140 & -0.5358 & N & Barro26 \\
\texttt{\detokenize{jades-gdn198-47468}} & 189.197977 & +62.177018 & 7.1391 & -18.867 & -2.1659 & +0.7805 & Y & Barro26 \\
\texttt{\detokenize{capers-egs65-14197}} & 214.929510 & +52.887912 & 7.1529 & -17.953 & -1.0006 & +2.1533 & Y & de Graaff25; Hviding25 \\
\texttt{\detokenize{rubies-uds31-981721}} & 34.372400 & -5.115900 & 7.1974 & -18.255 & -1.5100 & +1.9369 & Y & de Graaff25 \\
\texttt{\detokenize{rubies-egs52-919107}} & 215.037199 & +52.906715 & 7.1980 & -20.043 & -1.5296 & +0.7180 & Y & Barro26 \\
\texttt{\detokenize{rubies-uds22-934230}} & 34.305813 & -5.136454 & 7.2385 & -19.244 & -1.7499 & -0.0096 & N & Barro26 \\
\texttt{\detokenize{jades-gds-wide2-b398}} & 53.204000 & -27.772100 & 7.2475 & -17.334 & -1.5680 & +1.7721 & Y & de Graaff25 \\
\texttt{\detokenize{jades-gdn11-4685}} & 189.096293 & +62.239144 & 7.4159 & -17.975 & -1.1855 & +1.3392 & Y & de Graaff25 \\
\texttt{\detokenize{abell2744-castellano1-23628}} & 3.451975 & -30.326586 & 7.4318 & -19.146 & -1.9935 & +0.2784 & Y & Barro26 \\
\texttt{\detokenize{rubies-egs51-4126}} & 215.129876 & +52.949948 & 7.4392 & -19.577 & -1.8066 & -0.5013 & N & Barro26 \\
\texttt{\detokenize{ceers-80372}} & 214.927815 & +52.849999 & 7.4824 & -18.993 & -1.9339 & +0.4885 & Y & Barro26 \\
\texttt{\detokenize{jades-gds03-20062600}} & 53.120212 & -27.856334 & 7.6508 & -19.567 & -1.7550 & -0.5960 & N & Barro26 \\
\texttt{\detokenize{mom-uds01-150135}} & 34.397484 & -5.135116 & 7.7644 & -16.710 & +1.6661 & +0.9829 & N & de Graaff25; Barro26 \\
\texttt{\detokenize{egs-nelsonx-85168}} & 214.830660 & +52.887775 & 7.7693 & -18.930 & -1.2503 & +1.2600 & Y & de Graaff25 \\
\texttt{\detokenize{jades-gds03-177323}} & 53.060290 & -27.863536 & 7.8964 & -19.377 & -1.9234 & +0.9397 & Y & Barro26 \\
\texttt{\detokenize{jades-gds04-20066293}} & 53.046013 & -27.853993 & 8.0692 & -18.580 & -1.6256 & +0.9337 & Y & Barro26 \\
\texttt{\detokenize{mom-uds01-930419}} & 34.363761 & -5.140787 & 8.2842 & -19.368 & -1.6849 & +0.6121 & Y & Barro26 \\
\texttt{\detokenize{capers-egs49-8752}} & 214.876137 & +52.880826 & 8.3575 & -19.650 & -1.3495 & +0.9712 & Y & de Graaff25; Hviding25; Barro26 \\
\texttt{\detokenize{uncover-20466}} & 3.640408 & -30.386438 & 8.5095 & -18.416 & -1.0545 & +1.5140 & Y & de Graaff25 \\
\texttt{\detokenize{capers-cos19-168193}} & 150.160277 & +2.464053 & 8.8510 & -19.915 & -2.1845 & +0.4995 & Y & Barro26 \\
\texttt{\detokenize{capers-egs65-36064}} & 214.975841 & +52.841949 & 8.8925 & -18.105 & -1.4769 & +1.4597 & Y & Barro26 \\
\texttt{\detokenize{capers-cos10-119334}} & 150.136253 & +2.308030 & 9.2940 & -18.484 & -0.8036 & +3.1556 & Y & de Graaff25; Barro26 \\
\enddata
\tablecomments{
References list every recorded match to the LRD catalogs of \citet{deGraaff2025}, \citet{Hviding2025}, and \citet{Barro2026}. ``Zhang26 positive'' identifies four sources in the spectroscopically observed positive sample of \citet{ZhangC2026c}. 
\texttt{uncover-13123}, \texttt{UNCOVER 15383}, and \texttt{UNCOVER 16594} are three strongly lensed images of the same source, A2744-QSO1, behind Abell~2744 \citep{Furtak2024}; they are separate template entries, not independent astrophysical sources. 
The tabulated $\mathrm{M}_{1450}$ values are our foreground-corrected, AUTO-scaled photometric estimates from the redshift-dependent continuum fits. Continuum slopes and V-shaped membership use the measurements described in Section~\ref{sec:beta}.
}
\end{deluxetable*}
\endgroup

\bibliography{bibliography}

@ARTICLE{ZhangC2026a,
       author = {{Zhang}, Chenxuan and {Wu}, Qingwen and {Fan}, Xiao and {Ho}, Luis C. and {Wu}, Jiancheng and {Zhang}, Huanian and {Lyu}, Bing and {Cao}, Xinwu and {Wang}, Jianmin},
        title = "{The composite spectrum of little red dots from a standard inner disk and an unstable outer disk}",
      journal = {Nature Astronomy},
         year = 2026,
        month = may,
       volume = {10},
        pages = {753-761},
          doi = {10.1038/s41550-026-02785-x},
archivePrefix = {arXiv},
       eprint = {2505.12719},
 primaryClass = {astro-ph.HE},
       adsurl = {https://ui.adsabs.harvard.edu/abs/2026NatAs..10..753Z}
}

@ARTICLE{Inayoshi&Ho2026,
       author = {{Inayoshi}, Kohei and {Ho}, Luis C.},
        title = "{A critical evaluation of the physical nature of the little red dots}",
      journal = {Nature Astronomy},
         year = 2026,
        month = sep,
       volume = {10},
       number = {9},
        pages = {1261-1272},
          doi = {10.1038/s41550-026-02934-2},
archivePrefix = {arXiv},
       eprint = {2512.03130},
 primaryClass = {astro-ph.GA},
       adsurl = {https://scixplorer.org/abs/2026NatAs..10.1261I}
}

@ARTICLE{OKE1,
       author = {{Oke}, J.~B.},
        title = "{Photoelectric Spectrophotometry of Stars Suitable for Standards.}",
      journal = {\apj},
         year = 1964,
        month = aug,
       volume = {140},
        pages = {689},
          doi = {10.1086/147960},
       adsurl = {https://ui.adsabs.harvard.edu/abs/1964ApJ...140..689O}
}

@ARTICLE{OKE2,
       author = {{Oke}, J.~B. and {Gunn}, J.~E.},
        title = "{Secondary standard stars for absolute spectrophotometry.}",
      journal = {\apj},
         year = 1983,
        month = mar,
       volume = {266},
        pages = {713-717},
          doi = {10.1086/160817},
       adsurl = {https://ui.adsabs.harvard.edu/abs/1983ApJ...266..713O}
}

@ARTICLE{Schlegel1998,
       author = {{Schlegel}, David J. and {Finkbeiner}, Douglas P. and {Davis}, Marc},
        title = "{Maps of Dust Infrared Emission for Use in Estimation of Reddening and Cosmic Microwave Background Radiation Foregrounds}",
      journal = {\apj},
         year = 1998,
        month = jun,
       volume = {500},
       number = {2},
        pages = {525-553},
          doi = {10.1086/305772},
archivePrefix = {arXiv},
       eprint = {astro-ph/9710327},
 primaryClass = {astro-ph},
       adsurl = {https://ui.adsabs.harvard.edu/abs/1998ApJ...500..525S}
}

@ARTICLE{Plank2016,
       author = {{Planck Collaboration} and {Ade}, P.~A.~R. and {Aghanim}, N. and {Arnaud}, M. and {Ashdown}, M. and {Aumont}, J. and {Baccigalupi}, C. and {Banday}, A.~J. and {Barreiro}, R.~B. and {Bartlett}, J.~G. and {Bartolo}, N. and {Battaner}, E. and {Battye}, R. and {Benabed}, K. and {Beno{\^\i}t}, A. and {Benoit-L{\'e}vy}, A. and {Bernard}, J.-P. and {Bersanelli}, M. and {Bielewicz}, P. and {Bock}, J.~J. and {Bonaldi}, A. and {Bonavera}, L. and {Bond}, J.~R. and {Borrill}, J. and {Bouchet}, F.~R. and {Boulanger}, F. and {Bucher}, M. and {Burigana}, C. and {Butler}, R.~C. and {Calabrese}, E. and {Cardoso}, J.-F. and {Catalano}, A. and {Challinor}, A. and {Chamballu}, A. and {Chary}, R.-R. and {Chiang}, H.~C. and {Chluba}, J. and {Christensen}, P.~R. and {Church}, S. and {Clements}, D.~L. and {Colombi}, S. and {Colombo}, L.~P.~L. and {Combet}, C. and {Coulais}, A. and {Crill}, B.~P. and {Curto}, A. and {Cuttaia}, F. and {Danese}, L. and {Davies}, R.~D. and {Davis}, R.~J. and {de Bernardis}, P. and {de Rosa}, A. and {de Zotti}, G. and {Delabrouille}, J. and {D{\'e}sert}, F.-X. and {Di Valentino}, E. and {Dickinson}, C. and {Diego}, J.~M. and {Dolag}, K. and {Dole}, H. and {Donzelli}, S. and {Dor{\'e}}, O. and {Douspis}, M. and {Ducout}, A. and {Dunkley}, J. and {Dupac}, X. and {Efstathiou}, G. and {Elsner}, F. and {En{\ss}lin}, T.~A. and {Eriksen}, H.~K. and {Farhang}, M. and {Fergusson}, J. and {Finelli}, F. and {Forni}, O. and {Frailis}, M. and {Fraisse}, A.~A. and {Franceschi}, E. and {Frejsel}, A. and {Galeotta}, S. and {Galli}, S. and {Ganga}, K. and {Gauthier}, C. and {Gerbino}, M. and {Ghosh}, T. and {Giard}, M. and {Giraud-H{\'e}raud}, Y. and {Giusarma}, E. and {Gjerl{\o}w}, E. and {Gonz{\'a}lez-Nuevo}, J. and {G{\'o}rski}, K.~M. and {Gratton}, S. and {Gregorio}, A. and {Gruppuso}, A. and {Gudmundsson}, J.~E. and {Hamann}, J. and {Hansen}, F.~K. and {Hanson}, D. and {Harrison}, D.~L. and {Helou}, G. and {Henrot-Versill{\'e}}, S. and {Hern{\'a}ndez-Monteagudo}, C. and {Herranz}, D. and {Hildebrandt}, S.~R. and {Hivon}, E. and {Hobson}, M. and {Holmes}, W.~A. and {Hornstrup}, A. and {Hovest}, W. and {Huang}, Z. and {Huffenberger}, K.~M. and {Hurier}, G. and {Jaffe}, A.~H. and {Jaffe}, T.~R. and {Jones}, W.~C. and {Juvela}, M. and {Keih{\"a}nen}, E. and {Keskitalo}, R. and {Kisner}, T.~S. and {Kneissl}, R. and {Knoche}, J. and {Knox}, L. and {Kunz}, M. and {Kurki-Suonio}, H. and {Lagache}, G. and {L{\"a}hteenm{\"a}ki}, A. and {Lamarre}, J.-M. and {Lasenby}, A. and {Lattanzi}, M. and {Lawrence}, C.~R. and {Leahy}, J.~P. and {Leonardi}, R. and {Lesgourgues}, J. and {Levrier}, F. and {Lewis}, A. and {Liguori}, M. and {Lilje}, P.~B. and {Linden-V{\o}rnle}, M. and {L{\'o}pez-Caniego}, M. and {Lubin}, P.~M. and {Mac{\'\i}as-P{\'e}rez}, J.~F. and {Maggio}, G. and {Maino}, D. and {Mandolesi}, N. and {Mangilli}, A. and {Marchini}, A. and {Maris}, M. and {Martin}, P.~G. and {Martinelli}, M. and {Mart{\'\i}nez-Gonz{\'a}lez}, E. and {Masi}, S. and {Matarrese}, S. and {McGehee}, P. and {Meinhold}, P.~R. and {Melchiorri}, A. and {Melin}, J.-B. and {Mendes}, L. and {Mennella}, A. and {Migliaccio}, M. and {Millea}, M. and {Mitra}, S. and {Miville-Desch{\^e}nes}, M.-A. and {Moneti}, A. and {Montier}, L. and {Morgante}, G. and {Mortlock}, D. and {Moss}, A. and {Munshi}, D. and {Murphy}, J.~A. and {Naselsky}, P. and {Nati}, F. and {Natoli}, P. and {Netterfield}, C.~B. and {N{\o}rgaard-Nielsen}, H.~U. and {Noviello}, F. and {Novikov}, D. and {Novikov}, I. and {Oxborrow}, C.~A. and {Paci}, F. and {Pagano}, L. and {Pajot}, F. and {Paladini}, R. and {Paoletti}, D. and {Partridge}, B. and {Pasian}, F. and {Patanchon}, G. and {Pearson}, T.~J. and {Perdereau}, O. and {Perotto}, L. and {Perrotta}, F. and {Pettorino}, V. and {Piacentini}, F. and {Piat}, M. and {Pierpaoli}, E. and {Pietrobon}, D. and {Plaszczynski}, S. and {Pointecouteau}, E. and {Polenta}, G. and {Popa}, L. and {Pratt}, G.~W. and {Pr{\'e}zeau}, G.},
        title = "{Planck 2015 results. XIII. Cosmological parameters}",
      journal = {\aap},
         year = 2016,
        month = sep,
       volume = {594},
          eid = {A13},
        pages = {A13},
          doi = {10.1051/0004-6361/201525830},
archivePrefix = {arXiv},
       eprint = {1502.01589},
 primaryClass = {astro-ph.CO},
       adsurl = {https://ui.adsabs.harvard.edu/abs/2016A&A...594A..13P}
}

@ARTICLE{ZhangC2026b,
       author = {{Zhang}, Chenxuan and {Zhang}, Huanian and {Wu}, Qingwen and {Ho}, Luis C. and {Wang}, Jian-Min},
        title = "{Reduced incidence of little red dots at z < 3 based on number density and halo mass evolution}",
      journal = {Nature Astronomy},
         year = 2026,
        month = oct,
          doi = {10.1038/s41550-026-03001-6},
archivePrefix = {arXiv},
       eprint = {2606.02773},
 primaryClass = {astro-ph.GA},
       adsurl = {https://scixplorer.org/abs/2026NatAs.tmp..229Z}
}

@ARTICLE{ZhangC2026c,
       author = {{Zhang}, Chenxuan and {Zhang}, Huanian and {Wu}, Qingwen},
        title = "{Spectroscopy-informed Deep Learning Searches for Photometric Little Red Dots in JWST Surveys}",
      journal = {\apjs},
         year = 2026,
        month = dec,
       volume = {287},
       number = {2},
          eid = {71},
        pages = {71},
          doi = {10.3847/1538-4365/aebc7f},
archivePrefix = {arXiv},
       eprint = {2611.06026},
 primaryClass = {astro-ph.GA},
       adsurl = {https://scixplorer.org/abs/2026ApJS..287...71Z}
}

@ARTICLE{deGraaff2025,
       author = {{de Graaff}, Anna and {Hviding}, Raphael E. and {Naidu}, Rohan P. and {Greene}, Jenny E. and {Miller}, Tim B. and {Leja}, Joel and {Matthee}, Jorryt and {Brammer}, Gabriel and {Katz}, Harley and {Bezanson}, Rachel and {Boogaard}, Leindert A. and {Bose}, Sownak and {Chisholm}, John and {Cleri}, Nikko J. and {Dayal}, Pratika and {Feldmann}, Robert and {Fudamoto}, Yoshinobu and {Fujimoto}, Seiji and {Furtak}, Lukas J. and {Glazebrook}, Karl and {Gottumukkala}, Rashmi and {Heintz}, Kasper E. and {Kokorev}, Vasily and {Labbe}, Ivo and {Maseda}, Michael V. and {McConachie}, Ian and {Nanayakkara}, Themiya and {Nelson}, Erica and {Nowaczyk}, Przemys{\l}aw and {Oesch}, Pascal A. and {Rix}, Hans-Walter and {Setton}, David J. and {Torralba}, Alberto and {Walter}, Fabian and {Wang}, Bingjie and {Weibel}, Andrea and {van der Wel}, Arjen},
        title = "{Little Red Dots host Black Hole Stars: A unified family of gas-reddened AGN revealed by JWST/NIRSpec spectroscopy}",
      journal = {arXiv e-prints},
         year = 2025,
        month = nov,
          eid = {arXiv:2511.21820},
        pages = {arXiv:2511.21820},
          doi = {10.48550/arXiv.2511.21820},
archivePrefix = {arXiv},
       eprint = {2511.21820},
 primaryClass = {astro-ph.GA},
       adsurl = {https://ui.adsabs.harvard.edu/abs/2025arXiv251121820D}
}

@ARTICLE{Kocevski2025,
       author = {{Kocevski}, Dale D. and {Finkelstein}, Steven L. and {Barro}, Guillermo and {Taylor}, Anthony J. and {Calabr{\`o}}, Antonello and {Laloux}, Brivael and {Buchner}, Johannes and {Trump}, Jonathan R. and {Leung}, Gene C.~K. and {Yang}, Guang and {Dickinson}, Mark and {P{\'e}rez-Gonz{\'a}lez}, Pablo G. and {Pacucci}, Fabio and {Inayoshi}, Kohei and {Somerville}, Rachel S. and {McGrath}, Elizabeth J. and {Akins}, Hollis B. and {Bagley}, Micaela B. and {Bowler}, Rebecca A.~A. and {Bisigello}, Laura and {Carnall}, Adam and {Casey}, Caitlin M. and {Cheng}, Yingjie and {Cleri}, Nikko J. and {Costantin}, Luca and {Cullen}, Fergus and {Davis}, Kelcey and {Donnan}, Callum T. and {Dunlop}, James S. and {Ellis}, Richard S. and {Ferguson}, Henry C. and {Fujimoto}, Seiji and {Fontana}, Adriano and {Giavalisco}, Mauro and {Grazian}, Andrea and {Grogin}, Norman A. and {Hathi}, Nimish P. and {Hirschmann}, Michaela and {Huertas-Company}, Marc and {Holwerda}, Benne W. and {Illingworth}, Garth and {Juneau}, St{\'e}phanie and {Kartaltepe}, Jeyhan S. and {Koekemoer}, Anton M. and {Li}, Wenxiu and {Lucas}, Ray A. and {Magee}, Dan and {Mason}, Charlotte and {McLeod}, Derek J. and {McLure}, Ross J. and {Napolitano}, Lorenzo and {Papovich}, Casey and {Pirzkal}, Nor and {Rodighiero}, Giulia and {Santini}, Paola and {Wilkins}, Stephen M. and {Yung}, L.~Y. Aaron},
        title = "{The Rise of Faint, Red Active Galactic Nuclei at z > 4: A Sample of Little Red Dots in the JWST Extragalactic Legacy Fields}",
      journal = {\apj},
         year = 2025,
        month = jun,
       volume = {986},
       number = {2},
          eid = {126},
        pages = {126},
          doi = {10.3847/1538-4357/adbc7d},
archivePrefix = {arXiv},
       eprint = {2404.03576},
 primaryClass = {astro-ph.GA},
       adsurl = {https://ui.adsabs.harvard.edu/abs/2025ApJ...986..126K}
}

@ARTICLE{Sun2026,
       author = {{Sun}, Wendy Q. and {Naidu}, Rohan P. and {Matthee}, Jorryt and {de Graaff}, Anna and {Chisholm}, John and {Greene}, Jenny E. and {Oesch}, Pascal A. and {Torralba}, Alberto and {Hviding}, Raphael E. and {Brammer}, Gabriel and et al.},
        title = "{Little Red Dot {\ensuremath{-}} Host Galaxy = Black Hole Star: A Gas-Enshrouded Heart at the Center of Every Little Red Dot}",
      journal = {The Open Journal of Astrophysics},
         year = 2026,
        month = may,
       volume = {9},
        pages = {62505},
          doi = {10.33232/001c.162505},
archivePrefix = {arXiv},
       eprint = {2601.20929},
 primaryClass = {astro-ph.GA},
       adsurl = {https://scixplorer.org/abs/2026OJAp....962505S}
}

@ARTICLE{deGraaff2025DJA,
       author = {{de Graaff}, Anna and {Brammer}, Gabriel and {Weibel}, Andrea and {Lewis}, Zach and {Maseda}, Michael V. and {Oesch}, Pascal A. and {Bezanson}, Rachel and {Boogaard}, Leindert A. and {Cleri}, Nikko J. and {Cooper}, Olivia R. and {Gottumukkala}, Rashmi and {Greene}, Jenny E. and {Hirschmann}, Michaela and {Hviding}, Raphael E. and {Katz}, Harley and {Labb{\'e}}, Ivo and {Leja}, Joel and {Matthee}, Jorryt and {McConachie}, Ian and {Miller}, Tim B. and {Naidu}, Rohan P. and {Price}, Sedona H. and {Rix}, Hans-Walter and {Setton}, David J. and {Suess}, Katherine A. and {Wang}, Bingjie and {Whitaker}, Katherine E. and {Williams}, Christina C.},
        title = "{RUBIES: A complete census of the bright and red distant Universe with JWST/NIRSpec}",
      journal = {\aap},
         year = 2025,
        month = may,
       volume = {697},
          eid = {A189},
        pages = {A189},
          doi = {10.1051/0004-6361/202452186},
archivePrefix = {arXiv},
       eprint = {2409.05948},
 primaryClass = {astro-ph.GA},
       adsurl = {https://ui.adsabs.harvard.edu/abs/2025A&A...697A.189D}
}

@ARTICLE{Kokorev2024,
       author = {{Kokorev}, Vasily and {Caputi}, Karina I. and {Greene}, Jenny E. and {Dayal}, Pratika and {Trebitsch}, Maxime and {Cutler}, Sam E. and {Fujimoto}, Seiji and {Labb{\'e}}, Ivo and {Miller}, Tim B. and {Iani}, Edoardo and {Navarro-Carrera}, Rafael and {Rinaldi}, Pierluigi},
        title = "{A Census of Photometrically Selected Little Red Dots at 4 < z < 9 in JWST Blank Fields}",
      journal = {\apj},
         year = 2024,
        month = jun,
       volume = {968},
       number = {1},
          eid = {38},
        pages = {38},
          doi = {10.3847/1538-4357/ad4265},
archivePrefix = {arXiv},
       eprint = {2401.09981},
 primaryClass = {astro-ph.GA},
       adsurl = {https://ui.adsabs.harvard.edu/abs/2024ApJ...968...38K}
}

@ARTICLE{Brammer2008,
       author = {{Brammer}, Gabriel B. and {van Dokkum}, Pieter G. and {Coppi}, Paolo},
        title = "{EAZY: A Fast, Public Photometric Redshift Code}",
      journal = {\apj},
         year = 2008,
        month = oct,
       volume = {686},
       number = {2},
        pages = {1503-1513},
          doi = {10.1086/591786},
archivePrefix = {arXiv},
       eprint = {0807.1533},
 primaryClass = {astro-ph},
       adsurl = {https://scixplorer.org/abs/2008ApJ...686.1503B}
}

@ARTICLE{Schlafly2011,
       author = {{Schlafly}, Edward F. and {Finkbeiner}, Douglas P.},
        title = "{Measuring Reddening with Sloan Digital Sky Survey Stellar Spectra and Recalibrating SFD}",
      journal = {\apj},
         year = 2011,
        month = aug,
       volume = {737},
       number = {2},
          eid = {103},
        pages = {103},
          doi = {10.1088/0004-637X/737/2/103},
archivePrefix = {arXiv},
       eprint = {1012.4804},
 primaryClass = {astro-ph.GA},
       adsurl = {https://scixplorer.org/abs/2011ApJ...737..103S}
}

@ARTICLE{Fitzpatrick1999,
       author = {{Fitzpatrick}, Edward L.},
        title = "{Correcting for the Effects of Interstellar Extinction}",
      journal = {\pasp},
         year = 1999,
        month = jan,
       volume = {111},
       number = {755},
        pages = {63-75},
          doi = {10.1086/316293},
archivePrefix = {arXiv},
       eprint = {astro-ph/9809387},
 primaryClass = {astro-ph},
       adsurl = {https://scixplorer.org/abs/1999PASP..111...63F}
}

@ARTICLE{Planck2020,
       author = {{Planck Collaboration} and {Aghanim}, N. and {Akrami}, Y. and {Ashdown}, M. and {Aumont}, J. and {Baccigalupi}, C. and {Ballardini}, M. and {Banday}, A.~J. and {Barreiro}, R.~B. and {Bartolo}, N. and et al.},
        title = "{Planck 2018 results. VI. Cosmological parameters}",
      journal = {\aap},
         year = 2020,
        month = sep,
       volume = {641},
          eid = {A6},
        pages = {A6},
          doi = {10.1051/0004-6361/201833910},
archivePrefix = {arXiv},
       eprint = {1807.06209},
 primaryClass = {astro-ph.CO},
       adsurl = {https://scixplorer.org/abs/2020A&A...641A...6P}
}

@ARTICLE{Barro2026,
       author = {{Barro}, Guillermo and {P{\'e}rez-Gonz{\'a}lez}, Pablo G. and {Kocevski}, Dale and {Trump}, Jonathan R. and {Dickinson}, Mark and {Arrabal Haro}, Pablo and {Brooks}, Madisyn and {Donnan}, Callum T. and {Dunlop}, James S. and {Finkelstein}, Steven L. and {Franco}, Maximilien and {Gandolfi}, Giovanni and {Giavalisco}, Mauro and {Grogin}, Norman A. and {Hirschmann}, Michaela and {Kartaltepe}, Jeyhan S. and {Koekemoer}, Anton M. and {Larson}, Rebecca L. and {Leung}, Gene C.~K. and {Lucas}, Ray A. and {McGrath}, Elizabeth J. and {Papovich}, Casey and {P{\'e}rez-D{\'\i}az}, Borja and {Somerville}, Rachel S. and {Taylor}, Elizabeth and {Taylor}, Anthony J. and {Tripodi}, Roberta and {Yung}, L.~Y. Aaron and {Wang}, Xin},
        title = "{From ``The Cliff'' to ``Virgil'': Mapping the Spectral Diversity of Little Red Dots with JWST/NIRSpec}",
      journal = {\apj},
         year = 2026,
        month = may,
       volume = {1003},
       number = {1},
          eid = {96},
        pages = {96},
          doi = {10.3847/1538-4357/ae5d2c},
archivePrefix = {arXiv},
       eprint = {2512.15853},
 primaryClass = {astro-ph.GA},
       adsurl = {https://ui.adsabs.harvard.edu/abs/2026ApJ..1003...96B}
}

@ARTICLE{Hviding2025,
       author = {{Hviding}, Raphael E. and {de Graaff}, Anna and {Miller}, Tim B. and {Setton}, David J. and {Greene}, Jenny E. and {Labb{\'e}}, Ivo and {Brammer}, Gabriel and {Bezanson}, Rachel and {Boogaard}, Leindert A. and {Cleri}, Nikko J. and {Leja}, Joel and {Maseda}, Michael V. and {McConachie}, Ian and {Matthee}, Jorryt and {Naidu}, Rohan P. and {Oesch}, Pascal A. and {Wang}, Bingjie and {Whitaker}, Katherine E. and {Williams}, Christina C.},
        title = "{RUBIES: A spectroscopic census of little red dots: All point sources with v-shaped continua have broad lines}",
      journal = {\aap},
         year = 2025,
        month = oct,
       volume = {702},
          eid = {A57},
        pages = {A57},
          doi = {10.1051/0004-6361/202555816},
archivePrefix = {arXiv},
       eprint = {2506.05459},
 primaryClass = {astro-ph.GA},
       adsurl = {https://ui.adsabs.harvard.edu/abs/2025A&A...702A..57H}
}

@book{McCullaghNelder1989,
  author    = {McCullagh, Peter and Nelder, John A.},
  title     = {Generalized Linear Models},
  edition   = {2},
  series    = {Monographs on Statistics and Applied Probability},
  volume    = {37},
  publisher = {Chapman and Hall},
  address   = {London},
  year      = {1989}
}

@book{GelmanHill2007,
  author    = {Gelman, Andrew and Hill, Jennifer},
  title     = {Data Analysis Using Regression and Multilevel/Hierarchical Models},
  publisher = {Cambridge University Press},
  address   = {Cambridge},
  year      = {2007},
  doi       = {10.1017/CBO9780511790942}
}

@article{TierneyKadane1986,
  author  = {Tierney, Luke and Kadane, Joseph B.},
  title   = {Accurate Approximations for Posterior Moments and Marginal Densities},
  journal = {Journal of the American Statistical Association},
  volume  = {81},
  number  = {393},
  pages   = {82--86},
  year    = {1986},
  doi     = {10.1080/01621459.1986.10478240}
}

@ARTICLE{Schmidt1968,
       author = {{Schmidt}, Maarten},
        title = "{Space Distribution and Luminosity Functions of Quasi-Stellar Radio Sources}",
      journal = {\apj},
         year = 1968,
        month = feb,
       volume = {151},
        pages = {393},
          doi = {10.1086/149446},
       adsurl = {https://ui.adsabs.harvard.edu/abs/1968ApJ...151..393S}
}

@ARTICLE{Avni1980,
       author = {{Avni}, Y. and {Bahcall}, J.~N.},
        title = "{On the simultaneous analysis of several complete samples. The V/Vmax and Ve/Va variables, with applications to quasars.}",
      journal = {\apj},
         year = 1980,
        month = feb,
       volume = {235},
        pages = {694-716},
          doi = {10.1086/157673},
       adsurl = {https://ui.adsabs.harvard.edu/abs/1980ApJ...235..694A}
}

@ARTICLE{Page&Carrera2000,
       author = {{Page}, M.~J. and {Carrera}, F.~J.},
        title = "{An improved method of constructing binned luminosity functions}",
      journal = {\mnras},
         year = 2000,
        month = jan,
       volume = {311},
       number = {2},
        pages = {433-440},
          doi = {10.1046/j.1365-8711.2000.03105.x},
archivePrefix = {arXiv},
       eprint = {astro-ph/9909434},
 primaryClass = {astro-ph},
       adsurl = {https://ui.adsabs.harvard.edu/abs/2000MNRAS.311..433P}
}

@ARTICLE{Valentino2023DJA,
       author = {{Valentino}, Francesco and {Brammer}, Gabriel and {Gould}, Katriona M.~L. and {Kokorev}, Vasily and {Fujimoto}, Seiji and {Jespersen}, Christian Kragh and {Vijayan}, Aswin P. and {Weaver}, John R. and {Ito}, Kei and {Tanaka}, Masayuki and {Ilbert}, Olivier and {Magdis}, Georgios E. and {Whitaker}, Katherine E. and {Faisst}, Andreas L. and {Gallazzi}, Anna and {Gillman}, Steven and {Gim{\'e}nez-Arteaga}, Clara and {G{\'o}mez-Guijarro}, Carlos and {Kubo}, Mariko and {Heintz}, Kasper E. and {Hirschmann}, Michaela and {Oesch}, Pascal and {Onodera}, Masato and {Rizzo}, Francesca and {Lee}, Minju and {Strait}, Victoria and {Toft}, Sune},
        title = "{An Atlas of Color-selected Quiescent Galaxies at z > 3 in Public JWST Fields}",
      journal = {\apj},
         year = 2023,
        month = apr,
       volume = {947},
       number = {1},
          eid = {20},
        pages = {20},
          doi = {10.3847/1538-4357/acbefa},
archivePrefix = {arXiv},
       eprint = {2302.10936},
 primaryClass = {astro-ph.GA},
       adsurl = {https://ui.adsabs.harvard.edu/abs/2023ApJ...947...20V}
}

@ARTICLE{Bagley2023,
       author = {{Bagley}, Micaela B. and {Finkelstein}, Steven L. and {Koekemoer}, Anton M. and {Ferguson}, Henry C. and {Arrabal Haro}, Pablo and {Dickinson}, Mark and {Kartaltepe}, Jeyhan S. and {Papovich}, Casey and {P{\'e}rez-Gonz{\'a}lez}, Pablo G. and {Pirzkal}, Nor and et al.},
        title = "{CEERS Epoch 1 NIRCam Imaging: Reduction Methods and Simulations Enabling Early JWST Science Results}",
      journal = {\apjl},
         year = 2023,
        month = mar,
       volume = {946},
       number = {1},
          eid = {L12},
        pages = {L12},
          doi = {10.3847/2041-8213/acbb08},
archivePrefix = {arXiv},
       eprint = {2211.02495},
 primaryClass = {astro-ph.IM},
       adsurl = {https://scixplorer.org/abs/2023ApJ...946L..12B}
}

@ARTICLE{Rieke2023JADES,
       author = {{Rieke}, Marcia J. and {Robertson}, Brant and {Tacchella}, Sandro and {Hainline}, Kevin and {Johnson}, Benjamin D. and {Hausen}, Ryan and {Ji}, Zhiyuan and {Willmer}, Christopher N.~A. and {Eisenstein}, Daniel J. and {Pusk{\'a}s}, D{\'a}vid and et al.},
        title = "{JADES Initial Data Release for the Hubble Ultra Deep Field: Revealing the Faint Infrared Sky with Deep JWST NIRCam Imaging}",
      journal = {\apjs},
         year = 2023,
        month = nov,
       volume = {269},
       number = {1},
          eid = {16},
        pages = {16},
          doi = {10.3847/1538-4365/acf44d},
archivePrefix = {arXiv},
       eprint = {2306.02466},
 primaryClass = {astro-ph.GA},
       adsurl = {https://scixplorer.org/abs/2023ApJS..269...16R}
}

@ARTICLE{Zhuang2026NEXUS,
       author = {{Zhuang}, Ming-Yang and {Wang}, Feige and {Sun}, Fengwu and {Shen}, Yue and {Li}, Junyao and {Burgasser}, Adam J. and {Fan}, Xiaohui and {Greene}, Jenny E. and {Narayan}, Gautham and {Shapley}, Alice E. and et al.},
        title = "{NEXUS Early Data Release: NIRCam Imaging and WFSS Spectroscopy from the First (Partial) Wide Epoch}",
      journal = {\apjs},
         year = 2026,
        month = feb,
       volume = {282},
       number = {2},
          eid = {54},
        pages = {54},
          doi = {10.3847/1538-4365/ae2d05},
archivePrefix = {arXiv},
       eprint = {2411.06372},
 primaryClass = {astro-ph.GA},
       adsurl = {https://scixplorer.org/abs/2026ApJS..282...54Z}
}

@ARTICLE{Heintz2024DJA,
       author = {{Heintz}, Kasper E. and {Watson}, Darach and {Brammer}, Gabriel and {Vejlgaard}, Simone and {Hutter}, Anne and {Strait}, Victoria B. and {Matthee}, Jorryt and {Oesch}, Pascal A. and {Jakobsson}, P{\'a}ll and {Tanvir}, Nial R. and {Laursen}, Peter and {Naidu}, Rohan P. and {Mason}, Charlotte A. and {Killi}, Meghana and {Jung}, Intae and {Hsiao}, Tiger Yu-Yang and {Abdurro'uf} and {Coe}, Dan and {Arrabal Haro}, Pablo and {Finkelstein}, Steven L. and {Toft}, Sune},
        title = "{Strong damped Lyman-{\ensuremath{\alpha}} absorption in young star-forming galaxies at redshifts 9 to 11}",
      journal = {Science},
         year = 2024,
        month = may,
       volume = {384},
       number = {6698},
        pages = {890-894},
          doi = {10.1126/science.adj0343},
archivePrefix = {arXiv},
       eprint = {2306.00647},
 primaryClass = {astro-ph.GA},
       adsurl = {https://ui.adsabs.harvard.edu/abs/2024Sci...384..890H}
}

@ARTICLE{Jakobsen2022,
       author = {{Jakobsen}, P. and {Ferruit}, P. and {Alves de Oliveira}, C. and {Arribas}, S. and {Bagnasco}, G. and {Barho}, R. and {Beck}, T.~L. and {Birkmann}, S. and {B{\"o}ker}, T. and {Bunker}, A.~J. and et al.},
        title = "{The Near-Infrared Spectrograph (NIRSpec) on the James Webb Space Telescope. I. Overview of the instrument and its capabilities}",
      journal = {\aap},
         year = 2022,
        month = may,
       volume = {661},
          eid = {A80},
        pages = {A80},
          doi = {10.1051/0004-6361/202142663},
archivePrefix = {arXiv},
       eprint = {2202.03305},
 primaryClass = {astro-ph.IM},
       adsurl = {https://scixplorer.org/abs/2022A&A...661A..80J}
}

@ARTICLE{Ferruit2022,
       author = {{Ferruit}, P. and {Jakobsen}, P. and {Giardino}, G. and {Rawle}, T. and {Alves de Oliveira}, C. and {Arribas}, S. and {Beck}, T.~L. and {Birkmann}, S. and {B{\"o}ker}, T. and {Bunker}, A.~J. and et al.},
        title = "{The Near-Infrared Spectrograph (NIRSpec) on the James Webb Space Telescope. II. Multi-object spectroscopy (MOS)}",
      journal = {\aap},
         year = 2022,
        month = may,
       volume = {661},
          eid = {A81},
        pages = {A81},
          doi = {10.1051/0004-6361/202142673},
archivePrefix = {arXiv},
       eprint = {2202.03306},
 primaryClass = {astro-ph.IM},
       adsurl = {https://scixplorer.org/abs/2022A&A...661A..81F}
}

@ARTICLE{Rinaldi2026,
       author = {{Rinaldi}, Pierluigi and {Hainline}, Kevin and {D'Eugenio}, Francesco and {P{\'e}rez-Gonz{\'a}lez}, Pablo G. and {Eisenstein}, Daniel J. and {Willmer}, Christopher N.~A. and {Carreira}, Courtney and {Robertson}, Brant and {Johnson}, Benjamin D. and {Alberts}, Stacey and et al.},
        title = "{The Way We Tally Becomes the Tale: the Impact of Selection Strategies on the Inferred Evolution of Little Red Dots Across Cosmic Time}",
      journal = {arXiv e-prints},
         year = 2026,
        month = apr,
          eid = {arXiv:2604.07138},
        pages = {arXiv:2604.07138},
          doi = {10.48550/arXiv.2604.07138},
archivePrefix = {arXiv},
       eprint = {2604.07138},
 primaryClass = {astro-ph.GA},
       adsurl = {https://scixplorer.org/abs/2026arXiv260407138R}
}

@ARTICLE{Loiacono2026,
       author = {{Loiacono}, Federica and {Gilli}, Roberto and {Mignoli}, Marco and {Brusa}, Marcella and {Calura}, Francesco and {Chiaberge}, Marco and {Comastri}, Andrea and {D'Amato}, Quirino and {Decarli}, Roberto and {Delvecchio}, Ivan and et al.},
        title = "{No evolution in the number density of little red dots from cosmic dawn to cosmic noon}",
      journal = {arXiv e-prints},
         year = 2026,
        month = jun,
          eid = {arXiv:2606.30253},
        pages = {arXiv:2606.30253},
          doi = {10.48550/arXiv.2606.30253},
archivePrefix = {arXiv},
       eprint = {2606.30253},
 primaryClass = {astro-ph.GA},
       adsurl = {https://scixplorer.org/abs/2026arXiv260630253L}
}

@ARTICLE{Zhuang2026,
       author = {{Zhuang}, Ming-Yang and {Li}, Junyao and {Shen}, Yue and {Lin}, Xiaojing and {Shapley}, Alice E. and {Wang}, Feige and {Wu}, Qiaoya and {Yang}, Qian},
        title = "{NEXUS: A Spectroscopic Census of Broad-line AGNs and Little Red Dots at 3 {\ensuremath{\lesssim}} z {\ensuremath{\lesssim}} 6}",
      journal = {\apj},
         year = 2026,
        month = mar,
       volume = {999},
       number = {1},
          eid = {31},
        pages = {31},
          doi = {10.3847/1538-4357/ae3612},
archivePrefix = {arXiv},
       eprint = {2505.20393},
 primaryClass = {astro-ph.GA},
       adsurl = {https://scixplorer.org/abs/2026ApJ...999...31Z}
}

@ARTICLE{Inayoshi2025,
       author = {{Inayoshi}, Kohei},
        title = "{Little Red Dots as the Very First Activity of Black Hole Growth}",
      journal = {\apjl},
         year = 2025,
        month = jul,
       volume = {988},
       number = {1},
          eid = {L22},
        pages = {L22},
          doi = {10.3847/2041-8213/adea66},
archivePrefix = {arXiv},
       eprint = {2503.05537},
 primaryClass = {astro-ph.GA},
       adsurl = {https://scixplorer.org/abs/2025ApJ...988L..22I}
}

@ARTICLE{Kapoor2026,
       author = {{Kapoor}, Shrriya and {Matthee}, Jorryt and {Torralba}, Alberto and {Kramarenko}, Ivan G. and {Bordoloi}, Rongmon and {Greene}, Jenny E. and {Iani}, Edoardo and {Kashino}, Daichi and {Liu}, Zhaoran and {Mackenzie}, Ruari and et al.},
        title = "{Little Red Dots at z\raisebox{-0.5ex}\textasciitilde2 in EIGER reveal a gentle decline with respect to their peak number density at z\raisebox{-0.5ex}\textasciitilde5}",
      journal = {arXiv e-prints},
         year = 2026,
        month = jun,
          eid = {arXiv:2607.00084},
        pages = {arXiv:2607.00084},
          doi = {10.48550/arXiv.2607.00084},
archivePrefix = {arXiv},
       eprint = {2607.00084},
 primaryClass = {astro-ph.GA},
       adsurl = {https://scixplorer.org/abs/2026arXiv260700084K}
}

@ARTICLE{Tanaka2025,
       author = {{Tanaka}, Takumi S. and {Akins}, Hollis B. and {Harikane}, Yuichi and {Silverman}, John D. and {Casey}, Caitlin M. and {Inayoshi}, Kohei and {Schindler}, Jan-Torge and {Shimasaku}, Kazuhiro and {Kocevski}, Dale D. and {Onoue}, Masafusa and et al.},
        title = "{Discovery of a Little Red Dot Candidate at z {\ensuremath{\gtrsim}} 10 in COSMOS-web Based on MIRI-NIRCam Selection}",
      journal = {\apj},
         year = 2025,
        month = dec,
       volume = {995},
       number = {1},
          eid = {21},
        pages = {21},
          doi = {10.3847/1538-4357/ae145f},
archivePrefix = {arXiv},
       eprint = {2508.00057},
 primaryClass = {astro-ph.GA},
       adsurl = {https://scixplorer.org/abs/2025ApJ...995...21T}
}

@ARTICLE{Ma2026,
       author = {{Ma}, Yilun and {Greene}, Jenny E. and {Setton}, David J. and {Goulding}, Andy D. and {Annunziatella}, Marianna and {Fan}, Xiaohui and {Kokorev}, Vasily and {Labbe}, Ivo and {Li}, Jiaxuan and {Lin}, Xiaojing and et al.},
        title = "{Counting Little Red Dots at z < 4 with Ground-based Surveys and Spectroscopic Follow-up}",
      journal = {\apj},
         year = 2026,
        month = mar,
       volume = {1000},
       number = {1},
          eid = {59},
        pages = {59},
          doi = {10.3847/1538-4357/ae4596},
archivePrefix = {arXiv},
       eprint = {2504.08032},
 primaryClass = {astro-ph.GA},
       adsurl = {https://scixplorer.org/abs/2026ApJ..1000...59M}
}

@ARTICLE{Labbe2023,
       author = {{Labb{\'e}}, Ivo and {van Dokkum}, Pieter and {Nelson}, Erica and {Bezanson}, Rachel and {Suess}, Katherine A. and {Leja}, Joel and {Brammer}, Gabriel and {Whitaker}, Katherine and {Mathews}, Elijah and {Stefanon}, Mauro and et al.},
        title = "{A population of red candidate massive galaxies  600 Myr after the Big Bang}",
      journal = {\nat},
         year = 2023,
        month = apr,
       volume = {616},
       number = {7956},
        pages = {266-269},
          doi = {10.1038/s41586-023-05786-2},
archivePrefix = {arXiv},
       eprint = {2207.12446},
 primaryClass = {astro-ph.GA},
       adsurl = {https://scixplorer.org/abs/2023Natur.616..266L}
}

@ARTICLE{Furtak2024,
       author = {{Furtak}, Lukas J. and {Labb{\'e}}, Ivo and {Zitrin}, Adi and {Greene}, Jenny E. and {Dayal}, Pratika and {Chemerynska}, Iryna and {Kokorev}, Vasily and {Miller}, Tim B. and {Goulding}, Andy D. and {de Graaff}, Anna and et al.},
        title = "{A high black-hole-to-host mass ratio in a lensed AGN in the early Universe}",
      journal = {\nat},
         year = 2024,
        month = apr,
       volume = {628},
       number = {8006},
        pages = {57-61},
          doi = {10.1038/s41586-024-07184-8},
archivePrefix = {arXiv},
       eprint = {2308.05735},
 primaryClass = {astro-ph.GA},
       adsurl = {https://scixplorer.org/abs/2024Natur.628...57F}
}

@ARTICLE{Greene2024,
       author = {{Greene}, Jenny E. and {Labbe}, Ivo and {Goulding}, Andy D. and {Furtak}, Lukas J. and {Chemerynska}, Iryna and {Kokorev}, Vasily and {Dayal}, Pratika and {Volonteri}, Marta and {Williams}, Christina C. and {Wang}, Bingjie and et al.},
        title = "{UNCOVER Spectroscopy Confirms the Surprising Ubiquity of Active Galactic Nuclei in Red Sources at z > 5}",
      journal = {\apj},
         year = 2024,
        month = mar,
       volume = {964},
       number = {1},
          eid = {39},
        pages = {39},
          doi = {10.3847/1538-4357/ad1e5f},
archivePrefix = {arXiv},
       eprint = {2309.05714},
 primaryClass = {astro-ph.GA},
       adsurl = {https://scixplorer.org/abs/2024ApJ...964...39G}
}

@ARTICLE{Matthee2024,
       author = {{Matthee}, Jorryt and {Naidu}, Rohan P. and {Brammer}, Gabriel and {Chisholm}, John and {Eilers}, Anna-Christina and {Goulding}, Andy and {Greene}, Jenny and {Kashino}, Daichi and {Labbe}, Ivo and {Lilly}, Simon J. and et al.},
        title = "{Little Red Dots: An Abundant Population of Faint Active Galactic Nuclei at z {\ensuremath{\sim}} 5 Revealed by the EIGER and FRESCO JWST Surveys}",
      journal = {\apj},
         year = 2024,
        month = mar,
       volume = {963},
       number = {2},
          eid = {129},
        pages = {129},
          doi = {10.3847/1538-4357/ad2345},
archivePrefix = {arXiv},
       eprint = {2306.05448},
 primaryClass = {astro-ph.GA},
       adsurl = {https://scixplorer.org/abs/2024ApJ...963..129M}
}

@ARTICLE{Harikane2023,
       author = {{Harikane}, Yuichi and {Zhang}, Yechi and {Nakajima}, Kimihiko and {Ouchi}, Masami and {Isobe}, Yuki and {Ono}, Yoshiaki and {Hatano}, Shun and {Xu}, Yi and {Umeda}, Hiroya},
        title = "{A JWST/NIRSpec First Census of Broad-line AGNs at z = 4-7: Detection of 10 Faint AGNs with M $_{BH}$ {}10$^{6}$-{}10$^{8}$ M $_{☉}$ and Their Host Galaxy Properties}",
      journal = {\apj},
         year = 2023,
        month = dec,
       volume = {959},
       number = {1},
          eid = {39},
        pages = {39},
          doi = {10.3847/1538-4357/ad029e},
archivePrefix = {arXiv},
       eprint = {2303.11946},
 primaryClass = {astro-ph.GA},
       adsurl = {https://scixplorer.org/abs/2023ApJ...959...39H}
}

@ARTICLE{Setton2025,
       author = {{Setton}, David J. and {Greene}, Jenny E. and {de Graaff}, Anna and {Ma}, Yilun and {Leja}, Joel and {Matthee}, Jorryt and {Bezanson}, Rachel and {Boogaard}, Leindert A. and {Cleri}, Nikko J. and {Katz}, Harley and et al.},
        title = "{Little Red Dots at an Inflection Point: Ubiquitous V-shaped Turnover Consistently Occurs at the Balmer Limit}",
      journal = {\apj},
         year = 2025,
        month = dec,
       volume = {995},
       number = {1},
          eid = {118},
        pages = {118},
          doi = {10.3847/1538-4357/ae1500},
archivePrefix = {arXiv},
       eprint = {2411.03424},
 primaryClass = {astro-ph.GA},
       adsurl = {https://scixplorer.org/abs/2025ApJ...995..118S}
}

@ARTICLE{Ananna2024,
       author = {{Ananna}, Tonima Tasnim and {Bogd{\'a}n}, {\'A}kos and {Kov{\'a}cs}, Orsolya E. and {Natarajan}, Priyamvada and {Hickox}, Ryan C.},
        title = "{X-Ray View of Little Red Dots: Do They Host Supermassive Black Holes?}",
      journal = {\apjl},
         year = 2024,
        month = jul,
       volume = {969},
       number = {1},
          eid = {L18},
        pages = {L18},
          doi = {10.3847/2041-8213/ad5669},
archivePrefix = {arXiv},
       eprint = {2404.19010},
 primaryClass = {astro-ph.GA},
       adsurl = {https://scixplorer.org/abs/2024ApJ...969L..18A}
}

@ARTICLE{Yue2024,
       author = {{Yue}, Minghao and {Eilers}, Anna-Christina and {Ananna}, Tonima Tasnim and {Panagiotou}, Christos and {Kara}, Erin and {Miyaji}, Takamitsu},
        title = "{Stacking X-Ray Observations of ``Little Red Dots'': Implications for Their Active Galactic Nucleus Properties}",
      journal = {\apjl},
         year = 2024,
        month = oct,
       volume = {974},
       number = {2},
          eid = {L26},
        pages = {L26},
          doi = {10.3847/2041-8213/ad7eba},
archivePrefix = {arXiv},
       eprint = {2404.13290},
 primaryClass = {astro-ph.GA},
       adsurl = {https://scixplorer.org/abs/2024ApJ...974L..26Y}
}

@ARTICLE{Inayoshi&Maiolino2025,
       author = {{Inayoshi}, Kohei and {Maiolino}, Roberto},
        title = "{Extremely Dense Gas around Little Red Dots and High-redshift Active Galactic Nuclei: A Nonstellar Origin of the Balmer Break and Absorption Features}",
      journal = {\apjl},
         year = 2025,
        month = feb,
       volume = {980},
       number = {2},
          eid = {L27},
        pages = {L27},
          doi = {10.3847/2041-8213/adaebd},
archivePrefix = {arXiv},
       eprint = {2409.07805},
 primaryClass = {astro-ph.GA},
       adsurl = {https://scixplorer.org/abs/2025ApJ...980L..27I}
}

@ARTICLE{Naidu2026,
       author = {{Naidu}, Rohan P. and {Matthee}, Jorryt and {Katz}, Harley and {de Graaff}, Anna and {Oesch}, Pascal A. and {Smith}, Aaron and {Greene}, Jenny E. and {Brammer}, Gabriel and {Weibel}, Andrea and {Hviding}, Raphael and et al.},
        title = "{A gas-enshrouded and gas-reddened black hole at cosmic dawn}",
      journal = {\nat},
         year = 2026,
        month = aug,
       volume = {656},
       number = {8127},
        pages = {329-333},
          doi = {10.1038/s41586-026-10846-4},
archivePrefix = {arXiv},
       eprint = {2503.16596},
 primaryClass = {astro-ph.GA},
       adsurl = {https://scixplorer.org/abs/2026Natur.656..329N}
}

@ARTICLE{Hainline2025,
       author = {{Hainline}, Kevin N. and {Maiolino}, Roberto and {Juod{\v{z}}balis}, Ignas and {Scholtz}, Jan and {{\"U}bler}, Hannah and {D'Eugenio}, Francesco and {Helton}, Jakob M. and {Sun}, Yang and {Sun}, Fengwu and {Robertson}, Brant and et al.},
        title = "{An Investigation into the Selection and Colors of Little Red Dots and Active Galactic Nuclei}",
      journal = {\apj},
         year = 2025,
        month = feb,
       volume = {979},
       number = {2},
          eid = {138},
        pages = {138},
          doi = {10.3847/1538-4357/ad9920},
archivePrefix = {arXiv},
       eprint = {2410.00100},
 primaryClass = {astro-ph.GA},
       adsurl = {https://scixplorer.org/abs/2025ApJ...979..138H}
}

@misc{Taylor2026,
      title={Little Red Dots with Broad H$\beta$ Lines Reveal the Black Hole Mass Function at 7<z<9.5}, 
      author={Anthony J. Taylor and Steven L. Finkelstein and Hollis B. Akins and Vasily Kokorev and Pablo Arrabal Haro and Sophie Koudmani and Caitlin M. Casey and Mark Dickinson and Junehyoung Jeon and Madisyn Brooks and Volker Bromm and Christopher J. Conselice and Kelcey Davis and Callum T. Donnan and Andreas L. Faisst and Seiji Fujimoto and Lukas J. Furtak and Mauro Giavalisco and Ansh R. Gupta and Michaela Hirschmann and Tiger Yu-Yang Hsiao and Dale D. Kocevski and Anton M. Koekemoer and Gene C. K. Leung and Ray A. Lucas and Lorenzo Napolitano and Casey Papovich and Laura Pentericci and Pablo G. Perez-Gonzalez and Rachel S. Somerville and Fabian Walter and L. Y. Aaron Yung},
      year={2026},
      eprint={2610.37564},
      archivePrefix={arXiv},
      primaryClass={astro-ph.GA},
      url={https://arxiv.org/abs/2610.37564}, 
}

@ARTICLE{Barro2024,
       author = {{Barro}, Guillermo and {P{\'e}rez-Gonz{\'a}lez}, Pablo G. and {Kocevski}, Dale D. and {McGrath}, Elizabeth J. and {Trump}, Jonathan R. and {Simons}, Raymond C. and {Somerville}, Rachel S. and {Yung}, L.~Y. Aaron and {Arrabal Haro}, Pablo and {Akins}, Hollis B. and {Bagley}, Michaela B. and {Cleri}, Nikko J. and {Costantin}, Luca and {Davis}, Kelcey and {Dickinson}, Mark and {Finkelstein}, Steve L. and {Giavalisco}, Mauro and {G{\'o}mez-Guijarro}, Carlos and {Hathi}, Nimish P. and {Hirschmann}, Michaela and {Holwerda}, Benne W. and {Huertas-Company}, Marc and {Kartaltepe}, Jeyhan S. and {Koekemoer}, Anton M. and {Lucas}, Ray A. and {Papovich}, Casey and {Pirzkal}, Nor and {Seill{\'e}}, Lise-Marie and {Tacchella}, Sandro and {Wuyts}, Stijn and {Wilkins}, Stephen M. and {de la Vega}, Alexander and {Yang}, Guang and {Zavala}, Jorge A.},
        title = "{Extremely Red Galaxies at z = 5─9 with MIRI and NIRSpec: Dusty Galaxies or Obscured Active Galactic Nuclei?}",
      journal = {\apj},
         year = 2024,
        month = mar,
       volume = {963},
       number = {2},
          eid = {128},
        pages = {128},
          doi = {10.3847/1538-4357/ad167e},
archivePrefix = {arXiv},
       eprint = {2305.14418},
 primaryClass = {astro-ph.GA},
       adsurl = {https://ui.adsabs.harvard.edu/abs/2024ApJ...963..128B}
}

@ARTICLE{Madau&Maiolino2026,
       author = {{Madau}, Piero and {Maiolino}, Roberto},
        title = "{Little red dots as obscured little blue dots: Relative abundances, luminosities, and black hole masses}",
      journal = {\aap},
         year = 2026,
        month = oct,
       volume = {715},
          eid = {A15},
        pages = {A15},
          doi = {10.1051/0004-6361/202660815},
archivePrefix = {arXiv},
       eprint = {2605.05074},
 primaryClass = {astro-ph.GA},
       adsurl = {https://scixplorer.org/abs/2026A&A...715A..15M}
}

@ARTICLE{Bisigello2026,
       author = {{Euclid Collaboration} and {Bisigello}, L. and {Rodighiero}, G. and {Fotopoulou}, S. and {Ricci}, F. and {Jahnke}, K. and {Feltre}, A. and {Allevato}, V. and {Shankar}, F. and {Cassata}, P. and et al.},
        title = "{Euclid Quick Data Release (Q1): XXIV. Extending the quest for little red dots to z < 4}",
      journal = {\aap},
         year = 2026,
        month = jun,
       volume = {711},
          eid = {A24},
        pages = {A24},
          doi = {10.1051/0004-6361/202554537},
archivePrefix = {arXiv},
       eprint = {2503.15323},
 primaryClass = {astro-ph.GA},
       adsurl = {https://scixplorer.org/abs/2026A&A...711A..24E}
}

@ARTICLE{Bezanson2024,
       author = {{Bezanson}, Rachel and {Labbe}, Ivo and {Whitaker}, Katherine E. and {Leja}, Joel and {Price}, Sedona H. and {Franx}, Marijn and {Brammer}, Gabriel and {Marchesini}, Danilo and {Zitrin}, Adi and {Wang}, Bingjie and et al.},
        title = "{The JWST UNCOVER Treasury Survey: Ultradeep NIRSpec and NIRCam Observations before the Epoch of Reionization}",
      journal = {\apj},
         year = 2024,
        month = oct,
       volume = {974},
       number = {1},
          eid = {92},
        pages = {92},
          doi = {10.3847/1538-4357/ad66cf},
archivePrefix = {arXiv},
       eprint = {2212.04026},
 primaryClass = {astro-ph.GA},
       adsurl = {https://scixplorer.org/abs/2024ApJ...974...92B}
}

@ARTICLE{Casey2023,
       author = {{Casey}, Caitlin M. and {Kartaltepe}, Jeyhan S. and {Drakos}, Nicole E. and {Franco}, Maximilien and {Harish}, Santosh and {Paquereau}, Louise and {Ilbert}, Olivier and {Rose}, Caitlin and {Cox}, Isabella G. and {Nightingale}, James W. and et al.},
        title = "{COSMOS-Web: An Overview of the JWST Cosmic Origins Survey}",
      journal = {\apj},
         year = 2023,
        month = sep,
       volume = {954},
       number = {1},
          eid = {31},
        pages = {31},
          doi = {10.3847/1538-4357/acc2bc},
archivePrefix = {arXiv},
       eprint = {2211.07865},
 primaryClass = {astro-ph.GA},
       adsurl = {https://scixplorer.org/abs/2023ApJ...954...31C}
}

@ARTICLE{Bagley2024NGDEEP,
       author = {{Bagley}, Micaela B. and {Pirzkal}, Nor and {Finkelstein}, Steven L. and {Papovich}, Casey and {Berg}, Danielle A. and {Lotz}, Jennifer M. and {Leung}, Gene C.~K. and {Ferguson}, Henry C. and {Koekemoer}, Anton M. and {Dickinson}, Mark and et al.},
        title = "{The Next Generation Deep Extragalactic Exploratory Public (NGDEEP) Survey}",
      journal = {\apjl},
         year = 2024,
        month = apr,
       volume = {965},
       number = {1},
          eid = {L6},
        pages = {L6},
          doi = {10.3847/2041-8213/ad2f31},
archivePrefix = {arXiv},
       eprint = {2302.05466},
 primaryClass = {astro-ph.GA},
       adsurl = {https://scixplorer.org/abs/2024ApJ...965L...6B}
}

@ARTICLE{Ostlin2025,
       author = {{{\"O}stlin}, G{\"o}ran and {P{\'e}rez-Gonz{\'a}lez}, Pablo G. and {Melinder}, Jens and {Gillman}, Steven and {Iani}, Edoardo and {Costantin}, Luca and {Boogaard}, Leindert A. and {Rinaldi}, Pierluigi and {Colina}, Luis and {Ulrik N{\o}rgaard-Nielsen}, Hans and et al.},
        title = "{MIRI Deep Imaging Survey (MIDIS) of the Hubble Ultra Deep Field: Survey description and early results for the galaxy population detected at 5.6 {\ensuremath{\mu}}m}",
      journal = {\aap},
         year = 2025,
        month = apr,
       volume = {696},
          eid = {A57},
        pages = {A57},
          doi = {10.1051/0004-6361/202451723},
archivePrefix = {arXiv},
       eprint = {2411.19686},
 primaryClass = {astro-ph.GA},
       adsurl = {https://scixplorer.org/abs/2025A&A...696A..57O}
}

@MISC{Dunlop2021PRIMER,
       author = {{Dunlop}, James S. and {Abraham}, Roberto G. and {Ashby}, Matthew L.~N. and {Bagley}, Micaela and {Best}, Philip N. and {Bongiorno}, Angela and {Bouwens}, Rychard and {Bowler}, Rebecca A.~A. and {Brammer}, Gabriel and {Bremer}, Malcolm and et al.},
        title = "{PRIMER: Public Release IMaging for Extragalactic Research}",
 howpublished = {JWST Proposal. Cycle 1, ID. \#1837},
         year = 2021,
        month = mar,
        pages = {1837},
       adsurl = {https://scixplorer.org/abs/2021jwst.prop.1837D}
}

@ARTICLE{Eisenstein2026JADES,
       author = {{Eisenstein}, Daniel J. and {Willott}, Chris and {Alberts}, Stacey and {Arribas}, Santiago and {Bonaventura}, Nina and {Bunker}, Andrew J. and {Cameron}, Alex J. and {Carniani}, Stefano and {Charlot}, Stephane and {Curtis-Lake}, Emma and et al.},
        title = "{Overview of the JWST Advanced Deep Extragalactic Survey (JADES)}",
      journal = {\apjs},
         year = 2026,
        month = mar,
       volume = {283},
       number = {1},
          eid = {6},
        pages = {6},
          doi = {10.3847/1538-4365/ae3163},
archivePrefix = {arXiv},
       eprint = {2306.02465},
 primaryClass = {astro-ph.GA},
       adsurl = {https://scixplorer.org/abs/2026ApJS..283....6E}
}

@ARTICLE{Windhorst2023,
       author = {{Windhorst}, Rogier A. and {Cohen}, Seth H. and {Jansen}, Rolf A. and {Summers}, Jake and {Tompkins}, Scott and {Conselice}, Christopher J. and {Driver}, Simon P. and {Yan}, Haojing and {Coe}, Dan and {Frye}, Brenda and et al.},
        title = "{JWST PEARLS. Prime Extragalactic Areas for Reionization and Lensing Science: Project Overview and First Results}",
      journal = {\aj},
         year = 2023,
        month = jan,
       volume = {165},
       number = {1},
          eid = {13},
        pages = {13},
          doi = {10.3847/1538-3881/aca163},
archivePrefix = {arXiv},
       eprint = {2209.04119},
 primaryClass = {astro-ph.CO},
       adsurl = {https://scixplorer.org/abs/2023AJ....165...13W}
}

@ARTICLE{Park2026,
       author = {{Park}, Kevin and {Torralba}, Alberto and {Matthee}, Jorryt and {Mascia}, Sara and {Haiman}, Zolt{\'a}n and {Naidu}, Rohan P. and {de Graaff}, Anna},
        title = "{A new sample of Little Red Dots at $z<0.45$ in DESI DR1: Broad Balmer lines, low ionization spectrum and no variability}",
      journal = {arXiv e-prints},
         year = 2026,
        month = may,
          eid = {arXiv:2605.14233},
        pages = {arXiv:2605.14233},
          doi = {10.48550/arXiv.2605.14233},
archivePrefix = {arXiv},
       eprint = {2605.14233},
 primaryClass = {astro-ph.GA},
       adsurl = {https://scixplorer.org/abs/2026arXiv260514233P}
}

@ARTICLE{Lin2026a,
       author = {{Lin}, Xiaojing and {Fan}, Xiaohui and {Cai}, Zheng and {Bian}, Fuyan and {Liu}, Hanpu and {Sun}, Fengwu and {Ma}, Yilun and {Greene}, Jenny E. and {Strauss}, Michael A. and {Green}, Richard and et al.},
        title = "{The Discovery of Little Red Dots in the Local Universe: Signatures of Cool Gas Envelopes}",
      journal = {\apj},
         year = 2026,
        month = feb,
       volume = {997},
       number = {2},
          eid = {364},
        pages = {364},
          doi = {10.3847/1538-4357/ae2bdf},
archivePrefix = {arXiv},
       eprint = {2507.10659},
 primaryClass = {astro-ph.GA},
       adsurl = {https://scixplorer.org/abs/2026ApJ...997..364L}
}

@ARTICLE{Lin2026b,
       author = {{Lin}, Xiaojing and {Fan}, Xiaohui and {Cai}, Zheng and {Liu}, Yichen and {Sun}, Fengwu and {Bian}, Fuyan and {Li}, Mingyu and {Mao}, Junjie and {Greene}, Jenny E. and {Liu}, Hanpu and et al.},
        title = "{(LRDs)$^{2}$: The Low-ReDshift Little Red Dots Survey. II. DESI DR1 Sample}",
      journal = {\apj},
         year = 2026,
        month = nov,
       volume = {1012},
       number = {1},
          eid = {75},
        pages = {75},
          doi = {10.3847/1538-4357/aeac19},
archivePrefix = {arXiv},
       eprint = {2605.21574},
 primaryClass = {astro-ph.GA},
       adsurl = {https://scixplorer.org/abs/2026ApJ..1012...75L}
}

@misc{Lisiecki2026,
      title={Extending the Little Red Dot population at intermediate redshift with VIPERS}, 
      author={Krzysztof Lisiecki and Krzysztof Hryniewicz and Francesco Pistis and Michał J. Michałowski and Aidan P. Cotter and Maciej Koprowski and Miguel Figueira and Agnieszka Pollo and Katarzyna Małek and Olga Cucciati},
      year={2026},
      eprint={2609.10319},
      archivePrefix={arXiv},
      primaryClass={astro-ph.GA},
      url={https://arxiv.org/abs/2609.10319}, 
}

@misc{Liu2026,
      title={RomanXYZ II: The discovery of a $z\sim1$ LRD from the Roman Space Telescope Commissioning Data}, 
      author={Yichen Liu and Yongda Zhu and Xiaojing Lin and Xiaohui Fan and Fuyan Bian and Fengwu Sun and Zheng Cai and Minghao Yue and Jiani Ding and Junyu Zhang and Yang Sun and Zheng Ma and Katherine Panebianco and Arshia Akhtarkavan and George D. Becker and Andrew J. Bunker and Jaclyn B. Champagne and Eiichi Egami and Tim Eifler and Fabian Hervas-Peters and Yu-Hsiu Huang and Zhiyuan Ji and Xiangyu Jin and Laura C. Keating and Elisabeth Krause and Yongming Liang and Jianwei Lyu and Emily Macbeth and Sangeeta Malhotra and Shude Mao and Maria Pudoka and Dávid Puskás and James E. Rhoads and Pierluigi Rinaldi and Tristen Shields and Wei Leong Tee and Feige Wang and Christopher N. A. Willmer and Yunjing Wu and Jiachuan Xu and Jinyi Yang},
      year={2026},
      eprint={2612.27363},
      archivePrefix={arXiv},
      primaryClass={astro-ph.GA},
      url={https://arxiv.org/abs/2612.27363}, 
}

\end{document}